\documentclass[11pt]{jmlr}
\usepackage[T1]{fontenc}
\usepackage{times}
\usepackage{microtype}
\usepackage{mathtools,booktabs,enumitem,array}
\numberwithin{theorem}{section}
\makeatletter
\def\jmlr@thm@remark@body@font{\normalfont}
\def\jmlr@thm@definition@body@font{\normalfont}
\makeatother
\newcommand{\R}{\mathbb R}
\newcommand{\E}{\mathbb E}
\newcommand{\Prob}{\mathbb P}
\newcommand{\one}{\mathbf 1}
\newcommand{\zero}{\mathbf 0}
\newcommand{\OPT}{\operatorname{OPT}}
\newcommand{\Reg}{\operatorname{Reg}}
\newcommand{\ip}[2]{\langle #1,#2\rangle}
\newcommand{\norm}[1]{\lVert #1\rVert}
\newcommand{\abs}[1]{\lvert #1\rvert}
\newcommand{\Qeta}{\mathcal Q_{\eta}}
\DeclareMathOperator{\dist}{dist}
\DeclareMathOperator{\conv}{conv}
\setlist[enumerate]{itemsep=2pt,topsep=4pt,leftmargin=1.7em}
\setlist[itemize]{itemsep=2pt,topsep=4pt,leftmargin=1.4em}
\allowdisplaybreaks[1]
\newcommand{\Fjoint}{\mathcal F_{\gamma,c}}
\newcommand{\ajoint}{\alpha_{\gamma,c}}
\newcommand{\bjoint}{b_{\gamma,c}}
\newcommand{\Afun}{\mathcal A}

\newcommand{\Ujoint}{\mathcal U_{\gamma,c}}

\makeatletter\g@addto@macro\ps@jmlrtps{\let\@oddhead\@empty\let\@evenhead\@empty}\makeatother
\title[The Origin Matters]{The Origin Matters: Optimal Approximation for Monotone Submodular Maximization with Feasible Queries}
\author[Pedramfar and Aggarwal]{%
 \Name{Mohammad Pedramfar} \Email{mohammad.pedramfar@mila.quebec}\\
 \addr McGill University and Mila
 \AND
 \Name{Vaneet Aggarwal} \Email{vaneet@purdue.edu}\\
 \addr Purdue University}
\hypersetup{pdftitle={The Origin Matters: Optimal Approximation for Monotone Submodular Maximization with Feasible Queries},pdfauthor={Mohammad Pedramfar and Vaneet Aggarwal}}
\begin{document}
\maketitle
\begin{abstract}
Gradient methods for monotone DR-submodular maximization over a convex set attain $1-1/e$ when they may query the objective on segments from the origin. When every query must be feasible, their worst-case guarantee over general convex sets is only $1/2$, and \citet{pedramfar2023unified} conjectured that this gap cannot be closed. We prove the query-complexity form of this conjecture and determine the optimal coefficients for objectives with weak diminishing-returns parameter $\gamma\in(0,1]$ and curvature at most $c\in(0,1]$. With feasible queries over general convex sets, the coefficient is $\tau^2/[1+\tau^2-(1-c)\tau]$ with $\tau=\max\{\gamma,1-c\}$, which equals $1/2$ at $\gamma=c=1$. A strictly larger coefficient, equal to $1-1/e$ at $\gamma=c=1$, is optimal over convex sets containing the origin, and over general convex sets when queries may be infeasible. Both coefficients are optimal on a common family of feasible sets, so the gap is due to query access alone. First-order methods attain both coefficients, offline and online, with one gradient per iteration, and improving either by a fixed amount requires exponentially many queries. For set functions, in the worst case over matroids, the smaller coefficient is optimal when only bases may be queried, and the larger one when independent sets, or arbitrary sets, may be queried.
\end{abstract}
\setcounter{tocdepth}{2}
\tableofcontents
\section{Introduction}\label{sec:intro}
A differentiable function on $[0,1]^d$ is monotone when increasing any coordinate cannot decrease its value. It is diminishing-returns submodular, or DR-submodular for short, when increasing its coordinates cannot increase any of its partial derivatives. This continuous form of diminishing returns arises in resource allocation, influence maximization, and experimental design \citep{bian2017guaranteed,hassani2017gradient,mokhtari2020stochastic}. A monotone DR-submodular objective need not be concave, so the goal over a compact convex feasible set $K\subseteq[0,1]^d$ is approximation. An algorithm achieves coefficient $\alpha$ if it returns a point of $K$ whose expected value is at least $\alpha$ times the maximum over $K$, up to an arbitrarily small additive error. The best achievable coefficient depends on where the algorithm may evaluate the objective.

Two kinds of feasible set lead to different guarantees. When $\zero\in K$, continuous-greedy and boosted-gradient methods attain $1-1/e$ \citep{bian2017guaranteed,zhang2022boosting,pedramfar2023unified}. They evaluate the objective on segments from the origin to feasible points, and these segments lie in $K$ by convexity. For a general convex set, the same evaluations may leave $K$. Such queries may be unavailable, for instance when every evaluated allocation must meet a minimum budget or a service quota. With all queries restricted to $K$, the worst-case guarantee of projected gradient ascent is only $1/2$ \citep{hassani2017gradient,chen2018online}. \citet{pedramfar2023unified} conjectured that this gap cannot be closed: with feasible queries, no polynomial-time method improves $1/2$ over general convex sets, although $1-1/e$ is attainable when the origin is feasible. Projected gradient ascent can stop at a stationary point whose value is close to half the optimum (Section~\ref{sec:online-origin}). Such an example does not settle the question, because another algorithm may inspect unrelated feasible points and perform arbitrary computation between queries.

We prove the query-complexity form of this conjecture. The conjecture is stated for polynomial-time algorithms under the assumption $\mathrm{RP}\ne\mathrm{NP}$, whereas our outer bounds count queries and allow unlimited computation between them, so they need no complexity assumption. They hold for a \emph{local oracle}, which may disclose the objective, and hence every derivative that exists at the query point, on a ball around the query point. The radius of the ball depends on the improvement $\epsilon$ that is ruled out and on the two parameters $\gamma$ and $c$ defined below, but not on the dimension. Over general convex sets, improving $1/2$ by $\epsilon>0$ requires $\exp(\Omega(\epsilon^2d))$ feasible local-oracle queries. When $\zero\in K$, improving $1-1/e$ by $\epsilon$ likewise requires $\exp(\Omega(\epsilon^2d))$ local-oracle queries, and this holds even if they may be placed at infeasible points of the box.

These two numbers are the case $\gamma=c=1$ of a joint characterization in two parameters. The weak-DR parameter $\gamma\in(0,1]$ allows a partial derivative to increase by a factor of at most $1/\gamma$ between coordinatewise ordered points. Curvature at most $c\in[0,1]$ requires each partial derivative, at every point of the box, to be at least $1-c$ times its value at any other point, whether or not the two points are ordered \citep{pedramfar2024linear}. For $c<1$, curvature at most $c$ already implies weak-DR parameter $1-c$. With
\begin{equation}\label{eq:intro-coefficient}
 r=1-c,\qquad \tau=\max\{\gamma,r\},\qquad
 \ajoint=\frac{\tau^2}{1+\tau^2-r\tau},
\end{equation}
we show that the optimal feasible-query coefficient, in the worst case over the respective class of feasible sets, is $\ajoint$ over general convex sets and
\begin{equation}\label{eq:intro-origin-coefficient}
 \rho_{\gamma,c}
 =\max_{0\le s\le1}\bigl\{r+c(1-e^{-\tau s})-r(1-\tau)s\bigr\}
\end{equation}
over convex sets containing $\zero$. If queries may be placed anywhere in $[0,1]^d$, the optimal coefficient is $\rho_{\gamma,c}$ over general convex sets as well. The difference $\rho_{\gamma,c}-\ajoint$ is thus the loss in the worst case caused by querying only feasible points. With feasible queries, $\rho_{\gamma,c}$ is also achievable over every convex set with a coordinatewise least point, after the change of coordinates described in Section~\ref{sec:setup}. The two coefficients specialize as follows, where $c=0$ makes the objective affine.
\begin{center}
\small
\begin{tabular}{@{}lcc@{}}
\toprule
Parameters & General convex sets & Convex sets containing $\zero$\\
\midrule
$c=0$ & $1$ & $1$\\
$\gamma=1$ & $1/(1+c)$ & $1-c/e$\\
$c=1$ & $\gamma^2/(1+\gamma^2)$ & $1-e^{-\gamma}$\\
$\gamma\le1-c$ & $(1-c)^2$ & $1-c$\\
\bottomrule
\end{tabular}
\end{center}
Our guarantees also hold online. In the online problem, an adversary fixes objectives $F_1,\ldots,F_T$ in advance and the learner plays a point of $K$ in each round. Its $\alpha$-regret is $\alpha$ times the largest total value of a fixed point of $K$ minus the learner's expected total value. Table~\ref{tab:query-bounds} compares the coefficients with earlier bounds.

\paragraph{Contributions.}
\begin{itemize}
\item \emph{General convex sets.} Theorem~\ref{thm:linearization} is a linearization in the sense of \citet{pedramfar2024linear}. It bounds $\ajoint F(y)-F(x)$ by an explicit multiple of $\ip{\nabla F(x)}{y-x}$ and holds for $\gamma$-weakly up-concave functions with curvature at most $c$, a class defined in Section~\ref{sec:setup} that contains the $\gamma$-weakly DR-submodular functions with the same curvature. With the reductions of \citet{pedramfar2024linear}, projected gradient ascent then has $\ajoint$-regret $O(\sqrt T)$ with one feasible gradient per round and without knowing $\gamma$ or $c$. The same reductions bound the regret on every interval of rounds and the regret against a changing comparator, called dynamic regret, and they give guarantees with value feedback (Corollaries~\ref{thm:upper}, \ref{cor:bandit}, and~\ref{cor:two-point}, and Table~\ref{tab:feedback}). Theorem~\ref{thm:sharp} shows that improving $\ajoint$ by a fixed amount requires exponentially many local-oracle queries. Its hard objectives are weakly DR-submodular with gradient norm at most one and $1$-Lipschitz gradients, and the hard feasible set bounds the coordinate sum from below and above. The bound allows queries within a small distance of $K$ and extends to online algorithms (Corollary~\ref{cor:online}). The previous coefficient of \citet{pedramfar2024linear}, after curvature strengthens $\gamma$ to $\tau$, is $\tau^2/(1+c\tau^2)$. The gain over it is
\begin{equation}\label{eq:intro-general-gain}
 \ajoint-\frac{\tau^2}{1+c\tau^2}
 =\frac{r\tau^3(1-\tau)}{(1+\tau^2-r\tau)(1+c\tau^2)},
\end{equation}
which is positive whenever $0<c<1$ and $\gamma<1$. Proposition~\ref{cor:improvement} lists the special cases. For $(\gamma,c)=(3/4,1/2)$, the coefficient rises from $18/41\approx0.439$ to $9/19\approx0.474$.
\item \emph{Sets containing the origin.} Theorem~\ref{thm:origin-linearization} replaces the gradient at $x$ by a weighted average of gradients on the segment from $\zero$ to $x$, with weights chosen from $\gamma$ and $c$. It gives $\rho_{\gamma,c}$-regret $O(\sqrt T)$ with one feasible gradient per round, together with interval and dynamic regret (Corollary~\ref{cor:origin-regret}). The query points are feasible, so they can be played on exploration rounds, which gives guarantees with value feedback and with feedback observed only at played points (Corollary~\ref{cor:origin-feedback} and Table~\ref{tab:feedback}). Theorem~\ref{thm:origin-converse} and Corollary~\ref{cor:origin-online} show that improving $\rho_{\gamma,c}$ by a fixed amount requires exponentially many local queries, offline or online, even if the queries may be placed anywhere in $[0,1]^d$. At $c=1$ and at $\gamma=1$ the coefficient matches the value-oracle thresholds for set functions of \citet{harshaw2019submodular} and \citet{sviridenko2017optimal}. Relative to the feasible boosted-gradient guarantee $1-e^{-\tau}$ of \citet{pedramfar2024linear}, the gain satisfies
\begin{equation}\label{eq:intro-origin-gain}
 \rho_{\gamma,c}-(1-e^{-\tau})
 \ge r\bigl(\tau-1+e^{-\tau}\bigr),
\end{equation}
which is positive for $r>0$. For $(\gamma,c)=(3/4,1/2)$, the coefficient rises from approximately $0.528$ to $0.639$.
\item \emph{The cost of feasible queries.} Proposition~\ref{prop:origin-separation} shows that $\rho_{\gamma,c}>\ajoint$ for every $\gamma\in(0,1]$ and $c\in(0,1]$. For an arbitrary convex set $K$ of allowed outputs, queries on the segments from $\zero$ to points of $K$ suffice to attain $\rho_{\gamma,c}$, and queries at other points of the box do not improve the worst-case coefficient (Corollary~\ref{cor:feasibility-cost}). For each $\epsilon$, Proposition~\ref{prop:same-sets} proves both outer bounds on the same polytopes, with different hard objectives for the two query regions. The gap is therefore due to query access and not to a change of the feasible set. In the hard family of Theorem~\ref{thm:sharp}, a single gradient query at the infeasible origin already identifies an optimal point (Proposition~\ref{prop:origin}).
\item \emph{Set functions.} A monotone set function is $\gamma$-weakly DR when the marginal gain of an element at a larger set is at most $1/\gamma$ times its gain at a smaller set. It has total curvature at most $c$ when the marginal gain of every element at any set is at least $1-c$ times its marginal gain at any other set. For submodular functions, it is enough to compare with the gain at the empty set. Under a matroid constraint, we determine the optimal coefficient for every pair $(\gamma,c)$ in two query models, and it agrees with the continuous coefficient in both. When every query must be a base, which for a uniform matroid means a set of prescribed size, the coefficient is $\ajoint$ (Theorems~\ref{thm:matroid-bases} and~\ref{thm:discrete-converse}, and Corollary~\ref{thm:discrete-achievable}). When every query must be an independent set, which for a uniform matroid means a set of at most a prescribed size, the coefficient is $\rho_{\gamma,c}$. A randomized local search attains it up to $\epsilon$ with a number of independent-set queries polynomial in the size of the ground set, $1/\epsilon$, and the logarithm of the inverse failure probability (Theorem~\ref{thm:matroid-independent} and Corollary~\ref{cor:cardinality-independent}). Exponentially many queries are needed to improve it by a fixed amount, even if the algorithm may query arbitrary sets (Theorem~\ref{cor:independent-converse}). Both outer bounds hold for the same ground set and the same rank (Corollary~\ref{cor:same-rank}). This extends the known outer bounds for unrestricted value queries, which cover $\gamma=1$ \citep{nemhauser1978best,sviridenko2017optimal} and $c=1$ \citep{harshaw2019submodular}, to every pair $(\gamma,c)$ with $c>0$.
\end{itemize}

\paragraph{Technical novelty.}
The proofs combine two linearizations with two matching families of hard objectives. Each objective hides a set of coordinates. For any permitted query point that is fixed in advance, the response does not depend on the hidden set, except with exponentially small probability over its choice. Lemma~\ref{lem:reference} extends this property to adaptive algorithms and gives the offline and online bounds for both families. Both families transfer to set functions, where local search attains the matching coefficients.

\emph{An optimal first-order linearization.} Write $x\wedge y$ and $x\vee y$ for the coordinatewise minimum and maximum. The linearization of \citet{pedramfar2024linear} first uses curvature to compare two increments, $F(x\vee y)-F(y)\ge(1-c)\bigl(F(x)-F(x\wedge y)\bigr)$. It then bounds $F(x)-F(x\wedge y)$ below by $\tau\ip{\nabla F(x)}{x-x\wedge y}$ through up-concavity, which loses a factor $\tau$ and yields $\tau^2/(1+c\tau^2)$. The proof of Theorem~\ref{thm:linearization} instead compares the first increment directly with the derivative at the query point:
\[
 F(x\vee y)-F(y)\ge(1-c)
 \bigl\langle\nabla F(x),x-x\wedge y\bigr\rangle.
\]
This step applies curvature to pairs of points that are not ordered. The curvature condition of \citet{pedramfar2024linear} covers such pairs, but their proof applies it only to the ordered pair $x\wedge y\le y$. The direct comparison avoids the lost factor, and the gain \eqref{eq:intro-general-gain} is positive exactly when $0<c<1$ and $\gamma<1$. Combined with up-concavity along the two ordered segments through $x$, the step gives the coefficient \eqref{eq:intro-coefficient}. Since the right side involves only $\nabla F(x)$, one feasible gradient per round suffices.

\emph{An outer bound that preserves monotonicity, weak diminishing returns, and curvature.} Exact-agreement constructions \citep{vondrak2013symmetry,mualem2023resolving} hide a random set of coordinates. Queries chosen without knowledge of this set concentrate near one point. Close to this point, the objective depends only on the total mass of the query, that is, on its coordinate sum. A query therefore reveals nothing about the hidden set if the whole neighborhood revealed by the oracle lies in this region. Neither existing instance gives the coefficient $1/2$ for monotone objectives with feasible queries. The monotone instance of \citet{vondrak2013symmetry} gives $1-1/e$, which methods that query near the origin attain. The instance of \citet{mualem2023resolving} for general convex sets is not monotone. We therefore build a new two-variable base function that meets all requirements at once (Lemma~\ref{lem:base-joint}). It must be monotone, $\gamma$-weakly DR-submodular, and of curvature at most $c$, and its value at the concentration point must be close to $\ajoint$ times the optimum for every pair $(\gamma,c)$. Its two partial derivatives must also be equal there, since only then can a function of total mass match its value and gradient. The curvature bounds on the two partial derivatives come from two features of the reward for mass outside the hidden set. A linear term in this mass bounds its own partial derivative from below, and a cap on the remaining reward bounds the partial derivative for hidden mass from below. The value of the function at $(1,0)$, the point that puts all its mass on the hidden set, is then chosen to make the two partial derivatives equal.

Near the concentration point we replace this function by an affine function of total mass, and Lemma~\ref{lem:taylor} bounds the resulting first- and second-derivative errors. For $\gamma<1$, the weak-DR inequality has slack, and a small linear term absorbs the first-derivative error. For $\gamma=1$, there is no slack, and the second-derivative error does not shrink with the size of the replacement region. We cancel it with a concave function of total mass that has a fixed negative second derivative on a thin band and a small slope (Lemma~\ref{lem:final-joint}). The resulting objective is infinitely differentiable and depends only on total mass on an open set, so even an oracle that returns the objective on a small ball learns nothing there. Lemma~\ref{lem:aggregation} lifts the construction to $d$ coordinates without losing any of the three conditions. Concentration of the hidden mass (Lemma~\ref{lem:concentration}) and the reference-run argument of \citet{mualem2023resolving} (Lemma~\ref{lem:reference}) then give a query bound of order $\exp(\Omega(\epsilon^2d))$ for fixed $\gamma$ and $c$.

\emph{A curvature-corrected radial linearization.} The weighted average in Theorem~\ref{thm:origin-linearization} comes with an added multiple of $\nabla F(\zero)$. Curvature bounds every gradient on the segment below by $(1-c)\nabla F(\zero)$, and the correction enters through this bound. Against the comparator, each gradient on the segment then satisfies two lower bounds, one from up-concavity together with the correction and one from curvature alone. The weights grow exponentially on an initial interval $[0,s]$, where the first bound is used, and are constant afterwards, where the second bound is used. Extending the interval changes the coefficient at rate $\tau(r+ce^{-\tau s})-r$, which is nonnegative up to a position $s_*$ and nonpositive after it. The interval therefore ends at $s_*$. This gives the integral formula \eqref{eq:origin-integral} and raises the boosted coefficient $1-e^{-\tau}$ of \citet{pedramfar2024linear} to $\rho_{\gamma,c}$. After normalization, the weights and the added multiple of $\nabla F(\zero)$ define a probability law, so one random feasible query, suitably scaled, gives an unbiased estimate. Every such query lies on the segment from $\zero$ to the action, so it is feasible. Playing it on occasional exploration rounds gives guarantees, at slower rates, when feedback is observed only at played points.

\emph{A matching construction that hides the set from every query.} The instances of Section~\ref{sec:converse} cannot be reused, because one gradient query at the origin reveals their hidden coordinates (Proposition~\ref{prop:origin}). Theorem~\ref{thm:origin-converse} adapts the construction of \citet{harshaw2019submodular}, in which queries that place little mass on a hidden set cannot detect it. That construction is for set functions with a value oracle and covers weak submodularity without curvature. Our setting requires three changes.

First, the objective is continuous and must hide the set from a local oracle. It must therefore agree exactly with a function of total mass on an open set that contains every point with small hidden mass, the origin included. Second, curvature enters through a floor that clips the exponential derivative profile (Lemma~\ref{lem:origin-base}). On $[0,1]$, the derivative of the resulting function of total mass is the integrand $\max\{r,\tau(r+ce^{-\tau t})\}$ in \eqref{eq:origin-integral}. Its integral is exactly the coefficient that the radial linearization attains with the best interval $[0,s_*]$. Third, the set must stay hidden from infeasible queries with large total mass, such as the all-ones vector. Making the objective constant there is possible only at $c=1$, because curvature keeps every partial derivative at least $1-c$ times its largest value. We instead continue the profile until all partial derivatives reach the common value $r$. From there on the objective again depends only on total mass. The continuation keeps weak diminishing returns and curvature, and it does not change the objective on the feasible set.

Averaging over small nonnegative shifts then makes the objective infinitely differentiable. Unlike the cutoff of Section~\ref{sec:converse}, this step needs no correction term. The conditions for weak diminishing returns and curvature are inequalities between partial derivatives at pairs of points, and averaging both points over a common shift preserves them.

\emph{Set functions with feasible queries.} Integrating partial derivatives along coordinate segments shows that the restriction of a $\gamma$-weakly DR-submodular function with curvature at most $c$ to incidence vectors is $\gamma$-weakly DR with total curvature at most $c$. The hard instances of both continuous settings are maximized at an incidence vector. Theorems~\ref{thm:discrete-converse} and~\ref{cor:independent-converse} therefore transfer both outer bounds to set-value queries. For base queries, swap local search with a base-only initialization and the basis-exchange bijection of \citet{brualdi1969comments} attains $\ajoint$ (Theorem~\ref{thm:matroid-bases}). Weak diminishing returns compares each incoming element directly with the exchange that bounds its marginal, so this comparison costs only one factor $1/\tau$.

For independent-set queries, our local search optimizes a different function, called a potential. The potential of \citet{sviridenko2017optimal} handles curvature through a modular term that can require values at dependent sets, and the methods of \citet{lu2022maximizing} and \citet{fu2026poisson} handle weak diminishing returns without curvature. Our potential comes from the radial linearization. It integrates the expected value of a random subset of the current base, with a kernel derived from the weights in Theorem~\ref{thm:origin-linearization}, and adds a modular term that uses only singleton values. The change caused by an exchange is then an average with exactly those weights. The sum of its changes over the exchanges between two bases then satisfies the set version of the inequality in Theorem~\ref{thm:origin-linearization} (Lemma~\ref{lem:set-potential}). This gives $\rho_{\gamma,c}$ for every pair $(\gamma,c)$. Since each change is the mean of a bounded random variable computed from two independent-set queries, sampling estimates it with polynomially many queries (Theorem~\ref{thm:matroid-independent}).

\begin{table}[tp]
\centering\small
\caption{Selected bounds on the worst-case approximation coefficient for monotone objectives with weak-DR parameter $\gamma$ and curvature at most $c$, where $\tau=\max\{\gamma,1-c\}$. An achievable coefficient is attained, up to an arbitrarily small error, with polynomially many queries, which are feasible unless the row states otherwise. An outer bound is a coefficient that no algorithm with polynomially many queries can exceed by a fixed amount in the worst case. The upper rows concern continuous objectives with value-and-gradient queries, and the last three rows concern set functions under a matroid constraint with value queries.}\label{tab:query-bounds}
\renewcommand{\arraystretch}{1.2}
\begin{tabular}{@{}>{\raggedright\arraybackslash}p{0.17\textwidth}>{\raggedright\arraybackslash}p{0.43\textwidth}>{\raggedright\arraybackslash}p{0.33\textwidth}@{}}
\toprule
Setting & Achievable coefficient & Outer bound\\
\midrule
Prior,\newline $\zero\in K$
 & $1-e^{-\tau}$ \citep{pedramfar2024linear}
 & For set functions under a cardinality constraint, $1-e^{-\gamma}$ at $c=1$ \citep{harshaw2019submodular} and $1-c/e$ at $\gamma=1$ \citep{sviridenko2017optimal}\\
This paper,\newline $\zero\in K$
 & $\rho_{\gamma,c}$ (Corollary~\ref{cor:origin-regret})
 & $\rho_{\gamma,c}$ for every $c>0$, also with unrestricted queries (Theorem~\ref{thm:origin-converse})\\
Prior,\newline general $K$
 & $\tau^2/(1+c\tau^2)$ \citep{pedramfar2024linear}
 & For the multilinear relaxation with queries to the underlying set function, $1-1/e$ at $\gamma=c=1$ \citep[Theorem~1.9]{vondrak2013symmetry}\\
This paper,\newline general $K$
 & $\ajoint$ (Corollary~\ref{thm:upper})
 & $\ajoint$ for every $c>0$ (Theorem~\ref{thm:sharp}),\newline $1/2$ at $\gamma=c=1$\\
This paper,\newline general $K$, queries in $[0,1]^d$
 & $\rho_{\gamma,c}$ (Corollary~\ref{cor:feasibility-cost})
 & $\rho_{\gamma,c}$ for every $c>0$ (Corollary~\ref{cor:feasibility-cost})\\
\midrule
Prior,\newline set functions,\newline queries at any set
 & $1-c/e$ at $\gamma=1$ \citep{sviridenko2017optimal} and $1-e^{-\gamma}$ without a curvature bound \citep{lu2022maximizing,fu2026poisson}
 & $1-c/e$ at $\gamma=1$ \citep{sviridenko2017optimal} and $1-e^{-\gamma}$ at $c=1$ \citep{harshaw2019submodular}\\
This paper,\newline bases
 & $\ajoint$ (Theorem~\ref{thm:matroid-bases})
 & $\ajoint$ for every $c>0$ (Theorem~\ref{thm:discrete-converse})\\
This paper,\newline independent sets
 & $\rho_{\gamma,c}$ (Theorem~\ref{thm:matroid-independent})
 & $\rho_{\gamma,c}$ for every $c>0$, also with unrestricted queries (Theorem~\ref{cor:independent-converse})\\
\bottomrule
\end{tabular}

\smallskip
\begin{minipage}{0.93\textwidth}\footnotesize All prior outer bounds in the table count value queries to a set function. In both prior achievable entries for continuous objectives, curvature strengthens the parameter $\gamma$ of \citet{pedramfar2024linear} to $\tau$ by Lemma~\ref{lem:structure}. The new achievable coefficients for continuous objectives extend to weakly up-concave objectives. At $c=0$, both continuous settings have coefficient $1$, attained by one gradient query and linear optimization, and Proposition~\ref{prop:modular-bases} finds an optimal base with at most $n$ base queries.\end{minipage}
\end{table}

\begin{table}[t]
\centering\small
\caption{Achievable regret rates in $T$ for the optimal coefficients. Scale and geometric factors are suppressed, and stochastic observations are assumed to be bounded. All queries and played actions are feasible. A query may differ from the played action except in the rows for the played point. The outer bounds certify the coefficients but not the rates.}\label{tab:feedback}
\renewcommand{\arraystretch}{1.15}
\begin{tabular}{@{}llccl@{}}
\toprule
Feasible sets & Feedback & Coefficient & Static regret & Result\\
\midrule
General $K$ & Gradient at the played point & $\ajoint$ & $T^{1/2}$ & Corollary~\ref{thm:upper}\\
General $K$ & One value at the played point & $\ajoint$ & $T^{3/4}$ & Corollary~\ref{cor:bandit}\\
General $K$ & Two exact values at feasible points & $\ajoint$ & $T^{1/2}$ & Corollary~\ref{cor:two-point}\\
$\zero\in K$ & One gradient at a feasible point & $\rho_{\gamma,c}$ & $T^{1/2}$ & Corollary~\ref{cor:origin-regret}\\
$\zero\in K$ & Two exact values at feasible points & $\rho_{\gamma,c}$ & $T^{1/2}$ & Corollary~\ref{cor:origin-feedback}(a)\\
$\zero\in K$ & One value at a feasible point & $\rho_{\gamma,c}$ & $T^{3/4}$ & Corollary~\ref{cor:origin-feedback}(b)\\
$\zero\in K$ & Gradient at the played point & $\rho_{\gamma,c}$ & $T^{2/3}$ & Corollary~\ref{cor:origin-feedback}(c)\\
$\zero\in K$ & Value at the played point & $\rho_{\gamma,c}$ & $T^{4/5}$ & Corollary~\ref{cor:origin-feedback}(d)\\
\bottomrule
\end{tabular}
\end{table}

\section{Related Work}\label{sec:related}
\paragraph{Continuous maximization and feasible queries.}
\citet{bian2017guaranteed} developed a continuous-greedy method for monotone DR-submodular maximization over down-closed convex sets. Projected gradient ascent attains $1/2$ over general convex sets and $\gamma^2/(1+\gamma^2)$ for $\gamma$-weakly DR-submodular objectives \citep{hassani2017gradient}, while stochastic conditional-gradient methods, whose iterates start at the origin, attain $1-1/e$ \citep{mokhtari2020stochastic}. Projection-free online methods attain $1/2$ over general convex sets and $1-1/e$ over sets containing the origin while keeping every query feasible, with gradient or value feedback, including feedback observed only at the played points \citep{pedramfar2024projection}. The boosted gradient of \citet{zhang2022boosting} averages $\nabla F(tx)$ along the segment from the origin to $x$. Convexity makes these query points feasible when $\zero\in K$, but a positive lower constraint can exclude them. \citet[Appendix~B]{pedramfar2023unified} distinguish these query models and conjecture that, with queries restricted to a general convex feasible set, no polynomial-time algorithm approximates within $1/2+\epsilon$ unless $\mathrm{RP}=\mathrm{NP}$, whereas $1-1/e$ is attainable when $\zero\in K$. Theorems~\ref{thm:sharp} and~\ref{thm:origin-converse} prove the query-complexity form of this conjecture. Corollary~\ref{cor:feasibility-cost} adds that $1-1/e$ remains optimal over general convex sets when queries may be infeasible.

\paragraph{Up-concavity and curvature.}
\citet{fazel2023fast} use curvature to compare derivatives at arbitrary points of the box and obtain the coefficient $1/(1+c)$ for monotone DR-submodular functions. \citet{pedramfar2024linear} treat weakly up-concave objectives, for which some vector field satisfies the two inequalities in \eqref{eq:upconcave-def}, and prove the joint coefficient $\gamma^2/(1+c\gamma^2)$. We use the case in which this field is the gradient, with the same curvature condition. \citet{pedramfar2026theta} extend up-concavity beyond DR-submodular and one-sided smooth functions. Their algorithm plays only points of a convex set that excludes the origin, but it queries gradients on segments from the origin, at points that need not lie in that set. For the classes studied here, Corollary~\ref{cor:feasibility-cost} shows that such queries suffice for the best worst-case coefficient attainable with unrestricted queries. Our improved inequality compares a curvature-controlled increment directly with the derivative at the current point, producing the denominator $1+\tau^2-(1-c)\tau$. When the origin is feasible, the radial linearization of \citet{pedramfar2024linear}, applied with the parameter $\tau$ implied by curvature, gives $1-e^{-\tau}$. Section~\ref{sec:origin} adds a curvature correction to that linearization and optimizes where its exponential weighting ends, giving the larger joint coefficient $\rho_{\gamma,c}$.

\paragraph{Online reductions and feedback.}
\citet{chen2018online} obtain $O(\sqrt T)$ $1/2$-regret by applying projected gradient ascent to online continuous submodular maximization, using the linear-regret analysis of \citet{zinkevich2003online}. The Online Maximization By Quadratization (OMBQ) reduction of \citet{pedramfar2024linear} transfers linear optimization guarantees to upper-linearizable classes, which satisfy the inequality \eqref{eq:upper-linearizable}, and accommodates static comparators, moving comparators, and interval regret. Uniform wrappers extend this framework to quadratizable functions, whose inequality has an additional quadratic term \citep{pedramfar2025uniform}. Upper-linearizability also underlies decentralized projection-free methods \citep{lu2025decentralized} and online non-monotone maximization over down-closed sets, where it gives the coefficient $1/e$ \citep{lu2026upper}. With queries allowed anywhere in the box, later methods raise this coefficient to $4/9$ \citep{aggarwal2026geometry} and to $2\sqrt3-3\approx0.464$ \citep{aggarwal2026nonmonotone}. The first-order-to-bandit reductions of \citet{pedramfar2024linear} require a smoothed objective for which the same structural inequality remains valid, and their Remark~1 shows that smoothing preserves monotonicity, weak up-concavity, and curvature. Section~\ref{sec:algorithm} applies those reductions with the constants of Theorem~\ref{thm:linearization}. For the origin-containing method, Appendix~\ref{app:origin-feedback} checks that its radial and smoothed queries lie in $K$, so that the conversions of \citet{pedramfar2024linear} to feedback at played points apply.

\paragraph{Oracle outer bounds and exact agreement.}
The symmetry-gap construction of \citet{vondrak2013symmetry} modifies continuous objectives so that they agree in a neighborhood of the points where queries chosen without knowledge of the hidden coordinates concentrate. It yields, among other results, the $1-1/e$ barrier for value queries to a monotone submodular set function under a cardinality constraint, which also applies to its multilinear relaxation \citep[Theorem~1.9]{vondrak2013symmetry}. \citet[Theorem~12]{harshaw2019submodular} prove the corresponding $1-e^{-\gamma}$ value-oracle barrier for monotone weakly DR set functions, using a hidden subset whose identity is concealed at queries with small intersection. Our construction for sets containing the origin adapts this small-intersection mechanism to continuous functions with bounded curvature. It preserves exact local agreement under smoothing, and it also hides the subset from local queries of large total mass. \citet{mualem2023resolving} use a local oracle and a reference execution to prove outer bounds for non-monotone DR-submodular maximization over general convex sets. They state their model for arbitrarily small neighborhoods of the query point, and their Lemma~C.11 gives agreement on a ball of positive radius. Our outer bounds give explicit radii and exponents in terms of the accuracy, for monotone objectives with weak diminishing returns and bounded curvature. The construction in Section~\ref{sec:converse} keeps the objective monotone and calibrates the weak-DR and curvature parameters together, yielding \eqref{eq:intro-coefficient}.

\paragraph{Discrete constraints and restricted access.}
Greedy achieves $1-1/e$ for monotone submodular maximization with an upper cardinality bound \citep{nemhauser1978analysis}, which is optimal with polynomially many value queries \citep{nemhauser1978best}. With total curvature at most $c$, \citet{sviridenko2017optimal} obtain $1-c/e$ under a matroid constraint and prove that it is optimal even under a cardinality constraint. Their local search uses an auxiliary potential, as does the earlier method of \citet{filmus2014monotone} for submodular functions under a matroid constraint. For $\gamma$-weakly DR functions under a matroid constraint, \citet{lu2022maximizing} and \citet{fu2026poisson} obtain $1-e^{-\gamma}-\epsilon$, without using curvature. Section~\ref{sec:origin-discrete} treats $\gamma$ and $c$ together and attains the optimal coefficient $\rho_{\gamma,c}$ with queries at independent sets only. When every query must be a base, our discrete outer bound gives the smaller coefficient $\ajoint$, which is $1/(1+c)$ for submodular functions. Restricting queries to feasible sets has also been studied for algorithms with limited memory. For arbitrary-order streams, \citet[Theorem~1.1]{norouzifard2018beyond} consider streaming algorithms that evaluate only sets within the cardinality bound $U$. They prove that such an algorithm with approximation factor a constant above $1/2$ must use $\Omega(n/U)$ memory. \citet{feldman2020oneway} show that evaluating infeasible sets beats $1/2$ in one-way communication, with consequences for streaming and robustness. Our discrete outer bound constrains only the sizes of queried sets and places no limit on memory. With an upper bound alone, restricting queries to feasible sets does not lower the worst-case coefficient. Corollary~\ref{cor:cardinality-independent} and Theorem~\ref{cor:independent-converse} show that $\rho_{\gamma,c}$ is attained with queries within the bound and is optimal even for unrestricted queries. For this reason, our outer bound for the smaller coefficient $\ajoint$ restricts queries to sets of size $U$, or to sets of size $U-1$ or $U$, with $U$ growing.

\raggedbottom
\section{Model and Preliminaries}\label{sec:setup}
This section defines the classes of objectives, the queries an algorithm may make, and the measures of performance. It ends with the earlier linearization of \citet{pedramfar2024linear}, whose coefficient Section~\ref{sec:algorithm} improves.

The ambient domain is the box $[0,1]^d$, and the feasible set $K\subseteq[0,1]^d$ is nonempty, compact, and convex. Vector inequalities are coordinatewise, and $x\vee y$ and $x\wedge y$ denote the coordinatewise maximum and minimum of $x$ and $y$. We write $e_i$ for the $i$-th standard basis vector, $\one$ and $\zero$ for the all-ones and all-zeros vectors, $\norm{\cdot}$ for the Euclidean norm, $\dist_\infty$ for the distance induced by the maximum norm, and $\Delta_K$ for the Euclidean diameter of $K$. For a differentiable function $F$ we write $F_i=\partial_iF$ and $F_{ij}=\partial_i\partial_jF$.

\flushbottom
\subsection{Up-concavity, diminishing returns, and curvature}
Two parameters describe the objectives. The parameter $\gamma$ limits how much a partial derivative can increase between ordered points, and the curvature $c$ limits how much it can vary over the whole box. We define two classes with these parameters. The algorithms work on the larger class, which is given by first-order inequalities, and the outer bounds already hold on the smaller class, which is given by partial derivatives. The optimal coefficients are therefore the same for both.

A continuously differentiable function $F:[0,1]^d\to\R_{\ge0}$ is \emph{monotone} if $\nabla F(x)\ge\zero$ for every $x$ in the box. Following \citet{pedramfar2024linear}, it is \emph{$\gamma$-weakly up-concave with respect to its gradient}, for $\gamma\in(0,1]$, if
\begin{equation}\label{eq:upconcave-def}
 \gamma\ip{\nabla F(y)}{y-x}\le F(y)-F(x)
 \le\gamma^{-1}\ip{\nabla F(x)}{y-x}
 \qquad(x\le y).
\end{equation}
For $\gamma=1$, these are the two first-order inequalities for concavity along nonnegative directions. They do not require concavity along directions with both positive and negative coordinates.

For $c\in[0,1]$, the function has \emph{curvature at most $c$} if
\begin{equation}\label{eq:curv-def}
 F_i(x)\ge(1-c)F_i(y)
 \qquad\text{for every }x,y\in[0,1]^d\text{ and }i\in[d].
\end{equation}
This is the derivative form of the curvature used by \citet{fazel2023fast,pedramfar2024linear}. The points $x$ and $y$ in \eqref{eq:curv-def} need not be ordered. Equivalently, with $r=1-c$,
\begin{equation}\label{eq:increment-curvature}
 F(y+z)-F(y)\ge r\bigl(F(x+z)-F(x)\bigr)
\end{equation}
whenever $z\ge\zero$ and the four arguments lie in the box. Indeed, integrating \eqref{eq:curv-def} along $y+tz$ and $x+tz$ proves \eqref{eq:increment-curvature}. Conversely, apply \eqref{eq:increment-curvature} with $z=te_i$, divide by $t>0$, and let $t$ decrease to zero. Continuity of the derivatives extends the resulting inequality to the boundary.

We write $\Ujoint$ for the class of nonnegative, monotone, continuously differentiable functions satisfying \eqref{eq:upconcave-def} and \eqref{eq:curv-def}. The more restrictive diminishing-returns condition is
\begin{equation}\label{eq:weak-def}
 x\le y\quad\Longrightarrow\quad F_i(x)\ge\gamma F_i(y)
 \qquad(i\in[d]).
\end{equation}
A function satisfying \eqref{eq:weak-def} is \emph{$\gamma$-weakly DR-submodular}. For $\gamma=1$, it is DR-submodular. When $F$ is twice continuously differentiable, this means $F_{ij}\le0$ for every $i,j$, including $i=j$. Let $\Fjoint$ denote the nonnegative, monotone, continuously differentiable functions satisfying \eqref{eq:weak-def} and \eqref{eq:curv-def}. All parameters are bounds, so a function may satisfy these conditions with a larger $\gamma$ or a smaller $c$ than specified. All conditions hold on the whole box, including points outside $K$. Feasibility restricts only the queries and the outputs of an algorithm. We use
\[
 r=1-c,\qquad \tau=\max\{\gamma,r\}.
\]

Condition \eqref{eq:curv-def} is imposed for all pairs of points, as in \citet[Section~2]{pedramfar2024linear}. For a DR-submodular function, it is enough to require it when $y\le x$. The ordered condition and \eqref{eq:weak-def} with $\gamma=1$ then give, for arbitrary $x$ and $y$,
\[
 F_i(x)\ge F_i(\one)\ge(1-c)F_i(\zero)\ge(1-c)F_i(y).
\]
For $\gamma<1$, the ordered condition is weaker in general. For example, $F(x)=x+x^2/2$ on $[0,1]$ is $1/2$-weakly DR-submodular and satisfies the ordered condition with $c=0$, whereas \eqref{eq:curv-def} requires $c\ge1/2$.

When $r>\gamma$, curvature strengthens the directional inequalities. The next lemma records this, together with the inclusion of the DR class in the up-concave class and the affine case $c=0$.

\begin{samepage}
\begin{lemma}\label{lem:structure}
The following properties hold.
\begin{enumerate}[label=(\alph*)]
\item Every $F\in\Ujoint$ is $\tau$-weakly up-concave: for $x\le y$,
\begin{equation}\label{eq:directional-tau}
 \tau\ip{\nabla F(y)}{y-x}\le F(y)-F(x)
 \le\tau^{-1}\ip{\nabla F(x)}{y-x}.
\end{equation}
\item $\Fjoint\subseteq\Ujoint$. In fact, every $F\in\Fjoint$ is $\tau$-weakly DR-submodular.
\item If $F\in\Ujoint$ and $c=0$, then
$F(x)=F(\zero)+\ip{\nabla F(\zero)}{x}$ on $[0,1]^d$.
\end{enumerate}
\end{lemma}
\end{samepage}
\begin{proof}
For (a), let $x\le y$ and write $x_t=x+t(y-x)$. If $r=0$, then $\tau=\gamma$, and \eqref{eq:directional-tau} is the defining inequality \eqref{eq:upconcave-def}. Suppose $r>0$. Applying \eqref{eq:curv-def} to $(x_t,y)$ and to $(x,x_t)$ gives
\[
 r\nabla F(y)\le\nabla F(x_t)\le r^{-1}\nabla F(x).
\]
The vector $y-x$ is nonnegative. Taking its inner product with these inequalities and integrating for $0\le t\le1$ therefore yields
\[
 r\ip{\nabla F(y)}{y-x}\le F(y)-F(x)
 \le r^{-1}\ip{\nabla F(x)}{y-x}.
\]
If $r\ge\gamma$, these are the desired bounds with $\tau=r$. If $r<\gamma$, the bounds with $\tau=\gamma$ follow from \eqref{eq:upconcave-def}.

For (b), let $F\in\Fjoint$. The points on the segment satisfy $x\le x_t\le y$, so \eqref{eq:weak-def} gives
\[
 \gamma\nabla F(y)\le\nabla F(x_t)\le\gamma^{-1}\nabla F(x).
\]
Taking the inner product with $y-x$ and integrating proves \eqref{eq:upconcave-def}, hence $F\in\Ujoint$. Also, for any $x\le y$, conditions \eqref{eq:weak-def} and \eqref{eq:curv-def} give both $F_i(x)\ge\gamma F_i(y)$ and $F_i(x)\ge rF_i(y)$. Since $F_i(y)\ge0$ and $\tau=\max\{\gamma,r\}$, the larger of the two lower bounds is $\tau F_i(y)$, and so $F_i(x)\ge\tau F_i(y)$.

For (c), condition \eqref{eq:curv-def} with $c=0$ gives $F_i(x)\ge F_i(y)$ for every pair $x,y$. Interchanging the points proves equality, so the gradient is constant. The fundamental theorem of calculus along the segment from $\zero$ to $x$ gives the stated affine formula.
\end{proof}

Consequently, Section~\ref{sec:algorithm} applies to $\Ujoint$, while the outer bound already holds on its subclass $\Fjoint$. When $\gamma\le1-c$, curvature implies both structural conditions, and the two classes coincide. When $c=0$, a gradient query at any feasible point, followed by linear optimization over $K$, finds an exact maximizer.

\subsection{Queries, outputs, and regret}
The best achievable coefficient depends on where the objective may be queried and on what a query reveals. This subsection specifies both, and then defines approximation, optimal coefficients, and regret.

A \emph{value-and-gradient query} at $x$ returns $(F(x),\nabla F(x))$, including the full gradient when $x$ lies on the boundary of the box. For $\eta\ge0$ and $x\in[0,1]^d$, write
\[
 \mathcal N_\eta(x)=\{x'\in[0,1]^d:\norm{x'-x}_\infty\le\eta\}.
\]
A \emph{local oracle of radius $\eta>0$} may return any information determined by the restriction of $F$ to $\mathcal N_\eta(x)$, including the restriction itself. Two functions that agree on $\mathcal N_\eta(x)$ therefore give the same response at $x$. The response may include the value and all derivatives of every order that exist at $x$. The achievability results for continuous objectives use only value-and-gradient queries. The local oracle of \citet{mualem2023resolving} reveals the objective on an arbitrarily small neighborhood of the query point. A larger radius gives the algorithm more information, so an outer bound for a positive radius also holds for their oracle and for value-and-gradient queries.

Statements about optimal coefficients use the following convention. Unless a radius is stated, a coefficient is optimal for value-and-gradient queries and for oracles that reveal the objective on an arbitrarily small neighborhood of the query point. For an oracle of the second kind, two functions that agree on some neighborhood of $x$ in $[0,1]^d$, however small, give the same response at $x$. For each $\epsilon>0$, we prove the outer bound with additive term $\epsilon$ even for a local oracle of some radius $\eta_\epsilon>0$, which depends on $\gamma$, $c$, and $\epsilon$ but not on the dimension. Here the radius is chosen after $\epsilon$. A local oracle whose radius is the same for every $\epsilon$ can reveal, at a feasible point, the objective at infeasible points at a fixed distance from $K$. Our results do not determine the optimal coefficient for such an oracle.

Queries are restricted to $K$, or to the enlarged region
\begin{equation}\label{eq:query-region}
 \Qeta(K)=\{x\in[0,1]^d:\dist_\infty(x,K)\le\eta\}
\end{equation}
for a given $\eta\ge0$. The distance $\eta$ in \eqref{eq:query-region} limits where a query may be placed, whereas the radius of a local oracle limits what the query reveals. For $\eta=0$ this region is $K$ itself, and for $\eta=1$ it is the whole box. Section~\ref{sec:origin-converse} uses the latter case for queries that may be infeasible. Outputs and played actions always belong to $K$. The set $K$ is public and does not depend on $F$, and the algorithm may use membership, separation, linear optimization, and Euclidean projection for $K$ without charge.

Computation between queries is unlimited. The algorithm's query and output rules are measurable functions of its random seed and of the responses received so far. They are defined on every sequence of responses, including sequences that no admissible objective produces. On every such sequence they respect the query budget, issue queries only in the permitted region, and return a point of $K$. The proofs of the outer bounds run the algorithm on responses that no admissible objective produces, and this convention makes such a run well defined.

When $K$ has a coordinatewise least point $x_0$, the continuous achievability results of Section~\ref{sec:origin} also apply after a change of coordinates. Delete coordinates with $x_{0,i}=1$, which are fixed throughout $K$, and use $x_i=x_{0,i}+(1-x_{0,i})z_i$ in the remaining coordinates. The transformed feasible set lies in a unit box and contains the origin. This map preserves coordinatewise order, and the chain rule shows that \eqref{eq:upconcave-def}, \eqref{eq:weak-def}, and \eqref{eq:curv-def} retain their parameters. Thus queries on the segment from the origin to a point in the transformed problem become queries at the feasible points $x_0+t(x-x_0)$, $t\in[0,1]$, with $F(x_0)$ as the baseline value. The hard sets in Section~\ref{sec:converse} have no coordinatewise least point.

In the offline problem, the algorithm returns a random point $X\in K$, and an \emph{$\alpha$-approximation with additive error $\xi\ge0$} means $\E F(X)\ge\alpha\OPT(F,K)-\xi$, where $\OPT(F,K)=\max_{x\in K}F(x)$. A coefficient $\alpha$ is \emph{achievable} if, for every $\xi>0$, an algorithm with queries in the permitted region attains an $\alpha$-approximation with additive error $\xi$. The number of its queries must be polynomial in $d$, $1/\xi$, the diameter of $K$, and a bound on the norms of the gradient observations. An achievable coefficient is \emph{optimal}, in the worst case over a class of objectives and a family of feasible sets, if no larger coefficient is achievable for them. The outer bounds hold on instances normalized to have optimum one and gradient norm at most one. On these instances an additive error $\xi$ is a multiplicative loss of $\xi$ in the coefficient.

In the online problem, an oblivious adversary fixes $F_1,\ldots,F_T$ in advance. In round $t$ the learner plays $x_t\in K$ and then receives local-oracle responses of $F_t$ at permitted query points of its choice. The total number of queries over all rounds is the query budget. The learner observes $F_t$ only through these responses. In particular, the reward $F_t(x_t)$ is not revealed without a query, and every query counts toward the budget. The \emph{$\alpha$-regret} is
\begin{equation}\label{eq:regret}
 \Reg_\alpha(T)=\alpha\max_{y\in K}\sum_{t=1}^T F_t(y)
                  -\E\sum_{t=1}^T F_t(x_t).
\end{equation}
In the achievability results with feasible queries, both queries and played actions lie in $K$, and a query point $q_t$ may differ from the played action $x_t$. Following \citet{pedramfar2024linear}, \emph{semi-bandit feedback} is a gradient observation at $x_t$ and \emph{bandit feedback} is a value observation at $x_t$. In these two models the learner observes the objective only where it plays. The conversions in Sections~\ref{sec:algorithm} and~\ref{sec:origin-achievable} respect this restriction, and their regret counts every played action, including exploration rounds.

Regret scales with the objective, since $MF\in\Fjoint$ whenever $F\in\Fjoint$ and $M>0$. For $M>0$, let $\Ujoint(M)$ and $\Fjoint(M)$ denote the respective subclasses with $\norm{\nabla F(x)}\le M$ for all $x\in[0,1]^d$. Let $\eta\ge0$. An online algorithm has a \emph{polynomial $\alpha$-regret guarantee on $\Fjoint(M)$ with queries in $\Qeta(K)$} if there are a fixed $\sigma>0$ and polynomials $P_1,P_2$, possibly depending on $\gamma$, $c$, $M$, and $\eta$, with the following property. For every dimension $d$, every feasible set $K\subseteq[0,1]^d$ in the family under consideration, every $T$, and every sequence $F_1,\ldots,F_T\in\Fjoint(M)$ on $[0,1]^d$, all queries lie in $\Qeta(K)$, the total query budget is at most $P_1(d,T)$, and $\Reg_\alpha(T)\le P_2(d)\,T^{1-\sigma}$.

\subsection{The previous linearization bound}
An inequality that bounds $\alpha F(y)-F(x)$ by a directional derivative at $x$ allows first-order algorithms to optimize a nonconcave objective with an approximation coefficient $\alpha$. \citet[Section~3]{pedramfar2024linear} call a class of functions \emph{upper-linearizable} over $K$, with coefficient $\alpha$, constant $b>0$, vector field $\mathfrak g$, and action map $h:K\to K$, if
\begin{equation}\label{eq:upper-linearizable}
 \alpha F(y)-F(h(x))\le b\,\ip{\mathfrak g(F,x)}{y-x}
\end{equation}
for every $F$ in the class and all $x,y\in K$. In this paper $h$ is always the identity map.

The next lemma gives such an inequality for $\Ujoint$. It is the $\mu=0$ case of \citet[Lemma~1]{pedramfar2024linear}, with the gradient $\nabla F$ as the vector field in their definition of up-concavity. Curvature is equivalent to their increment condition by \eqref{eq:increment-curvature}.

\begin{lemma}[{\citealp[Lemma~1]{pedramfar2024linear}}]\label{lem:cited}
For $F\in\Ujoint$ and all $x,y\in[0,1]^d$,
\begin{equation}\label{eq:cited-linearization}
 \frac{\gamma^2}{1+c\gamma^2}F(y)-F(x)
 \le\frac{\gamma}{1+c\gamma^2}\ip{\nabla F(x)}{y-x}.
\end{equation}
\end{lemma}
By Lemma~\ref{lem:structure}(a), $\gamma$ can be replaced by $\tau$, giving the coefficient $\tau^2/(1+c\tau^2)$. For weakly DR-submodular functions, the case $c=1$ is the guarantee of \citet{hassani2017gradient,chen2018online}, and the case $\gamma=1$ is the curvature-dependent guarantee of \citet{fazel2023fast}.

\section{Achievability over General Convex Sets}\label{sec:algorithm}
This section shows that the coefficient $\ajoint$ is achievable over every compact convex set with feasible queries only, both offline and online. The main step is a new inequality between $F(y)$, $F(x)$, and $\nabla F(x)$, proved in Section~\ref{sec:linearization}. Sections~\ref{sec:semibandit} and~\ref{sec:bandit} combine it with the reductions of \citet{pedramfar2024linear} to obtain regret bounds with gradient feedback and with value feedback. Section~\ref{sec:converse} proves that the coefficient cannot be improved.

Throughout this section, $K\subseteq[0,1]^d$ is an arbitrary compact convex set, which need not contain $\zero$, and every query lies in $K$.

\subsection{A linearization with the optimal coefficient}\label{sec:linearization}
First-order methods for a concave function $F$ rely on the inequality $F(y)-F(x)\le\ip{\nabla F(x)}{y-x}$. The objectives here need not be concave. Theorem~\ref{thm:linearization} gives a substitute in which $F(y)$ is multiplied by $\ajoint$ and the inner product by a positive constant. It has two uses. Every constrained stationary point attains the coefficient $\ajoint$ (Corollary~\ref{cor:stationary}), and an online algorithm for linear rewards yields bounds on the $\ajoint$-regret (Section~\ref{sec:semibandit}).

In addition to $\ajoint$ in \eqref{eq:intro-coefficient}, define
\begin{equation}\label{eq:joint-b}
\bjoint=\frac{\ajoint}{\tau}=\frac{\tau}{1+\tau^2-r\tau}.
\end{equation}
Since $\tau\ge r$, the common denominator satisfies $1+\tau^2-r\tau=1+\tau(\tau-r)\ge1$. Hence $0<\bjoint\le\tau\le1$, and $0<\ajoint\le1$ because $r\tau\le1$.

The next theorem bounds $F(y)$ by the value and gradient of $F$ at $x$. Its term with $F(x\wedge y)$ produces the baseline $F(\zero)$ in the guarantees that follow.

\begin{theorem}\label{thm:linearization}
For $F\in\Ujoint$ and all $x,y\in[0,1]^d$,
\begin{equation}\label{eq:new-linearization}
 \ajoint F(y)+(1-\ajoint)F(x\wedge y)-F(x)
 \le\bjoint\ip{\nabla F(x)}{y-x}.
\end{equation}
In particular, $\ajoint F(y)-F(x)\le\bjoint\ip{\nabla F(x)}{y-x}$.
\end{theorem}
\begin{proof}
Fix $x,y\in[0,1]^d$ and put $z=x\wedge y$, $v_1=x-z$, and $v_2=y-z$. Both $v_1$ and $v_2$ are nonnegative. Coordinatewise, $\max\{x_i,y_i\}=x_i+y_i-\min\{x_i,y_i\}$, so
\begin{equation}\label{eq:lattice}
 x\vee y=x+v_2=y+v_1,\qquad y-x=v_2-v_1.
\end{equation}
Put $g_1=\ip{\nabla F(x)}{v_1}$ and $g_2=\ip{\nabla F(x)}{v_2}$. Both are nonnegative by monotonicity, and \eqref{eq:lattice} gives
\begin{equation}\label{eq:g-difference}
 g_2=\ip{\nabla F(x)}{y-x}+g_1.
\end{equation}

Since $z\le x$ and $x-z=v_1$, the lower bound in \eqref{eq:directional-tau} applied to the pair $z\le x$ gives
\begin{equation}\label{eq:lin-meet}
 F(x)-F(z)\ge\tau g_1.
\end{equation}
By \eqref{eq:lattice}, $(x\vee y)-x=v_2$. The upper bound in \eqref{eq:directional-tau} applied to the pair $x\le x\vee y$ gives
\begin{equation}\label{eq:lin-join}
 F(x\vee y)-F(x)\le\tau^{-1}g_2.
\end{equation}
For the third inequality, the segment $y+tv_1$, $t\in[0,1]$, runs from $y$ to $x\vee y$ by \eqref{eq:lattice}, so
\[
 F(x\vee y)-F(y)=\int_0^1\ip{\nabla F(y+tv_1)}{v_1}\,dt.
\]
Condition \eqref{eq:curv-def} with the pair $(y+tv_1,x)$ gives $\nabla F(y+tv_1)\ge r\nabla F(x)$ coordinatewise. The points $y+tv_1$ and $x$ need not be ordered, and this is the step that uses curvature for unordered pairs. Since $v_1\ge0$, the integrand is at least $r g_1$, and therefore
\begin{equation}\label{eq:lin-curv}
 F(x\vee y)-F(y)\ge r g_1.
\end{equation}

Subtracting \eqref{eq:lin-curv} from \eqref{eq:lin-join} gives $F(y)-F(x)\le\tau^{-1}g_2-rg_1$. Substituting \eqref{eq:g-difference} for $g_2$,
\begin{equation}\label{eq:lin-combined}
 F(y)\le F(x)+\tau^{-1}\ip{\nabla F(x)}{y-x}+(\tau^{-1}-r)g_1.
\end{equation}
The coefficient $\tau^{-1}-r=(1-r\tau)/\tau$ is nonnegative because $r\tau\le1$. By \eqref{eq:lin-meet}, $g_1\le\tau^{-1}(F(x)-F(z))$, and so \eqref{eq:lin-combined} implies
\[
 F(y)\le F(x)+\tau^{-1}\ip{\nabla F(x)}{y-x}+\frac{1-r\tau}{\tau^2}\bigl(F(x)-F(z)\bigr).
\]
Multiplying by $\tau^2$ and moving the terms in $F(x)$ and $F(z)$ to the appropriate sides,
\[
 \tau^2F(y)+(1-r\tau)F(z)\le(1+\tau^2-r\tau)F(x)+\tau\ip{\nabla F(x)}{y-x}.
\]
Divide by $1+\tau^2-r\tau>0$. Since $\tau^2/(1+\tau^2-r\tau)=\ajoint$ and $(1-r\tau)/(1+\tau^2-r\tau)=1-\ajoint$, the result is \eqref{eq:new-linearization}. The second statement follows because $1-\ajoint\ge0$ and $F(z)\ge0$.
\end{proof}

Only the gradient at $x$ enters \eqref{eq:new-linearization}. The points $x\wedge y$, $x\vee y$, and $y+tv_1$ need not be feasible, and the algorithms do not query them. The value $F(x\wedge y)$ has a nonnegative coefficient in \eqref{eq:new-linearization}, so it can be dropped.

Write $\mathcal G_K(x)=\max_{y\in K}\ip{\nabla F(x)}{y-x}$, and let $\Pi_K$ denote Euclidean projection onto $K$. A point $x\in K$ is a constrained stationary point if $\mathcal G_K(x)=0$, that is, if $\ip{\nabla F(x)}{y-x}\le0$ for every $y\in K$.

At a constrained stationary point $x$, the inner product on the right side of \eqref{eq:new-linearization} is nonpositive for every $y\in K$. Theorem~\ref{thm:linearization} then shows that $x$ attains the coefficient $\ajoint$, up to a nonnegative baseline term.

\begin{corollary}[Stationary points]\label{cor:stationary}
Let $F\in\Ujoint$ and $x\in K$. If
\[
 \ip{\nabla F(x)}{y-x}\le0\qquad\text{for every }y\in K,
\]
then
\begin{equation}\label{eq:certificate}
 F(x)\ge\ajoint\OPT(F,K)+(1-\ajoint)F(\zero).
\end{equation}
In particular, \eqref{eq:certificate} holds if $\nabla F(x)=\zero$, or if $x=\Pi_K(x+\zeta\nabla F(x))$ for some $\zeta>0$.
\end{corollary}
\begin{proof}
Let $x^*$ maximize $F$ over $K$. The stationary-point condition gives $\ip{\nabla F(x)}{x^*-x}\le0$, so Theorem~\ref{thm:linearization} implies
\[
 F(x)\ge\ajoint F(x^*)+(1-\ajoint)F(x\wedge x^*).
\]
Monotonicity gives $F(x\wedge x^*)\ge F(\zero)$, proving \eqref{eq:certificate}. A zero gradient satisfies the required inner-product inequalities. If $x=\Pi_K(x+\zeta\nabla F(x))$, the defining variational inequality for Euclidean projection is $\ip{\zeta\nabla F(x)}{y-x}\le0$ for every $y\in K$. Division by $\zeta>0$ gives the same condition.
\end{proof}

Next we compare $\ajoint$ with the coefficient $\tau^2/(1+c\tau^2)$ obtained from Lemma~\ref{lem:cited}, and we evaluate $\ajoint$ in three special cases.

\begin{proposition}[Comparison with the previous coefficient]\label{cor:improvement}
Let $\tau^2/(1+c\tau^2)$ be the coefficient that Lemma~\ref{lem:cited} gives with $\tau$ in place of $\gamma$. The gain of $\ajoint$ over it is given by \eqref{eq:intro-general-gain}, and it is positive when $0<c<1$ and $\gamma<1$. Moreover, $\ajoint$ equals $\gamma^2/(1+\gamma^2)$ when $c=1$, $1/(1+c)$ when $\gamma=1$, and $(1-c)^2$ when $\gamma\le1-c$.
\end{proposition}
\begin{proof}
The denominators in \eqref{eq:intro-general-gain} are positive. Over the common denominator, the numerator of the difference is $\tau^2\bigl[(1+c\tau^2)-(1+\tau^2-r\tau)\bigr]=\tau^2(c\tau^2-\tau^2+r\tau)$. Since $c=1-r$, the last factor equals $-r\tau^2+r\tau=r\tau(1-\tau)$. Hence
\[
 \ajoint-\frac{\tau^2}{1+c\tau^2}
 =\frac{\tau^2\bigl(c\tau^2-\tau^2+r\tau\bigr)}{(1+\tau^2-r\tau)(1+c\tau^2)}
 =\frac{r\tau^3(1-\tau)}{(1+\tau^2-r\tau)(1+c\tau^2)}.
\]
If $0<c<1$ and $\gamma<1$, then $0<r<1$ and $0<\tau<1$, so the numerator is positive.

We evaluate the three special cases. For $c=1$, we have $r=0$ and $\tau=\gamma$, so $\ajoint=\gamma^2/(1+\gamma^2)$.

For $\gamma=1$, we have $\tau=1$. The denominator of $\ajoint$ is $2-r=1+c$, so $\ajoint=1/(1+c)$.

For $\gamma\le1-c=r$, we have $\tau=r$. The denominator is $1+r^2-r^2=1$, so $\ajoint=r^2=(1-c)^2$.
\end{proof}

The outer bound in Section~\ref{sec:converse} uses the derivative of $\Afun(t,r)=t^2/(1+t^2-rt)$ in $t$: for $r\le t\le1$ and $t>0$,
\begin{equation}\label{eq:coefficient-derivative}
 \frac{\partial\Afun(t,r)}{\partial t}
 =\frac{t(2-rt)}{(1+t^2-rt)^2}\in(0,2].
\end{equation}
Here $2-rt\ge1$, while $t(2-rt)\le2$ and $1+t^2-rt=1+t(t-r)\ge1$. These inequalities establish both bounds in \eqref{eq:coefficient-derivative}.

\subsection{Semi-bandit feedback}\label{sec:semibandit}
This subsection treats an online learner that observes one gradient per round, at the point it plays. Corollary~\ref{thm:upper} bounds its $\ajoint$-regret by $O(\sqrt T)$ on every interval of rounds and also bounds its dynamic regret, without knowledge of $\gamma$ or $c$. Repeating one objective then gives the offline guarantee \eqref{eq:offline-average}.

The online methods below use the reduction Online Maximization By Quadratization (OMBQ) of \citet{pedramfar2024linear}, without its optional quadratic term. Given an online linear optimization algorithm $\mathcal A$, OMBQ plays the point $x_t$ chosen by $\mathcal A$, queries a gradient estimate $g_t$ of $F_t$ at $x_t$, and passes $g_t$ to $\mathcal A$ as its linear reward vector. The update rule of $\mathcal A$ is unchanged.

If $K$ is a single point, that point is optimal and no query is needed, so assume $\Delta_K>0$. In addition to static regret \eqref{eq:regret}, define, for an interval $I=[a,b]\subseteq[T]$ and a deterministic comparator sequence $u=(u_1,\ldots,u_T)\in K^T$,
\begin{align}
 \Reg_\alpha(I)
 &=\alpha\max_{y\in K}\sum_{t=a}^bF_t(y)
      -\E\sum_{t=a}^bF_t(x_t),\label{eq:interval-regret}\\
 \operatorname{DReg}_\alpha(u)
 &=\alpha\sum_{t=1}^TF_t(u_t)-\E\sum_{t=1}^TF_t(x_t),
 &P_T(u)&=\sum_{t=1}^{T-1}\norm{u_{t+1}-u_t}.\label{eq:dynamic-regret}
\end{align}
The adaptive regret considered here is $\operatorname{AReg}_\alpha(T)=\max_{1\le a\le b\le T}\Reg_\alpha([a,b])$, as in \citet{pedramfar2024linear}. The maximum over intervals is outside the expectation, and the bound below depends on the full horizon $T$.

For dynamic regret we use Improved Ader \citep{zhang2018adaptive}, an online linear optimization method whose guarantee against a moving comparator does not require the path length $P_T(u)$ as an input.

Summing the inequality of Theorem~\ref{thm:linearization} over rounds bounds the $\ajoint$-regret by $\bjoint$ times the regret of an online linear optimization algorithm that receives the gradients as linear rewards. Projected gradient ascent is used for static and interval regret, and Improved Ader for dynamic regret.

\begin{corollary}[Semi-bandit regret]\label{thm:upper}\label{cor:semibandit}
Let $F_1,\ldots,F_T\in\Ujoint$ be fixed in advance. Suppose the observation at the played point satisfies
\[
 \E[\ip{g_t}{y-x_t}\mid\mathcal H_t]=\ip{\nabla F_t(x_t)}{y-x_t}\quad(y\in K),\qquad
 \norm{g_t}\le B_1\quad\text{almost surely},
\]
where $\mathcal H_t$ contains the history and the choice of $x_t$, and $B_1>0$ is a known bound. The first condition holds if $g_t$ is a conditionally unbiased estimate of $\nabla F_t(x_t)$ or of its projection onto $\operatorname{span}(K-K)$.
\begin{enumerate}[label=(\alph*)]
\item OMBQ with projected online gradient ascent,
\begin{equation}\label{eq:pga-update}
 x_{t+1}=\Pi_K(x_t+\zeta g_t),\qquad
 \zeta=\frac{\Delta_K}{B_1\sqrt T},
\end{equation}
satisfies, for every interval $I\subseteq[T]$,
\begin{equation}\label{eq:upper-regret}
 \Reg_{\ajoint}(I)
 \le\bjoint \Delta_K B_1\sqrt T.
\end{equation}
Thus both static and adaptive $\ajoint$-regret are at most $\bjoint \Delta_K B_1\sqrt T$.
\item OMBQ with Improved Ader satisfies, for every comparator sequence $u\in K^T$,
\begin{equation}\label{eq:dynamic-semibandit}
 \operatorname{DReg}_{\ajoint}(u)
 \le O_K\!\left(\bjoint B_1\sqrt{T(1+P_T(u))}\right).
\end{equation}
The constant in $O_K$ may depend on the diameter of $K$, but not on $T$, $u$, $\gamma$, or $c$.
\end{enumerate}
Both algorithms use one feasible gradient observation per round. Their updates do not require $\gamma$ or $c$.
\end{corollary}
\begin{proof}
Theorem~\ref{thm:linearization}, together with $F(x\wedge y)\ge0$ and $1-\ajoint\ge0$, gives
\[
 \ajoint F(y)-F(x)\le\bjoint\ip{\nabla F(x)}{y-x}\qquad(x,y\in[0,1]^d).
\]
Hence $\Ujoint$ is upper-linearizable in the sense of \citet[Section~3]{pedramfar2024linear}, with coefficient $\ajoint$, constant $\bjoint$, vector field $\nabla F$, and the identity map.

We transfer the regret to linear rewards. Let $I\subseteq[T]$ be an interval and $u\in K^T$ a comparator sequence, both fixed before the first round. For $t\in I$, apply the last inequality with $F=F_t$, $y=u_t$, and $x=x_t$. The assumption on $g_t$ with $y=u_t$ then gives
\[
 \ajoint F_t(u_t)-F_t(x_t)\le\bjoint\ip{\nabla F_t(x_t)}{u_t-x_t}
 =\bjoint\,\E[\ip{g_t}{u_t-x_t}\mid\mathcal H_t].
\]
Taking expectations and summing over $t\in I$,
\begin{equation}\label{eq:ombq-transfer}
 \ajoint\sum_{t\in I}F_t(u_t)-\E\sum_{t\in I}F_t(x_t)
 \le\bjoint\,\E\sum_{t\in I}\ip{g_t}{u_t-x_t}.
\end{equation}
Thus the $\ajoint$-regret is at most $\bjoint$ times the regret of the base algorithm against the linear rewards $y\mapsto\ip{g_t}{y-x_t}$, whose vectors have norm at most $B_1$. This is the reduction of \citet[Theorem~1]{pedramfar2024linear}, and their Corollaries~7 and~8 use it in the same way for adaptive and dynamic regret.

For part (a), the projected-gradient inequality in the proof of \citet[Theorem~1]{zinkevich2003online}, applied from round $a$ through round $b$, states that for every $y\in K$,
\begin{align*}
 \sum_{t=a}^b\ip{g_t}{y-x_t}
 &\le\frac{\norm{x_a-y}^2-\norm{x_{b+1}-y}^2}{2\zeta}
       +\frac\zeta2\sum_{t=a}^b\norm{g_t}^2\\
 &\le\frac{\Delta_K^2}{2\zeta}+\frac{\zeta B_1^2(b-a+1)}2
 \le \Delta_K B_1\sqrt T.
\end{align*}
The first inequality telescopes the squared distances to $y$. The second drops the term $-\norm{x_{b+1}-y}^2$ and uses $\norm{x_a-y}\le\Delta_K$ and $\norm{g_t}\le B_1$. For the third, the step size in \eqref{eq:pga-update} and $b-a+1\le T$ bound each of the two terms by $\Delta_KB_1\sqrt T/2$. Multiplying by $\bjoint$ proves \eqref{eq:upper-regret}, and maximizing over intervals gives the adaptive claim.

For part (b), Improved Ader has linear-reward regret $O_K(B_1\sqrt{T(1+P_T(u))})$ against adaptively chosen vectors of norm at most $B_1$ \citep[Theorem~10]{pedramfar2024linear}. The observed $g_t$ may depend on $x_t$, which is permitted in that bound. Multiplying by $\bjoint$ proves \eqref{eq:dynamic-semibandit}.
\end{proof}

With exact gradients, part~1 of \citet[Theorem~1]{pedramfar2024linear} applies instead. Then $B_1$ can be replaced by a gradient bound $M$, and the bounds hold pathwise. They hold for every realized sequence of objectives, including one chosen adaptively, with the comparator taken in hindsight for that sequence.

Algorithm~\ref{alg:online} in Section~\ref{sec:origin-achievable} lists the steps of the method in (a), together with its variant for sets that contain the origin.

Repeating one objective turns these regret bounds into offline guarantees. The online-to-batch conversion of \citet[Section 5]{pedramfar2024linear} runs the online method with $F_t=F$ for $T$ rounds, draws an independent uniform index $J\in\{1,\ldots,T\}$, and returns $X=x_J$. Thus $\E F(X)=T^{-1}\sum_{t=1}^T\E F(x_t)$, and dividing \eqref{eq:upper-regret} with $I=[1,T]$ by $T$ gives
\begin{equation}\label{eq:offline-average}
 \E F(X)\ge\ajoint\OPT(F,K)-\frac{\bjoint\Delta_K B_1}{\sqrt T}.
\end{equation}
Since $\bjoint\le1$, additive error $\xi>0$ is reached after $\lceil\Delta_K^2B_1^2/\xi^2\rceil$ feasible gradient queries without knowledge of $\gamma$ or $c$, as in \citet[Theorem 8]{pedramfar2024linear} with one query per round and regret of order $\sqrt T$. If exact objective values can be queried, the final uniform draw can be avoided: query $F$ at the $T$ iterates and return one of largest value. This keeps the expected guarantee. It needs no further queries if each response already includes the exact value at $x_t$, and at most $T$ additional value queries otherwise. The whole procedure is deterministic only when the gradient observations are exact.

\subsection{Bandit feedback via smoothing}\label{sec:bandit}
With bandit feedback, the learner observes only a value of $F_t$ at its played point. This subsection shows that weaker feedback changes the rate but not the coefficient. The $\ajoint$-regret is of order $T^{3/4}$ with one value per round (Corollary~\ref{cor:bandit}) and of order $\sqrt T$ with two exact values (Corollary~\ref{cor:two-point}). Both results estimate gradients from values.

 The semi-bandit-to-bandit (STB) reduction of \citet[Algorithm~6 and Theorem~5]{pedramfar2024linear} runs the semi-bandit method on $K$ and feeds it gradient estimates for a shrunken and smoothed version of each objective, so it needs \eqref{eq:new-linearization} for that version. The set $K$ may have empty interior, and the smoothing is therefore taken within the affine hull of $K$.

Let $V=\operatorname{span}(K-K)$ and $d_V=\dim V\ge1$. For the bandit algorithms, assume that an orthonormal basis of $V$, a point $x_\circ\in\operatorname{relint}(K)$, and a radius $r_K>0$ are available, with
\[
 x_\circ+r_K\mathbb B_V\subseteq K,\qquad
 \mathbb B_V=\{v\in V:\norm v\le1\}.
\]
These are geometric data for $K$ and are independent of the objectives. For $0<\delta<r_K$, put $\theta_\delta=1-\delta/r_K$ and $\mathcal S_\delta(x)=\theta_\delta x+(1-\theta_\delta)x_\circ$. Define the shrunken and smoothed function on the entire ambient box by
\begin{equation}\label{eq:smoothed-function}
 F_\delta(x)=\E_{v\sim\operatorname{Unif}(\mathbb B_V)}
                   F\bigl(\mathcal S_\delta(x)+\delta v\bigr),
 \qquad x\in[0,1]^d.
\end{equation}
The choice of the relative ball makes this a well-defined extension to the box: its argument is $\theta_\delta x+(1-\theta_\delta)(x_\circ+r_K v)$, a convex combination of two points in $[0,1]^d$. This is the extension of the smoothed function to the box in \citet[Remark~1]{pedramfar2024linear}.

Smoothing keeps each objective in $\Ujoint$ by \citet[Remark~1]{pedramfar2024linear}. The next lemma combines this fact with Theorem~\ref{thm:linearization}.

\begin{lemma}[Linearization of the smoothed objectives]\label{cor:smoothing}
If $F\in\Ujoint$, then $F_\delta\in\Ujoint$ and
\begin{equation}\label{eq:smoothed-linearization}
 \ajoint F_\delta(y)-F_\delta(x)
 \le\bjoint\ip{\nabla F_\delta(x)}{y-x}
 \qquad(x,y\in[0,1]^d).
\end{equation}
\end{lemma}
\begin{proof}
The function $F$ is nonnegative and monotone, and it satisfies \eqref{eq:upconcave-def} and \eqref{eq:curv-def} on the whole box. It is also Lipschitz, because its gradient is continuous on this compact set. These are the assumptions of \citet[Remark~1]{pedramfar2024linear}, with $F$ itself as the extension to the box and with strong-concavity parameter $\mu=0$. The remark shows that $F_\delta$ is again nonnegative and monotone, that it satisfies \eqref{eq:upconcave-def} and \eqref{eq:curv-def} with the same $\gamma$ and $c$, and that
\[
 \nabla F_\delta(x)=\theta_\delta\,\E_{v\sim\operatorname{Unif}(\mathbb B_V)}\nabla F\bigl(\mathcal S_\delta(x)+\delta v\bigr).
\]
Since $\nabla F$ is continuous on the box, this gradient is continuous. Hence $F_\delta\in\Ujoint$, and Theorem~\ref{thm:linearization} applied to $F_\delta$ proves \eqref{eq:smoothed-linearization}.
\end{proof}

The STB learner maintains a base point $x_t\in K$, samples $v_t$ freshly and uniformly on the unit sphere of $V$ conditional on the preceding history, and plays
\begin{equation}\label{eq:bandit-action}
 z_t=\mathcal S_\delta(x_t)+\delta v_t\in K.
\end{equation}
Let $\mathcal H_t$ now contain the history and $x_t$ before $v_t$ is sampled. For a value observation $Y_t$ with $\E[Y_t\mid\mathcal H_t,v_t]=F_t(z_t)$ and $\abs{Y_t}\le B_0$ for some $B_0>0$, it returns
\begin{equation}\label{eq:bandit-estimator}
 \widehat g_t=\frac{\theta_\delta d_V}{\delta}Y_tv_t
\end{equation}
to the linear algorithm inside OMBQ. The ball-smoothing identity in the proof of \citet[Theorem 5]{pedramfar2024linear} gives
\begin{equation}\label{eq:bandit-unbiased}
 \E[\widehat g_t\mid\mathcal H_t]
 =\Pi_V\nabla(F_t)_\delta(x_t),\qquad
 \norm{\widehat g_t}\le\frac{d_VB_0}{\delta}.
\end{equation}
Here $\Pi_V$ is orthogonal projection onto $V$. Because $y-x\in V$ for $x,y\in K$, projecting the gradient does not change the inner product in \eqref{eq:smoothed-linearization}.

The cost of smoothing is bounded in \citet[Theorems~5 and~6]{pedramfar2024linear}. Let $0<\alpha\le1$, and let $\norm{\nabla F_t}\le M$ on $[0,1]^d$ for every $t$. Against every comparator sequence, the $\alpha$-regret of the converted algorithm is at most the $\alpha$-regret of its base algorithm on the smoothed objectives $(F_t)_\delta$ plus
\begin{equation}\label{eq:smoothing-cost}
 C_K\delta MT,\qquad C_K=3+\frac{2\Delta_K}{r_K}.
\end{equation}
Their proof gives the same additive term for the regret over every interval of rounds. The bound covers STB and the conversions with separate value queries that are used below.

Feeding these estimates to the semi-bandit methods of Corollary~\ref{thm:upper} gives the following bounds.

\begin{corollary}[Bandit regret]\label{cor:bandit}
Let $F_1,\ldots,F_T\in\Ujoint$ be fixed in advance, with $\norm{\nabla F_t}\le M$ on $[0,1]^d$. Suppose the value observation $Y_t$ at the played point $z_t$ satisfies $\E[Y_t\mid\mathcal H_t,v_t]=F_t(z_t)$ and $\abs{Y_t}\le B_0$ for a known $B_0>0$. Use \eqref{eq:bandit-action}--\eqref{eq:bandit-estimator} with $\delta=\min\{r_K/2,T^{-1/4}\}$.
\begin{enumerate}[label=(\alph*)]
\item STB applied to OMBQ with projected online gradient ascent has static and adaptive $\ajoint$-regret
\begin{equation}\label{eq:bandit-adaptive}
 O_K\!\left((\bjoint d_VB_0+M)T^{3/4}\right).
\end{equation}
\item STB applied to OMBQ with Improved Ader has, for every comparator sequence $u\in K^T$, dynamic $\ajoint$-regret
\begin{equation}\label{eq:bandit-dynamic}
 O_K\!\left((\bjoint d_VB_0+M)T^{3/4}\sqrt{1+P_T(u)}\right).
\end{equation}
\end{enumerate}
Both algorithms observe one value at the played feasible point in each round. The constants may depend on $\Delta_K$ and $r_K$, but not on $T$, $u$, $\gamma$, or $c$.
\end{corollary}
The proof applies Corollary~\ref{thm:upper} to the smoothed objectives and adds the smoothing cost \eqref{eq:smoothing-cost}. It is in Appendix~\ref{app:bandit}.

Exact values at two feasible points per round give the rate of the gradient methods. We use the two-point conversion FOTZO-2P of \citet[Algorithm~7 and Theorem~6]{pedramfar2024linear}, which plays $x_t$ and draws $v_t$ freshly and uniformly on the unit sphere of $V$. The points $z_t^\pm=\mathcal S_\delta(x_t)\pm\delta v_t=\theta_\delta x_t+(1-\theta_\delta)(x_\circ\pm r_Kv_t)$ lie in $K$ by convexity. From the values at these points it forms the estimator
\begin{equation}\label{eq:two-point-estimator}
 \widehat g_t=\frac{\theta_\delta d_V}{2\delta}\bigl(F_t(z_t^+)-F_t(z_t^-)\bigr)v_t.
\end{equation}
Because the two values are exact, the norm of this estimator does not grow as $\delta$ decreases, and $\delta$ can be of order $1/T$. Feeding the estimator to the semi-bandit methods of Corollary~\ref{thm:upper} gives regret of order $\sqrt T$, as for exact gradients.

\begin{corollary}[Two-point value queries]\label{cor:two-point}
Let $F_1,\ldots,F_T\in\Ujoint$ be fixed in advance. Suppose that $\norm{\nabla F_t}\le M$ on $[0,1]^d$ and that the exact values of $F_t$ can be queried at two points of $K$ in each round. The learner plays $x_t$ and passes \eqref{eq:two-point-estimator} to OMBQ, with
\[
 \delta=\min\Bigl\{\frac{r_K}2,\frac1{C_KT}\Bigr\},\qquad C_K=3+\frac{2\Delta_K}{r_K}.
\]
\begin{enumerate}[label=(\alph*)]
\item With projected online gradient ascent, the static $\ajoint$-regret is at most
\[
 \bjoint\Delta_Kd_VM\sqrt T+M.
\]
\item With Improved Ader, for every deterministic comparator sequence $u\in K^T$, the dynamic $\ajoint$-regret is
\[
 O_K\bigl(\bjoint d_VM\sqrt{T(1+P_T(u))}\bigr)+M.
\]
\end{enumerate}
All actions and queries lie in $K$. The constants may depend on $\Delta_K$ and $r_K$, but not on $T$, $u$, $\gamma$, or $c$.
\end{corollary}
The proof is in Appendix~\ref{app:two-point}.

\section{Outer Bound over General Convex Sets}\label{sec:converse}
We prove the outer bound over general convex sets on the smaller class $\Fjoint$ of weakly DR-submodular objectives. The hard feasible polytope excludes the origin and restricts the total coordinate mass to a short interval, while the objective favors an unknown subset of coordinates. Feasible queries reveal only the total mass except on an event whose probability is exponentially small in the dimension.

Theorem~\ref{thm:sharp} shows that improving $\ajoint$ by a fixed amount requires a number of feasible queries that is exponential in the dimension. Sections~\ref{sec:base}--\ref{sec:embedding} prove the theorem, and Section~\ref{sec:online-origin} derives consequences of the construction.

\begin{theorem}\label{thm:sharp}
Fix $0<\gamma\le1$, $0<c\le1$, and $\epsilon\in(0,1/4)$. There are integers $k\ge10$ and $\ell_0\ge1$ and constants $a_\epsilon>0$ and $\eta_\epsilon>0$, depending only on $(\gamma,c,\epsilon)$, such that the following holds for every integer $\ell\ge\ell_0$. Put $d=k\ell$ and
\begin{equation}\label{eq:hard-K}
 K=K_{k,\ell}=\{x\in[0,1]^d:\ell\le\one^\top x\le\ell+1\}.
\end{equation}
There is a finite family $\{F_R\}$ of $C^\infty$ functions in $\Fjoint$ with
\[
 F_R(\zero)=0,\qquad 0\le F_R(x)\le1\quad(x\in K),\qquad \max_{x\in K}F_R(x)=1,
\]
with $\norm{\nabla F_R(x)}\le1$ for all $x\in[0,1]^d$ and with $1$-Lipschitz gradients. The set $K$ is full-dimensional, admits polynomial-time membership, linear optimization, and projection, and has no coordinatewise least point. If a randomized algorithm makes at most $Q$ queries in $\mathcal Q_{\eta_\epsilon}(K)$ to a local oracle of radius $\eta_\epsilon$, returns $X\in K$, and
\begin{equation}\label{eq:budget}
 Q+1\le\exp(a_\epsilon d),
\end{equation}
then some $F_R$ in the family satisfies
\begin{equation}\label{eq:main-offline}
 \E F_R(X)\le\ajoint+\epsilon/2\qquad\text{and}\qquad\Prob\{F_R(X)>\ajoint+7\epsilon/64\}\le\min\{2\exp(-a_\epsilon d),\,\epsilon/4\}.
\end{equation}
If $\gamma=1$, every $F_R$ has curvature exactly $c$. The same conclusions hold for every dimension $d>k\ell_0$ that is not a multiple of $k$, with $\ell=\lfloor d/k\rfloor$, with $K_{k,\ell}\times[0,1]^{d-k\ell}$ in place of $K$, with the functions $x\mapsto F_R(x_1,\ldots,x_{k\ell})$, and with $a_\epsilon/2$ in place of $a_\epsilon$.
\end{theorem}

Since the optimum equals one, \eqref{eq:main-offline} rules out any guarantee $\E F(X)\ge(\ajoint+\epsilon)\OPT(F,K)-\xi$ with $\xi<\epsilon/2$ under the budget \eqref{eq:budget}. Here $\gamma$, $c$, and $\epsilon$ are fixed while the dimension grows. For $c=0$, Lemma~\ref{lem:structure}(c) shows that one feasible gradient query suffices, so the assumption $c>0$ cannot be dropped.

The same bound holds on the face $K^=_{k,\ell}=\{x\in[0,1]^d:\one^\top x=\ell+1\}$, on which every feasible point has the same total mass. The face lies in $K$, its query region $\mathcal Q_{\eta_\epsilon}(K^=_{k,\ell})$ is contained in $\mathcal Q_{\eta_\epsilon}(K)$, and the maximizer constructed in Lemma~\ref{lem:hard-instance} has coordinate sum $\ell+1$. An algorithm for the face is therefore an algorithm for $K$ with the same optimum, and \eqref{eq:main-offline} applies to it. The $0/1$ vectors in this face are the incidence vectors of the sets of size $\ell+1$, which are the only permitted queries in one of the discrete models of Section~\ref{sec:discrete}.

Together with \eqref{eq:offline-average}, Theorem~\ref{thm:sharp} shows that $\ajoint$ is the optimal approximation coefficient over general convex feasible sets with feasible queries, already on the class $\Fjoint(1)$ of objectives with gradient norm at most one. For DR-submodular functions, $\gamma=1$ and the coefficient is $1/(1+c)$. The constants chosen in the proof satisfy $a_\epsilon=\Omega(c^2\epsilon^2)$ and $\eta_\epsilon=\Omega(c\epsilon^2)$ with absolute constants, and the dimension threshold is $O(c^{-2}\epsilon^{-2}\log(1/\epsilon))$. Thus improving this coefficient by $\epsilon$ requires $\exp(\Omega(c^2\epsilon^2d))$ queries. For fixed $\gamma<1$ and $c$, they satisfy $a_\epsilon=\Omega(\epsilon^2)$ and $\eta_\epsilon=\Omega(\epsilon^2)$, with constants depending on $\gamma$ and $c$, and the dimension threshold is $O(\epsilon^{-3})$. These orders are verified in Appendix~\ref{app:rates}.

The next lemma records the properties of the hard polytope used in Theorem~\ref{thm:sharp}. It is full-dimensional, its constraint operations take polynomial time, it has no coordinatewise least point, and it lies at $\ell_\infty$-distance $1/k$ from the origin.

\begin{lemma}\label{lem:geometry}
Let $k\ge4$ and $\ell\ge k$. The polytope $K$ in \eqref{eq:hard-K} contains the Euclidean ball of radius $1/(4\sqrt{k\ell})$ centered at $\frac{\ell+1/2}{k\ell}\one$. Membership, separation, linear optimization, and Euclidean projection for $K$ can be computed with a number of arithmetic operations polynomial in $d$. The coordinatewise infimum of $K$ is $\zero\notin K$, so $K$ has no coordinatewise least point, and $\dist_\infty(\zero,K)=\min_{x\in K}\norm x_\infty=1/k$.
\end{lemma}
The proof is in Appendix~\ref{app:geometry}.

\begin{remark}\label{rem:converse-upconcave}
Since $\Fjoint\subseteq\Ujoint$, every hard instance in Theorem~\ref{thm:sharp} is also monotone $\gamma$-weakly up-concave with curvature at most $c$. Its outer bound therefore applies to $\Ujoint$ as well. Combined with the achievability results of Section~\ref{sec:algorithm}, it determines the same optimal coefficient for both classes over general convex feasible sets.
\end{remark}

The construction hides a set $R$ of $\ell$ coordinates, one in each of $\ell$ blocks of size $k$. The objective depends on $x$ only through the mass $u$ that $x$ places on $R$ and the mass $v$ that it places on the remaining coordinates, both divided by $\ell$. A point chosen with knowledge of $R$ can have $u=1$, whereas a point chosen without knowledge of $R$ has $u$ close to the fraction $p=1/k$ of its total mass, by concentration. We first build a two-variable function $f(u,v)$ whose value at $(p,1-p)$ is close to $\ajoint$ times $f(1,0)$, the maximum of $f$ on the line $u+v=1$. We then change $f$ near $(p,1-p)$ so that there it depends only on $u+v$. After this change, a response carries no information about $R$ if the aggregates of all points in the revealed neighborhood fall near $(p,1-p)$.

At $\gamma=c=1$, the base function is
\[
 f(u,v)=au+(1-u)h(v),\qquad a=2(1-p),
\]
where $h(v)=v$ for $v\le1-p$ and $h$ then rises to the cap $a$ with nonincreasing slope. Its partial derivatives are
\[
 f_u=a-h(v),\qquad f_v=(1-u)h'(v).
\]
Both are nonnegative and nonincreasing in $u$ and $v$, so $f$ is monotone and DR-submodular. At $(p,1-p)$ we have $h=1-p$ and $h'=1$, so both partial derivatives equal $1-p$. The values of $f$ at this point and at $(1,0)$ are
\[
 f(p,1-p)=2p(1-p)+(1-p)^2=1-p^2,\qquad f(1,0)=2(1-p).
\]
Their ratio $(1+p)/2$ tends to $1/2$ as $p\to0$.

Because the two partial derivatives agree at $(p,1-p)$, a function of $u+v$ alone can match the value and the gradient of $f$ there. The same equality creates a stationary point of projected gradient ascent. The point with all coordinates equal to $(\ell+1)/d$ has aggregates near $(p,1-p)$. After the change, its gradient is parallel to $\one$, the normal of the face $\one^\top x=\ell+1$, so this point is a constrained stationary point with value close to half the optimum.

The proof of Theorem~\ref{thm:sharp} has three stages. The first determines the coefficient. Section~\ref{sec:base} defines $f$ for general $(\gamma,c)$, with a linear term in $v$ and a cap on $h$ that keep both partial derivatives above the lower bounds that curvature requires. Lemma~\ref{lem:base-joint} shows that $f$ is monotone, weakly DR-submodular, and of curvature at most $c$, and that its value at $(p,1-p)$ is at most $\ajoint+\epsilon/16$ times $f(1,0)$.

The second stage hides the set $R$. Section~\ref{sec:agreement} replaces $f$ near $(p,1-p)$ by a function of $u+v$. The replacement alone can violate the weak-DR and curvature conditions, and a small correction restores them. Lemma~\ref{lem:final-joint} proves the structural properties of the corrected function $\Phi$, and Lemma~\ref{lem:normalize} shows that the coefficient increases by at most $O(\epsilon)$.

The third stage passes from two variables to $d$ coordinates and to adaptive algorithms. Section~\ref{sec:embedding} evaluates $\Phi$ at the masses $(u,v)$ of a point $x\in[0,1]^d$, which gives the objectives $F_R$, and Lemma~\ref{lem:hard-instance} verifies the properties stated in the theorem. Lemma~\ref{lem:concentration} shows that a fixed query reveals nothing about $R$ except with exponentially small probability, and Lemma~\ref{lem:reference} extends this to adaptive algorithms. The proof of the theorem at the end of the section combines these results.

\subsection{The two-variable base function}\label{sec:base}
This subsection extends the example at $\gamma=c=1$ to general parameters. The resulting base function depends on a few scalars determined by $(\gamma,c,\epsilon)$. The first one exceeds $\tau$ slightly when $\gamma<1$, which leaves slack in the weak diminishing-returns inequality. With $r=1-c$ and $\tau=\max\{\gamma,r\}$ as before, define
\begin{equation}\label{eq:theta-choice}
 \theta=\begin{cases}
 \tau+\min\{(1-\tau)/2,\epsilon/64\},&\gamma<1,\\
 1,&\gamma=1.
 \end{cases}
\end{equation}
Then $\theta\ge\gamma$ and $\theta>r$: for $\gamma<1$ we have $\theta>\tau\ge\max\{\gamma,r\}$, and for $\gamma=1$ we have $\theta=1>r$ because $c>0$. Also $\theta\le1$, and $\theta<1$ when $\gamma<1$. In both cases
\begin{equation}\label{eq:theta-ratio-bound}
 \Afun(\theta,r)\le\ajoint+\epsilon/32.
\end{equation}
For $\gamma=1$, we have $\tau=\theta=1$ and $\Afun(\theta,r)=\ajoint$. For $\gamma<1$, $0<\theta-\tau\le\epsilon/64$, and the derivative bound \eqref{eq:coefficient-derivative} on $[\tau,\theta]\subseteq[r,1]$ gives $\Afun(\theta,r)-\Afun(\tau,r)\le2(\theta-\tau)\le\epsilon/32$, while $\Afun(\tau,r)=\ajoint$.

Let $\psi(t)=e^{-1/t}$ for $t>0$ and $\psi(t)=0$ for $t\le0$, and define the smooth step
\begin{equation}\label{eq:smooth-step}
 S(t)=\frac{\psi(t)}{\psi(t)+\psi(1-t)}.
\end{equation}
Its flatness at $0$ and $1$ keeps every function assembled from it infinitely differentiable, and its derivative bounds control the interpolation error.

\begin{lemma}\label{lem:step}
The function $S$ in \eqref{eq:smooth-step} is $C^\infty$ on $\R$, nondecreasing, and takes values in $[0,1]$. It satisfies $S(t)=0$ for $t\le0$, $S(t)=1$ for $t\ge1$, $S(1-t)=1-S(t)$, $\int_0^1S(t)\,dt=1/2$, $\sup\abs{S'}\le5$, and $\sup\abs{S''}\le120$, and every derivative of $S$ of positive order vanishes at $0$ and at $1$.
\end{lemma}
The proof is in Appendix~\ref{app:step}.

For an integer $k\ge10$, put $p=1/k$ and define the scalars
\begin{align}
 \Gamma_p&=1-\tfrac52p(1-\theta),&
 h_0&=(\theta-r)(1-p)+\tfrac32p(1-\theta),&
 m&=1-\frac{(1-r)\theta p}{\Gamma_p},\label{eq:joint-parameters-a}\\
 a&=h_0+\frac{\Gamma_p}\theta\,m,&
 h_{\max}&=a\Bigl(1-\frac r\theta\Bigr),&
 f_0&=h_0+pm+r(1-p),\label{eq:joint-parameters-b}
\end{align}
and, when $h_{\max}>h_0$, also $\nu=2(h_{\max}-h_0)/(1-r)$. The integer $k$ is chosen so that $k\ge\max\{10,64/\epsilon\}$ and
\begin{align}
 \Gamma_p&\ge3/4,& a&>\Gamma_p,& a&>f_0>0,& m&>r,\label{eq:parameter-tests-1}\\
 h_{\max}&>h_0,& 1-p+\nu&\le k-1,&
 f_0/a&\le\Afun(\theta,r)+\epsilon/32.\label{eq:parameter-tests-2}
\end{align}

These scalars describe the base function $f$ defined in \eqref{eq:joint-base} below, as Lemma~\ref{lem:base-joint} shows. Its value at $(1,0)$ is $a$. At the concentration point $(p,1-p)$, its value is $f_0$ and both partial derivatives equal $m$. Its inner function $h$ equals $h_0$ at $v=1-p$ and then rises to the cap $h_{\max}$ over an interval of length $3\nu/4$. The constant $\Gamma_p$ normalizes the outer function $\varphi$ so that $\varphi(1)=1$. The definition of $a$ is equivalent to $\varphi'(p)(a-h_0)=m$, which makes the two partial derivatives equal at the concentration point.

The limits of these scalars show where the coefficient comes from. For fixed $\theta$, letting $p\to0$ gives $f_0\to\theta$ and $a\to\theta+\theta^{-1}-r$, so $f_0/a\to\theta^2/(1+\theta^2-r\theta)=\Afun(\theta,r)$. Letting $\theta\to\tau$ then gives $\ajoint$.

The integer $k$ is chosen with the help of the following lemma. For $\gamma<1$ it also bounds $a$, $f_0$, and $\nu$, and for $\gamma=1$ it records the scalars in closed form.

\begin{lemma}\label{lem:parameters}
Let $0<c\le1$ and $\epsilon\in(0,1/4)$, let $\theta$ be given by \eqref{eq:theta-choice}, and put $p=1/k$.
\begin{enumerate}[label=(\alph*)]
\item Let $0<\gamma<1$, put $A=5/\tau$ and
\[
 \pi_{\gamma,c}=\min\Bigl\{\frac c{2(A+3)},\ \frac{\tau^2(1-\tau)}{24},\ \frac{(1-\tau)^2}{768},\ \frac{c\tau}8,\ \frac1{32(A+3)}\Bigr\},
\]
and let $k\ge1/(\epsilon\pi_{\gamma,c})$. Then $k\ge\max\{10,64/\epsilon\}$, the scalars \eqref{eq:joint-parameters-a}--\eqref{eq:joint-parameters-b} satisfy the tests \eqref{eq:parameter-tests-1}--\eqref{eq:parameter-tests-2}, and
\begin{equation}\label{eq:parameter-bounds}
 1+\frac c2\le a\le\frac3\tau,\qquad f_0\ge\frac\gamma2,\qquad a-f_0\ge\frac c2,\qquad \nu\ge\frac{(1-\tau)^2\epsilon}{256}.
\end{equation}
\item Let $\gamma=1$ and $k\ge64/\epsilon$. Then $k\ge\max\{10,64/\epsilon\}$, $\Gamma_p=1$, the scalars \eqref{eq:joint-parameters-a}--\eqref{eq:joint-parameters-b} are
\begin{equation}\label{eq:dr-scalars}
\begin{gathered}
 h_0=c(1-p),\qquad m=1-cp,\qquad a=1+c-2cp,\\
 f_0=1-cp^2,\qquad h_{\max}=ca,\qquad \nu=2\bigl[c(1-p)+p(1-c)\bigr],
\end{gathered}
\end{equation}
and they satisfy the tests \eqref{eq:parameter-tests-1}--\eqref{eq:parameter-tests-2}.
\end{enumerate}
\end{lemma}
The proof is in Appendix~\ref{app:parameters}.

For $\gamma<1$ we take $k=\lceil1/(\epsilon\pi_{\gamma,c})\rceil$, and for $\gamma=1$ we take $k=\lceil64/\epsilon\rceil$, so that Lemma~\ref{lem:parameters} applies in both cases. For fixed $\gamma$ and $c$, $k=\Theta(1/\epsilon)$. At $\gamma=c=1$, \eqref{eq:dr-scalars} gives $a=2(1-p)$ and $f_0=1-p^2$, so $f_0/a=(1+p)/2$, which tends to the coefficient $1/2$ as $p\to0$.

From now on $k$ is chosen as above, $p=1/k\le1/10$, and all scalars in \eqref{eq:joint-parameters-a}--\eqref{eq:joint-parameters-b} are fixed. Put $v_0=1-p$, $z_0=(p,1-p)$, and work on the rectangle $\mathcal U=[0,1]\times[0,k-1]$ with $s=u+v$. Define $\varphi$ and $h$ by $\varphi(0)=h(0)=0$ and
\begin{align}
 \varphi'(u)&=\frac{\theta+(1-\theta)S\bigl((u-2p)/p\bigr)}{\Gamma_p},\label{eq:phi-def}\\
 h'(v)&=\begin{cases}
 \theta-r+(1-\theta)S\bigl((v-(1-3p))/p\bigr),&v\le v_0,\\
 (1-r)\bigl[1-S\bigl(2(v-v_0)/\nu-1/2\bigr)\bigr],&v\ge v_0.
 \end{cases}\label{eq:h-def}
\end{align}
The base function is
\begin{equation}\label{eq:joint-base}
 f(u,v)=a\varphi(u)+(1-\varphi(u))h(v)+rv.
\end{equation}
Its partial derivatives are
\begin{equation}\label{eq:joint-gradients}
 f_u=\varphi'(u)\bigl(a-h(v)\bigr),\qquad
 f_v=(1-\varphi(u))h'(v)+r.
\end{equation}
The term $rv$ keeps $f_v$ at least $r$, and the cap $h_{\max}$ on $h$ keeps $f_u$ at least $ra/\Gamma_p$. These two lower bounds enforce curvature. The value of $a$ makes the two partial derivatives equal at $z_0$. Because $rv$ and the cap are calibrated together with $a$, the ratio $f_0/a$ approaches $\Afun(\theta,r)$ as $p\to0$. Lemma~\ref{lem:base-joint}(v) bounds the ratio for the chosen $k$.

The next lemma collects the properties of $f$ used later. Besides smoothness, monotonicity, and weak DR-submodularity with parameter $\theta$, it gives the derivative ranges that yield curvature, the values at $u=1$ and at $z_0$, and a bound on the Hessian.

\begin{lemma}\label{lem:base-joint}
The function $f$ is $C^\infty$ on a neighborhood of $\mathcal U$ and has the following properties.
\begin{enumerate}[label=(\roman*)]
\item $f$ is monotone, $f(0,0)=0$, and $f\ge0$ on $\mathcal U$.
\item $f$ is $\theta$-weakly DR-submodular on $\mathcal U$. If $\theta=1$, then $f_{uu},f_{uv},f_{vv}\le0$ on $\mathcal U$.
\item On $\mathcal U$,
\begin{equation}\label{eq:global-ranges}
 \frac{ra}{\Gamma_p}\le f_u\le\frac a{\Gamma_p},\qquad r\le f_v\le1,
\end{equation}
and all four bounds are attained. Consequently $f_i(z)\ge rf_i(z')$ for all $z,z'\in\mathcal U$ and $i\in\{u,v\}$.
\item $f(1,v)=a+rv$, and $f(u,v)\le a+r(u+v-1)$ on $\mathcal U$.
\item $f(z_0)=f_0$, $\nabla f(z_0)=(m,m)$, and
\begin{equation}\label{eq:base-ratio-bound}
 f_0/a\le\ajoint+\epsilon/16.
\end{equation}
\item $\norm{\nabla^2f}\le\Lambda$ on $\mathcal U$, where $\Lambda=7$ if $\theta=1$ and $\Lambda=4+10a/p+5/p+10/\nu$ if $\theta<1$. In particular $\nabla f$ is $\Lambda$-Lipschitz on $\mathcal U$.
\end{enumerate}
\end{lemma}
\begin{proof}
We first record the properties of $\varphi$. By \eqref{eq:phi-def} and the values of $S$ outside $(0,1)$,
\[
 \varphi'(u)=\frac\theta{\Gamma_p}\quad(0\le u\le2p),\qquad
 \varphi'(u)=\frac1{\Gamma_p}\quad(3p\le u\le1),
\]
and $\varphi'$ increases from the first value to the second on $[2p,3p]$. To compute $\varphi(1)$, we integrate $\Gamma_p\varphi'$ over the three intervals. The first contributes $2p\theta$ and the last contributes $1-3p$. On the middle interval, the substitution $t=(u-2p)/p$ and $\int_0^1S=1/2$ give the contribution $p\theta+\frac p2(1-\theta)$. Adding the three terms and using the definition of $\Gamma_p$,
\[
 \varphi(1)=\frac{2p\theta+\bigl(p\theta+\tfrac p2(1-\theta)\bigr)+(1-3p)}{\Gamma_p}
 =\frac{1-\tfrac52p(1-\theta)}{\Gamma_p}=1.
\]
Since $\varphi$ is nondecreasing with $\varphi(0)=0$, its values on $[0,1]$ lie in $[0,1]$. The point $u=p$ belongs to the first interval, which gives $\varphi(p)$ and $\varphi'(p)$. In summary,
\begin{equation}\label{eq:phi-properties}
 \frac\theta{\Gamma_p}\le\varphi'\le\frac1{\Gamma_p},\qquad 0\le\varphi\le1,\qquad
 \varphi(p)=\frac{\theta p}{\Gamma_p},\qquad \varphi'(p)=\frac\theta{\Gamma_p}.
\end{equation}

We turn to $h$ on $[0,v_0]$, where $v_0=1-p$. By \eqref{eq:h-def},
\[
 h'(v)=\theta-r\quad(0\le v\le1-3p),\qquad h'(v)=1-r\quad(1-2p\le v\le v_0),
\]
and $h'$ increases from the first value to the second on $[1-3p,1-2p]$.

We compute $h(v_0)$ by comparing $h$ with the linear function of slope $\theta-r$, whose value at $v_0$ is $(\theta-r)(1-p)$. The slope of $h$ exceeds $\theta-r$ by $(1-\theta)S(\cdot)$ on $[1-3p,1-2p]$, which adds $(1-\theta)p/2$ to the value because $\int_0^1S=1/2$. On $[1-2p,v_0]$, an interval of length $p$, the excess is $1-\theta$, which adds $(1-\theta)p$. By the definition of $h_0$ in \eqref{eq:joint-parameters-a},
\begin{equation}\label{eq:h-at-v0}
 h(v_0)=(\theta-r)(1-p)+(1-\theta)\bigl(\tfrac p2+p\bigr)=h_0,\qquad h'(v_0)=1-r.
\end{equation}

For $v\ge v_0$, the second branch of \eqref{eq:h-def} gives
\[
 h'(v)=1-r\quad(v_0\le v\le v_0+\nu/4),\qquad h'(v)=0\quad(v\ge v_0+3\nu/4),
\]
and $h'$ decreases from the first value to the second in between. The first interval contributes $(1-r)\nu/4$ to the increment of $h$. On the transition interval, whose length is $\nu/2$, the average of $1-S$ is $\int_0^1(1-S)=1/2$. The increment of $h$ over $[v_0,v_0+\nu]$ is therefore
\[
 (1-r)\frac\nu4+\frac12(1-r)\frac\nu2=\frac{(1-r)\nu}2=h_{\max}-h_0,
\]
where the last equality is the definition of $\nu$. The test $v_0+\nu\le k-1$ places the whole decrease inside $\mathcal U$, so
\begin{equation}\label{eq:h-properties}
 0\le h'\le1-r,\qquad 0\le h\le h_{\max}\le a,\qquad h(v)=h_{\max}\ \text{for}\ v\ge v_0+\nu,
\end{equation}
where $h_{\max}\le a$ because $r\ge0$.

It remains to check smoothness. In \eqref{eq:phi-def} and \eqref{eq:h-def}, $\varphi'$ and $h'$ are compositions of $S$ with affine functions, multiplied by constants and shifted by constants. By Lemma~\ref{lem:step}, $S$ is $C^\infty$ on $\R$. Hence $\varphi'$ is $C^\infty$, and $h'$ is $C^\infty$ on each side of $v_0$.

At $v_0$, the two branches of \eqref{eq:h-def} have to be compared. For $1-2p\le v\le v_0$, the argument of $S$ in the first branch is at least one, so $h'(v)=\theta-r+(1-\theta)=1-r$. For $v_0\le v\le v_0+\nu/4$, the argument of $S$ in the second branch is at most zero, so $h'(v)=1-r$. Thus $h'$ is constant near $v_0$, and it is $C^\infty$ there as well.

Consequently $\varphi$ and $h$ are $C^\infty$. The formulas \eqref{eq:phi-def}--\eqref{eq:h-def} also define them slightly outside $\mathcal U$, so $f$ is $C^\infty$ on a neighborhood of $\mathcal U$.

(i) By \eqref{eq:joint-gradients}, \eqref{eq:phi-properties}, and \eqref{eq:h-properties}, $f_u\ge0$ and $f_v\ge0$. Also $f(0,0)=a\varphi(0)+h(0)=0$. Monotonicity and $f(0,0)=0$ give $f\ge0$ on $\mathcal U$, since every point of $\mathcal U$ dominates $(0,0)$.

(ii) Let $(u,v)\le(u',v')$ in $\mathcal U$. For the first coordinate, \eqref{eq:phi-properties} gives $\varphi'(u)\ge\theta/\Gamma_p\ge\theta\varphi'(u')$, and \eqref{eq:h-properties} gives $a-h(v)\ge a-h(v')\ge0$ because $h$ is nondecreasing. Multiplying these two inequalities between nonnegative quantities,
\[
 f_u(u,v)=\varphi'(u)\bigl(a-h(v)\bigr)\ge\theta\varphi'(u')\bigl(a-h(v')\bigr)=\theta f_u(u',v').
\]

For the second coordinate, put $e(v)=r+h'(v)$. By \eqref{eq:h-def}, $e=\theta+(1-\theta)S(\cdot)$ on $[0,v_0]$, so $e$ takes values in $[\theta,1]$ there. On $[v_0,k-1]$, $e$ is nonincreasing and at most one. We claim that
\begin{equation}\label{eq:marginal-weak}
 e(v)\ge\theta e(v')\qquad(v\le v').
\end{equation}
If $v\le v_0$, then $e(v)\ge\theta\ge\theta e(v')$ because $e\le1$. If $v\ge v_0$, then $e(v)\ge e(v')\ge\theta e(v')$ because $e$ is nonincreasing on $[v_0,k-1]$.

We compare $f_v$ at $(u,v)$ and $(u',v')$ through the intermediate point $(u',v)$. By \eqref{eq:joint-gradients}, $\partial_uf_v=-\varphi'(u)h'(v)\le0$, so $f_v(u,v)\ge f_v(u',v)$. Substituting $h'=e-r$ into \eqref{eq:joint-gradients} gives
\[
 f_v(u',v)=\varphi(u')\,r+\bigl(1-\varphi(u')\bigr)e(v),
\]
with nonnegative weights $\varphi(u')$ and $1-\varphi(u')$. Using $r\ge\theta r$ and \eqref{eq:marginal-weak},
\[
 f_v(u',v)\ge\varphi(u')\,\theta r+\bigl(1-\varphi(u')\bigr)\theta e(v')=\theta f_v(u',v').
\]
Together with $f_v(u,v)\ge f_v(u',v)$ this gives $f_v(u,v)\ge\theta f_v(u',v')$.

If $\theta=1$, then $\Gamma_p=1$, $\varphi(u)=u$, and $h'=1-r$ on $[0,v_0]$ and nonincreasing afterwards, so $h''\le0$. By \eqref{eq:joint-gradients}, $f_{uu}=\varphi''(a-h)=0$, $f_{uv}=-\varphi'h'\le0$, and $f_{vv}=(1-\varphi)h''\le0$.

(iii) We first bound $f_u=\varphi'(u)\bigl(a-h(v)\bigr)$. By \eqref{eq:h-properties}, $a-h(v)$ ranges over $[a-h_{\max},a]$, and the definition of $h_{\max}$ gives $a-h_{\max}=ra/\theta$. Combining this with the range of $\varphi'$ in \eqref{eq:phi-properties},
\[
 \frac{ra}{\Gamma_p}=\frac\theta{\Gamma_p}\cdot\frac{ra}\theta\le f_u\le\frac1{\Gamma_p}\cdot a=\frac a{\Gamma_p}.
\]
The lower bound is attained at $(0,v_0+\nu)$, where $\varphi'=\theta/\Gamma_p$ and $h=h_{\max}$. The upper bound is attained at $(1,0)$, where $\varphi'=1/\Gamma_p$ and $h=0$.

We next bound $f_v=(1-\varphi(u))h'(v)+r$. Since $0\le1-\varphi\le1$ and $0\le h'\le1-r$, we get $r\le f_v\le1$. The lower bound is attained at $u=1$, where $\varphi=1$. The upper bound is attained at $(0,v_0)$, where $\varphi=0$ and $h'=1-r$.

For each of the two partial derivatives, the lower bound in \eqref{eq:global-ranges} is $r$ times the upper bound. For $z,z'\in\mathcal U$ and $i\in\{u,v\}$, $f_i(z)$ is at least the lower bound and $f_i(z')$ is at most the upper bound, so $f_i(z)\ge rf_i(z')$.

(iv) Since $\varphi(1)=1$, \eqref{eq:joint-base} gives $f(1,v)=a+rv$. By (iii) and the test $a>\Gamma_p$, $f_u\ge ra/\Gamma_p\ge r$. Hence
\[
 f(u,v)=f(1,v)-\int_u^1f_u(t,v)\,dt\le a+rv-r(1-u)=a+r(u+v-1).
\]

(v) By \eqref{eq:phi-properties} and \eqref{eq:h-at-v0}, $\varphi(p)=\theta p/\Gamma_p$, $\varphi'(p)=\theta/\Gamma_p$, $h(v_0)=h_0$, and $h'(v_0)=1-r$. The definition of $a$ in \eqref{eq:joint-parameters-b} gives $a-h_0=\Gamma_pm/\theta$. Substituting these values into \eqref{eq:joint-gradients} and using the definition of $m$,
\begin{align*}
 f_u(z_0)&=\frac\theta{\Gamma_p}(a-h_0)=m,\\
 f_v(z_0)&=\Bigl(1-\frac{\theta p}{\Gamma_p}\Bigr)(1-r)+r=1-\frac{(1-r)\theta p}{\Gamma_p}=m.
\end{align*}
For the value, \eqref{eq:joint-base} reads $f=h+\varphi(a-h)+rv$. At $z_0$ this gives
\[
 f(z_0)=h_0+\varphi(p)(a-h_0)+r(1-p)=h_0+\frac{\theta p}{\Gamma_p}\cdot\frac{\Gamma_pm}{\theta}+r(1-p)=h_0+pm+r(1-p)=f_0.
\]
The last test in \eqref{eq:parameter-tests-2} and \eqref{eq:theta-ratio-bound} give \eqref{eq:base-ratio-bound}.

(vi) The test $\Gamma_p\ge3/4$ gives $\varphi'\le1/\Gamma_p\le4/3\le2$. Differentiating \eqref{eq:phi-def} and \eqref{eq:h-def} and using $\abs{S'}\le5$,
\[
 \abs{\varphi''}\le\frac{5}{p\,\Gamma_p}\le\frac{10}p,\qquad \abs{h''}\le\frac5p+\frac{10}\nu.
\]
Differentiating \eqref{eq:joint-gradients} gives
\[
 f_{uu}=\varphi''(a-h),\qquad f_{uv}=-\varphi'h',\qquad f_{vv}=(1-\varphi)h''.
\]
By \eqref{eq:phi-properties} and \eqref{eq:h-properties}, $a-h$ lies in $[0,a]$, and $h'$ and $1-\varphi$ lie in $[0,1]$. We have also seen that $0\le\varphi'\le2$. Hence
\[
 \abs{f_{uu}}\le\frac{10a}p,\qquad \abs{f_{uv}}\le2,\qquad \abs{f_{vv}}\le\frac5p+\frac{10}\nu.
\]
The absolute row sums of $\nabla^2f$ are $\abs{f_{uu}}+\abs{f_{uv}}$ and $\abs{f_{uv}}+\abs{f_{vv}}$. Both are at most $4+10a/p+5/p+10/\nu$.

If $\theta=1$, tighter bounds hold. In this case $\varphi(u)=u$, so $\varphi'=1$ and $\varphi''=0$, and hence $f_{uu}=\varphi''(a-h)=0$. By \eqref{eq:h-def}, $h'=c$ on $[0,v_0]$ and
\[
 h'(v)=c\Bigl[1-S\Bigl(\frac{2(v-v_0)}\nu-\frac12\Bigr)\Bigr]\qquad(v\ge v_0).
\]
Differentiating and using $\abs{S'}\le5$ gives $\abs{h''}\le c\cdot5\cdot2/\nu=10c/\nu$. By \eqref{eq:dr-scalars}, $\nu\ge2c(1-p)$. Since $p\le1/10$,
\[
 \abs{h''}\le\frac{10c}{2c(1-p)}=\frac5{1-p}\le\frac{50}9.
\]
Therefore $\abs{f_{uv}}=\varphi'h'\le c\le1$ and $\abs{f_{vv}}=(1-\varphi)\abs{h''}\le50/9$. The absolute row sums of $\nabla^2f$ are at most $1+50/9<7$.

The operator norm of a symmetric matrix is at most its largest absolute row sum, so $\norm{\nabla^2f}\le\Lambda$ on the convex set $\mathcal U$. The mean value theorem along segments then shows that $\nabla f$ is $\Lambda$-Lipschitz.
\end{proof}

\subsection{Agreement near the concentration point}\label{sec:agreement}
The base function $f$ has the required ratio, but near $z_0$ it is not a function of $u+v$ alone, so queries whose aggregates fall there would reveal information about $R$. This subsection modifies $f$ near $z_0$ to remove this dependence and keeps the structural conditions.

Near $z_0$ we interpolate between $f$ and an affine function of the total mass $s=u+v$. Where the interpolation equals the affine function, the objective depends on $s$ alone. Let $\bar f(s)=f_0+m(s-1)$ and regard it as a function of $(u,v)$ through $s=u+v$. Put
\[
 H=f-\bar f,\qquad D(u,v)=\norm{(u,v)-z_0}^2,\qquad \Psi=(1-\chi(D))f+\chi(D)\bar f=f-\chi(D)H,
\]
where $\chi:[0,\infty)\to[0,1]$ is a $C^\infty$ nonincreasing cutoff with $\chi=1$ on $[0,\delta]$ and $\chi=0$ on $[\beta,\infty)$, for some $0<\delta<\beta$. 

We first compute $H$ near $z_0$. The point $z_0$ has $s=1$, so $\bar f(z_0)=f_0=f(z_0)$, and $\nabla\bar f=(m,m)=\nabla f(z_0)$ by Lemma~\ref{lem:base-joint}(v). Hence $H(z_0)=0$ and $\nabla H(z_0)=0$.

Consider the rectangle $\mathcal U_0=[p/2,3p/2]\times[v_0-p/2,v_0+\nu/8]$. By \eqref{eq:phi-def}, $\varphi'=\theta/\Gamma_p$ on $[0,2p]$, and by \eqref{eq:h-def}, $h'=1-r$ on $[1-2p,v_0+\nu/4]$. Integrating from $\varphi(0)=0$ and $h(v_0)=h_0$ gives
\[
 \varphi(u)=\frac{\theta u}{\Gamma_p},\qquad h(v)=h_0+(1-r)(v-v_0)\qquad\text{on }\mathcal U_0.
\]
Inserting these formulas into \eqref{eq:joint-base}, we see that $f$ is a polynomial of degree two on $\mathcal U_0$. Its only second-order term comes from $-\varphi(u)h(v)$ and equals $-(\theta c/\Gamma_p)uv$, because $1-r=c$.

The function $\bar f$ is affine in $(u,v)$, so $H=f-\bar f$ is also a polynomial of degree two on $\mathcal U_0$ with the same second-order term. Since $H$ and $\nabla H$ vanish at $z_0$, the Taylor expansion of $H$ at $z_0$ consists of this term alone:
\begin{equation}\label{eq:local-H}
 H(u,v)=-\frac{\theta c}{\Gamma_p}(u-p)(v-v_0)\qquad\text{on }\mathcal U_0.
\end{equation}

We bound $H$ and its gradient on $\mathcal U_0$. The test $\Gamma_p\ge3/4$ gives $\theta c/\Gamma_p\le4/3$ for the coefficient in \eqref{eq:local-H}. Moreover $\abs{u-p}\,\abs{v-v_0}\le D/2$, and the vector $(v-v_0,u-p)$ has norm $\sqrt D$. Therefore
\begin{equation}\label{eq:matching-bounds}
 \abs{H}\le\frac43\cdot\frac D2\le D,\qquad\norm{\nabla H}\le\frac43\sqrt D\le2\sqrt D\qquad\text{on }\mathcal U_0.
\end{equation}

On $D\le\delta$ the function $\Psi$ equals $\bar f(s)$, which depends on $s$ alone. Where $0<\chi<1$, the derivatives of $\Psi$ contain error terms from $\chi'$ and $\chi''$, and these can violate \eqref{eq:weak-def} and \eqref{eq:curv-def}. The bounds on $H$ and $\nabla H$ in \eqref{eq:matching-bounds} control those errors through the Hessian formula below. They determine the correction needed to restore both structural conditions.

\begin{lemma}\label{lem:taylor}
Let $z_0\in\R^2$ and $D(z)=\norm{z-z_0}^2$. Let $f$ be twice continuously differentiable on an open set $\mathcal C\subseteq\R^2$, let $\bar f$ be affine, put $H=f-\bar f$, let $\chi:[0,\infty)\to[0,1]$ be twice continuously differentiable, and let $\Psi=f-\chi(D)H$.
\begin{enumerate}[label=(\alph*)]
\item $\abs{D_i}\le2\sqrt D$ and $D_{ij}=2\cdot\mathbf 1\{i=j\}$.
\item $\nabla^2\Psi=(1-\chi(D))\nabla^2f+(\Xi_{ij})$, where
\begin{equation}\label{eq:general-hessian-error}
 \Xi_{ij}=-\chi'(D)\bigl(H_iD_j+H_jD_i+HD_{ij}\bigr)-\chi''(D)HD_iD_j.
\end{equation}
At every point of $\mathcal C$ where $\abs H\le\Lambda_0D/2$ and $\norm{\nabla H}\le\Lambda_0\sqrt D$ for some $\Lambda_0\ge0$, we have $\abs{\Xi_{ij}}\le5\Lambda_0D\abs{\chi'(D)}+2\Lambda_0D^2\abs{\chi''(D)}$.
\end{enumerate}
\end{lemma}
The proof is in Appendix~\ref{app:taylor}.

The interpolation must preserve nonnegativity and the affine upper bound of Lemma~\ref{lem:base-joint}(iv). At $s=1$, the affine function $\bar f$ has distance $f_0$ from zero and distance $a-f_0$ from that upper bound. We restrict the interpolation region using these two positive margins. Define
\begin{equation}\label{eq:beta-zero}
 \beta_0=\min\left\{\frac1{64},\ \frac{f_0^2}{32(1+m)^2},\ \frac{(a-f_0)^2}{32(1+m+r)^2}\right\},
\end{equation}
which is positive by the tests $f_0>0$ and $a>f_0$.

The next lemma concerns a cutoff that vanishes for $D\ge\beta$, with $\beta\le\beta_0$. It shows that the interpolated function $\Psi$ stays between zero and the affine upper bound of Lemma~\ref{lem:base-joint}(iv) and coincides with $f$ away from $z_0$.

\begin{lemma}\label{lem:support}
If $\beta\le\beta_0$, then $0\le\Psi\le a+r(s-1)$ on $\mathcal U$, and $\Psi=f$ on a neighborhood of every point of $\mathcal U$ with $D>\beta$, including $(0,0)$, $(1,k-1)$, and $(1,v)$ for every $v\in[0,k-1]$.
\end{lemma}
\begin{proof}
Off the set $D<\beta$ we have $\chi(D)=0$ and $\Psi=f$. By continuity this holds near every point with $D>\beta$. The listed points satisfy $D\ge(1-p)^2\ge81/100>1/64\ge\beta$. There, Lemma~\ref{lem:base-joint}(i) and (iv) give $0\le\Psi=f\le a+r(s-1)$.

Now let $D<\beta\le\beta_0$. Since $s-1=(u-p)+(v-(1-p))$, the Cauchy--Schwarz inequality gives $\abs{s-1}\le\sqrt{2D}\le\sqrt{2\beta_0}$. By \eqref{eq:beta-zero}, $\sqrt{2\beta_0}\le f_0/(4(1+m))$ and $\sqrt{2\beta_0}\le(a-f_0)/(4(1+m+r))$. The first bound gives
\[
 \bar f(s)\ge f_0-m\abs{s-1}\ge f_0-\frac{f_0}4\ge0.
\]
Since $m>r$ by \eqref{eq:parameter-tests-1}, the second bound gives
\[
 a+r(s-1)-\bar f(s)=(a-f_0)-(m-r)(s-1)\ge(a-f_0)-(1+m+r)\abs{s-1}\ge\frac34(a-f_0)>0.
\]
Thus $0\le\bar f\le a+r(s-1)$, and Lemma~\ref{lem:base-joint}(i) and (iv) give the same bounds for $f$. Since $\Psi$ is a convex combination of $f$ and $\bar f$, it satisfies them too.
\end{proof}

The correction depends on whether $\gamma<1$, but in both cases the cutoff is
\begin{equation}\label{eq:cutoff}
 \chi(D)=1-S\Bigl(\frac{D-\beta/4}{3\beta/4}\Bigr),\qquad \delta=\frac\beta4,
\end{equation}
so that $\chi=1$ for $D\le\delta$ and $\chi=0$ for $D\ge\beta$, with a squared radius $\beta$ chosen below. In both cases $\beta\le\min\{\beta_0,p^2/4,\nu^2/64\}$, so $\sqrt\beta\le\min\{p/2,\nu/8\}$ and the set $\{D<\beta\}$ lies in $\mathcal U_0$.

If $\gamma<1$, set
\begin{equation}\label{eq:weak-repair-parameters}
 \lambda=\frac\epsilon{64},\qquad
 \kappa=\min\Bigl\{\frac{1-\gamma}{1+\gamma},\frac{1-r}{1+r}\Bigr\},\qquad
 \beta=\min\Bigl\{\beta_0,\ \frac{p^2}4,\ \frac{\nu^2}{64},\ \Bigl(\frac{\lambda\kappa}{32}\Bigr)^2\Bigr\},
\end{equation}
where $\kappa>0$ because $\gamma<1$ and $r<1$. The common slope $\lambda$ adds $(1-\gamma)\lambda$ to the slack in \eqref{eq:weak-def} and $(1-r)\lambda$ to the slack in \eqref{eq:curv-def}, and $\beta$ is small enough that the error in the first derivatives is below both.

If $\gamma=1$, then $\theta=1$, and \eqref{eq:weak-def} with $\gamma=1$ leaves no slack for an error in first derivatives, so the correction must make every second derivative nonpositive. The cutoff creates errors in the second derivatives that are bounded by an absolute constant, and this bound does not decrease with $\beta$. We therefore add a concave function of $s$ whose second derivative is a negative constant of that size. Its second derivative is supported on a band of width of order $\sqrt\beta$ around $s=1$ and equals that constant on the interpolation region. Its slope is then of order $\sqrt\beta$, so it changes the value ratio by $O(\epsilon)$. Set
\begin{equation}\label{eq:dr-repair-parameters}
 \lambda=920,\qquad
 \beta=\min\Bigl\{\beta_0,\ \frac{p^2}4,\ \frac{\nu^2}{64},\ \Bigl(\frac{c\epsilon}{640\lambda}\Bigr)^2\Bigr\},\qquad
 w=\sqrt\beta,\qquad
 \omega=\frac{10r\lambda w}{c},
\end{equation}
and define the functions $B_w$ and $J_w$, where $J_w$ is concave, by
\begin{equation}\label{eq:bump}
 B_w(s)=S\Bigl(\frac{s-1+3w}{w}\Bigr)\Bigl[1-S\Bigl(\frac{s-1-2w}{w}\Bigr)\Bigr],\qquad
 J_w(s)=\int_0^s2\int_t^\infty B_w(z)\,dz\,dt.
\end{equation}
In both cases define
\begin{equation}\label{eq:repair}
 \Phi=\Psi+C(s),\qquad
 C(s)=\begin{cases}\lambda s,&\gamma<1,\\ \omega s+\lambda J_w(s),&\gamma=1.\end{cases}
\end{equation}

The next lemma shows that the corrected function $\Phi$ has all the structural properties required of a hard instance. Near $z_0$ it depends only on the total mass $s$, and the correction $C$ is small near $s=1$.

\begin{lemma}\label{lem:final-joint}
Let $\Phi$ be given by \eqref{eq:repair}.
\begin{enumerate}[label=(\alph*)]
\item $\Phi$ is $C^\infty$ on a neighborhood of $\mathcal U$, nonnegative, monotone, $\gamma$-weakly DR-submodular, and of curvature at most $c$ on $\mathcal U$, with $\Phi(0,0)=0$. Wherever $D\le\delta$, $\Phi=\bar f(s)+C(s)$. Moreover $C(0)=0$, $0\le C'\le\epsilon/64$ on $[0,k]$, and $C(1)\le\epsilon a/64$.
\item If $\gamma<1$, then $\nabla\Phi$ is $(\Lambda+1840)$-Lipschitz on $\mathcal U$ and $0\le\Phi_i\le\max\{a/\Gamma_p,1\}+3\lambda/2$.
\item If $\gamma=1$, then $\Phi_i(0,0)>0$ and $\Phi_i(1,k-1)=r\Phi_i(0,0)$ for $i\in\{u,v\}$, the curvature of $\Phi$ is exactly $c$, $\nabla\Phi$ is $(\Lambda+6\lambda)$-Lipschitz on $\mathcal U$, and $0\le\Phi_i\le a+\omega+10\lambda w$.
\end{enumerate}
\end{lemma}
The proof is in Appendix~\ref{app:final-joint}. It bounds the errors that the cutoff creates in the derivatives of $\Psi$, using \eqref{eq:matching-bounds} and Lemma~\ref{lem:taylor}. For $\gamma<1$ the slope of $C$ outweighs these errors, and for $\gamma=1$ the concavity of $C$ does.

The upper bound $a+r(s-1)+C(s)$ is nondecreasing in total mass and is attained when $u=1$. It therefore gives the exact maximum on the mass interval used by the hard polytope. For an integer $\ell$, put $s_\ell=1+1/\ell$ and
\begin{equation}\label{eq:joint-normalizer}
 V_\ell=a+r/\ell+C(s_\ell),\qquad
 \bar\alpha_\ell=\frac{\bar f(s_\ell)+C(s_\ell)}{V_\ell}.
\end{equation}

The next lemma identifies the maximum $V_\ell$ of $\Phi$ over the masses allowed by the hard polytope and shows that $\bar\alpha_\ell$ is at most $\ajoint+7\epsilon/64$.

\begin{lemma}\label{lem:normalize}
Let $\ell\ge\max\{2,64/\epsilon\}$. Then $a\le V_\ell$, and:
\begin{enumerate}[label=(\alph*)]
\item $\max\{\Phi(u,v):(u,v)\in\mathcal U,\ 1\le u+v\le s_\ell\}=V_\ell$, attained at $(1,1/\ell)$.
\item $\bar f(s)+C(s)$ is positive and increasing in $s$ on $[1,3/2]$, and it is at most $\bar\alpha_\ell V_\ell$ for $1\le s\le s_\ell$.
\item $\bar\alpha_\ell\le\ajoint+7\epsilon/64$.
\end{enumerate}
\end{lemma}
\begin{proof}
By Lemma~\ref{lem:final-joint}(a), $C(0)=0$ and $0\le C'\le\epsilon/64$ on $[0,k]$, so $C\ge0$ there. Hence $V_\ell\ge a$, and the function $a+r(s-1)+C(s)$ is nondecreasing on $[1,s_\ell]$.

(a) Lemma~\ref{lem:support} gives $\Phi=\Psi+C(s)\le a+r(s-1)+C(s)\le a+r/\ell+C(s_\ell)=V_\ell$ whenever $1\le s\le s_\ell$. The point $(1,1/\ell)$ lies in $\mathcal U$ and has $s=s_\ell$, and Lemma~\ref{lem:support} gives $\Psi=f$ there. Therefore $\Phi(1,1/\ell)=f(1,1/\ell)+C(s_\ell)=a+r/\ell+C(s_\ell)=V_\ell$ by Lemma~\ref{lem:base-joint}(iv).

(b) $\bar f'(s)=m>0$ and $C'\ge0$ on $[1,3/2]$, so $\bar f+C$ is increasing there. At $s=1$ it equals $f_0+C(1)>0$. Since $s_\ell\le3/2$, its value at any $s\in[1,s_\ell]$ is at most its value at $s_\ell$, which is $\bar\alpha_\ell V_\ell$ by \eqref{eq:joint-normalizer}.

(c) We bound the numerator and the denominator of $\bar\alpha_\ell$ in \eqref{eq:joint-normalizer}. Since $\bar f(s)=f_0+m(s-1)$ and $m\le1$, we have $\bar f(s_\ell)\le f_0+1/\ell$. By Lemma~\ref{lem:final-joint}(a), $C'\le\epsilon/64\le1$ on $[0,k]$, and hence $C(s_\ell)\le C(1)+1/\ell$. The denominator satisfies $V_\ell\ge a$, and $a>1$ by \eqref{eq:parameter-bounds} if $\gamma<1$ and by \eqref{eq:dr-scalars} if $\gamma=1$. Therefore
\[
 \bar\alpha_\ell\le\frac{f_0+C(1)+2/\ell}a\le\frac{f_0}a+\frac{C(1)}a+\frac2\ell.
\]
The first term is at most $\ajoint+\epsilon/16$ by \eqref{eq:base-ratio-bound}. The second is at most $\epsilon/64$ by Lemma~\ref{lem:final-joint}(a), and the third is at most $2\epsilon/64$ because $\ell\ge64/\epsilon$. Adding the three bounds gives $\bar\alpha_\ell\le\ajoint+7\epsilon/64$.
\end{proof}

\subsection{Lifting to \texorpdfstring{$d$}{d} coordinates and proof of Theorem~\ref{thm:sharp}}\label{sec:embedding}
It remains to turn the function $\Phi$ of two variables into objectives on $[0,1]^d$ and to show that an algorithm with few queries cannot find the hidden set.

Let $\ell\ge k$ and $d=k\ell$, and partition $[d]$ into $\ell$ public blocks of $k$ consecutive coordinates. Choose one coordinate uniformly at random from each block, independently across blocks, and let $R$ be the set of chosen coordinates. Define
\begin{equation}\label{eq:aggregation}
 u_R(x)=\frac1\ell\sum_{i\in R}x_i,\qquad
 v_R(x)=\frac1\ell\sum_{i\notin R}x_i,\qquad
 s(x)=\frac1\ell\one^\top x,\qquad
 F_R(x)=\frac{\Phi\bigl(u_R(x),v_R(x)\bigr)}{V_\ell}.
\end{equation}
For $x\in[0,1]^d$, $0\le u_R(x)\le1$ and $0\le v_R(x)\le k-1$, so $(u_R(x),v_R(x))\in\mathcal U$, and $u_R(x)+v_R(x)=s(x)$. For $x\in K$, $1\le s(x)\le s_\ell$. The \emph{reference function}
\begin{equation}\label{eq:reference}
 G(x)=\frac{\bar f(s(x))+C(s(x))}{V_\ell}
\end{equation}
does not depend on $R$, and $G\le\bar\alpha_\ell$ on $K$ by Lemma~\ref{lem:normalize}(b).

The aggregation map preserves coordinatewise order and divides each partial derivative by $\ell$. It therefore preserves the structural inequalities while reducing the gradient norm and Lipschitz constant as $\ell$ grows.

\begin{lemma}\label{lem:aggregation}
Let $\Phi$ be continuously differentiable on a neighborhood of $\mathcal U=[0,1]\times[0,k-1]$, let $V>0$, and let $F_R(x)=\Phi(u_R(x),v_R(x))/V$ with $u_R,v_R$ as in \eqref{eq:aggregation}.
\begin{enumerate}[label=(\alph*)]
\item Nonnegativity and $C^\infty$ smoothness of $\Phi$ are preserved by the aggregation. If $\Phi$ is monotone, $\gamma$-weakly DR-submodular, or of curvature at most $c$ on $\mathcal U$, then so is $F_R$ on $[0,1]^d$.
\item If $\Phi$ is DR-submodular and, for $i\in\{u,v\}$, $\Phi_i(0,0)>0$ and $\Phi_i(1,k-1)=r\Phi_i(0,0)$, then $F_R$ has curvature exactly $c=1-r$.
\item If $\abs{\Phi_i}\le B$ on $\mathcal U$ and $\nabla\Phi$ is $\Lambda'$-Lipschitz on $\mathcal U$, then
\begin{equation}\label{eq:lift-smooth}
 \norm{\nabla F_R(x)}\le\frac BV\sqrt{\frac k\ell},\qquad
 \norm{\nabla F_R(x)-\nabla F_R(y)}\le\frac{\Lambda'(k-1)}{\ell V}\norm{x-y}.
\end{equation}
\end{enumerate}
\end{lemma}
The proof is in Appendix~\ref{app:aggregation}.

Since $V_\ell\ge a$, both bounds in \eqref{eq:lift-smooth} tend to zero as $\ell$ grows, while the normalized optimum remains one. Let $B_\Phi$ and $\Lambda'$ denote the bounds on $\abs{\Phi_i}$ and on the Lipschitz constant of $\nabla\Phi$ given by Lemma~\ref{lem:final-joint}(b) if $\gamma<1$ and by Lemma~\ref{lem:final-joint}(c) if $\gamma=1$. They depend only on $(\gamma,c,\epsilon)$. For each $R$, fix a coordinate $i_0\notin R$ and let $x^R\in\{0,1\}^d$ have ones exactly on $R\cup\{i_0\}$.

The next lemma collects the properties of each lifted function $F_R$. It belongs to $\Fjoint$, its maximum over $K$ is one and is attained at $x^R$, and both its gradient norm and the Lipschitz constant of its gradient are at most one.

\begin{lemma}\label{lem:hard-instance}
Let $\ell\ge\max\{k,64/\epsilon,B_\Phi^2k/a^2,\Lambda'(k-1)/a\}$. For every $R$, the function $F_R$ is $C^\infty$, belongs to $\Fjoint$, and satisfies $F_R(\zero)=0$, $0\le F_R\le1$ on $K$, and $F_R(x^R)=1$, with $x^R\in K$. If $\gamma=1$, its curvature is exactly $c$. On $[0,1]^d$, $\norm{\nabla F_R}\le1$ and $\nabla F_R$ is $1$-Lipschitz.
\end{lemma}
\begin{proof}
By Lemma~\ref{lem:final-joint}(a), $\Phi$ is $C^\infty$, nonnegative, monotone, $\gamma$-weakly DR-submodular, and of curvature at most $c$ on $\mathcal U$, with $\Phi(0,0)=0$. Lemma~\ref{lem:aggregation}(a) transfers these properties to $F_R$. If $\gamma=1$, Lemma~\ref{lem:final-joint}(c) gives the hypotheses of Lemma~\ref{lem:aggregation}(b), so the curvature of $F_R$ is exactly $c$. Also $F_R(\zero)=\Phi(0,0)/V_\ell=0$.

For $x\in K$, $(u_R(x),v_R(x))\in\mathcal U$ with $1\le u_R+v_R\le s_\ell$, so Lemma~\ref{lem:normalize}(a) and $\Phi\ge0$ give $0\le F_R(x)\le1$. The point $x^R$ has $\one^\top x^R=\ell+1$, so $x^R\in K$. Its aggregates are $(1,1/\ell)$, and Lemma~\ref{lem:normalize}(a) gives $F_R(x^R)=1$.

For the last claim, Lemma~\ref{lem:aggregation}(c) and $V_\ell\ge a$ give $\norm{\nabla F_R}\le(B_\Phi/a)\sqrt{k/\ell}$, which is at most one because $\ell\ge B_\Phi^2k/a^2$. They also bound the Lipschitz constant of $\nabla F_R$ by $\Lambda'(k-1)/(\ell a)$, which is at most one because $\ell\ge\Lambda'(k-1)/a$.
\end{proof}

The next lemma shows that a fixed query in $\mathcal Q_{\eta_\epsilon}(K)$, chosen without knowledge of $R$, falls with high probability in the region where $F_R$ coincides with the reference function $G$. The failure probability is exponentially small in $d$.

\begin{lemma}\label{lem:concentration}
Let $\eta_\epsilon=\sqrt\delta/(8k)$ and $\ell\ge8/\sqrt\delta$. For each fixed $x\in\mathcal Q_{\eta_\epsilon}(K)$, with probability at least $1-q_\ell$ over $R$, where
\begin{equation}\label{eq:one-query-error}
 q_\ell=2\exp(-d\delta/64),
\end{equation}
the functions $F_R$ and $G$ agree on $\mathcal N_{\eta_\epsilon}(x)$.
\end{lemma}
The proof is in Appendix~\ref{app:concentration}. It applies Bernstein's inequality to the hidden mass $u_R(x)$, which is an average of $\ell$ independent variables.

The next lemma turns agreement at fixed points into a bound for adaptive algorithms. Its proof follows the reference-run argument of \citet{mualem2023resolving}, with agreement required also at the output. The lemma is stated for a general family, because Section~\ref{sec:origin-converse} uses it again.

\begin{lemma}[Reference run]\label{lem:reference}
Let $K\subseteq\mathcal P\subseteq[0,1]^d$, where outputs belong to $K$ and queries belong to $\mathcal P$. Let $\eta>0$, $\mu\in[0,1]$, and $\bar\alpha\ge0$. Let $R$ be a random index with finitely many values, drawn independently of the random seed of the algorithm, and let $F_R:[0,1]^d\to\R$ satisfy $F_R\le1$ on $K$ for every $R$. Let $\bar F:[0,1]^d\to\R$ not depend on $R$ and satisfy $\bar F\le\bar\alpha$ on $K$. Assume that these functions and the responses of the oracle are measurable. Suppose that, for every fixed $x\in\mathcal P$,
\begin{equation}\label{eq:reference-agreement}
 \Prob_R\bigl\{F_R=\bar F\text{ on }\mathcal N_\eta(x)\bigr\}\ge1-\mu.
\end{equation}
\begin{enumerate}[label=(\alph*)]
\item For every randomized algorithm that makes at most $Q$ queries in $\mathcal P$ to a local oracle of radius $\eta$ and returns $X\in K$, some value of $R$ satisfies
\begin{equation}\label{eq:finite-offline}
 \Prob\{F_R(X)>\bar\alpha\}\le(Q+1)\mu,\qquad
 \E F_R(X)\le\bar\alpha+(Q+1)\mu.
\end{equation}
\item For every online algorithm that plays $x_1,\ldots,x_T\in K$ and makes at most $Q$ such queries in total, some value of $R$ satisfies, for the sequence $F_t=F_R$,
\begin{equation}\label{eq:finite-online}
 \E\sum_{t=1}^TF_R(x_t)\le T\bigl[\bar\alpha+(Q+1)\mu\bigr].
\end{equation}
\end{enumerate}
\end{lemma}
\begin{proof}
For (a), we may assume that every query at $x$ reveals the entire restriction of the objective to $\mathcal N_\eta(x)$, because any other response of the oracle is a function of this restriction.

Fix the algorithm's random seed $\varpi$, and run the algorithm with this seed, answering every query by the restriction of $\bar F$. The function $\bar F$ need not be an admissible objective. The run is nevertheless well defined, because the rules of the algorithm are defined on every sequence of responses and issue queries only in $\mathcal P$, by the convention in Section~\ref{sec:setup}.

We call this the \emph{reference run}. Let $z_1,\ldots,z_n$, with $n\le Q$, be its queries and $x^{\mathrm{ref}}\in K$ its output. These points depend on $\varpi$ but not on $R$, because $\bar F$ does not depend on $R$.

Let $\mathcal G_\varpi$ be the event that $F_R=\bar F$ on $\mathcal N_\eta(x)$ for each $x\in\{z_1,\ldots,z_n,x^{\mathrm{ref}}\}$. All of these points belong to $\mathcal P$, so \eqref{eq:reference-agreement} and a union bound over at most $Q+1$ points give
\begin{equation}\label{eq:transcript-good}
 \Prob_R(\mathcal G_\varpi^c)\le(Q+1)\mu.
\end{equation}

We show that, on $\mathcal G_\varpi$, the run against $F_R$ with seed $\varpi$ coincides with the reference run. The proof is by induction on the number $j$ of queries, and there is nothing to compare for $j=0$.

Suppose that the first $j$ queries and responses of the two runs coincide. The next action of the algorithm is a function of $\varpi$ and the first $j$ responses. Hence either both runs stop, or both issue the same next query $z_{j+1}$. In the second case, $F_R$ and $\bar F$ agree on $\mathcal N_\eta(z_{j+1})$ by the definition of $\mathcal G_\varpi$, so the two responses at $z_{j+1}$ are equal. This completes the induction.

When the runs stop, they have the same seed and the same responses. The output is a function of these, and hence $X=x^{\mathrm{ref}}$.

On $\mathcal G_\varpi$, $F_R$ and $\bar F$ also agree at $x^{\mathrm{ref}}\in K$. Therefore $F_R(X)=\bar F(x^{\mathrm{ref}})\le\bar\alpha$. By \eqref{eq:transcript-good}, $\Prob_R\{F_R(X)>\bar\alpha\}\le(Q+1)\mu$ for every fixed $\varpi$. The seed is independent of $R$, so averaging over $\varpi$ gives
\[
 \E_R\Prob_\varpi\{F_R(X)>\bar\alpha\}\le(Q+1)\mu.
\]
Since $R$ has finitely many values, some value of $R$ satisfies $\Prob_\varpi\{F_R(X)>\bar\alpha\}\le(Q+1)\mu$. For this $R$, $F_R(X)\le1$ because $X\in K$, and $\bar\alpha\ge0$. Hence
\[
 \E F_R(X)\le\bar\alpha+\Prob\{F_R(X)>\bar\alpha\}\le\bar\alpha+(Q+1)\mu,
\]
which proves \eqref{eq:finite-offline}.

For (b), we turn the online algorithm into an offline one. Given an objective $F$, the offline algorithm runs the online algorithm with $F_t=F$ in every round and answers each of its queries by a query to $F$ at the same point. This is possible because, by Section~\ref{sec:setup}, the learner observes the objectives only through its queries. The offline algorithm then draws $J$ uniformly from $\{1,\ldots,T\}$, independently of the run, and returns $X=x_J\in K$. It makes at most $Q$ queries in $\mathcal P$, and
\[
 \E F(X)=\frac1T\,\E\sum_{t=1}^TF(x_t).
\]
By (a), some value of $R$ satisfies $\E F_R(X)\le\bar\alpha+(Q+1)\mu$. Multiplying by $T$ proves \eqref{eq:finite-online}.
\end{proof}

\begingroup\renewcommand{\proofname}{Proof of Theorem~\ref{thm:sharp}}
\begin{proof}
Let $k$ be the integer chosen in Section~\ref{sec:base}. Let $\delta=\beta/4$, where $\beta$ is given by \eqref{eq:weak-repair-parameters} if $\gamma<1$ and by \eqref{eq:dr-repair-parameters} if $\gamma=1$. With $B_\Phi$ and $\Lambda'$ as before Lemma~\ref{lem:hard-instance}, put
\begin{equation}\label{eq:ell-threshold}
 \ell_0=\left\lceil\max\left\{k,\frac{64}\epsilon,\frac8{\sqrt\delta},\frac{128}{k\delta}\log\frac8\epsilon,\frac{B_\Phi^2k}{a^2},\frac{\Lambda'(k-1)}a\right\}\right\rceil,
 \qquad a_\epsilon=\frac\delta{128},\qquad
 \eta_\epsilon=\frac{\sqrt\delta}{8k}.
\end{equation}
These depend only on $(\gamma,c,\epsilon)$. Let $\ell\ge\ell_0$ and $d=k\ell$. By Lemma~\ref{lem:geometry}, $K$ is full-dimensional, admits the stated constraint operations in polynomial time, and has no coordinatewise least point. By Lemma~\ref{lem:hard-instance}, each $F_R$ has the stated regularity, normalization, and structural properties.

We verify the assumptions of Lemma~\ref{lem:reference} with $\mathcal P=\mathcal Q_{\eta_\epsilon}(K)$, $\eta=\eta_\epsilon$, $\bar F=G$, $\mu=q_\ell$, and $\bar\alpha=\bar\alpha_\ell$. Lemma~\ref{lem:hard-instance} gives $F_R\le1$ on $K$, and Lemma~\ref{lem:normalize}(b) gives $0\le G\le\bar\alpha_\ell$ on $K$. Condition \eqref{eq:reference-agreement} is Lemma~\ref{lem:concentration}, which applies because $\ell\ge8/\sqrt\delta$.

Suppose $Q+1\le\exp(a_\epsilon d)=\exp(d\delta/128)$. Then
\[
 (Q+1)q_\ell\le2\exp\Bigl(\frac{d\delta}{128}-\frac{d\delta}{64}\Bigr)=2\exp\Bigl(-\frac{d\delta}{128}\Bigr)\le\frac\epsilon4,
\]
where the last step uses $d=k\ell\ge(128/\delta)\log(8/\epsilon)$. Lemma~\ref{lem:normalize}(c) gives $\bar\alpha_\ell\le\ajoint+7\epsilon/64$. Lemma~\ref{lem:reference}(a) then gives some $R$ with
\begin{align*}
 \Prob\{F_R(X)>\ajoint+7\epsilon/64\}&\le(Q+1)q_\ell\le\min\{2\exp(-a_\epsilon d),\,\epsilon/4\},\\
 \E F_R(X)&\le\ajoint+7\epsilon/64+\epsilon/4\le\ajoint+\epsilon/2.
\end{align*}

It remains to treat a dimension $d\ge k\ell_0$ that is not a multiple of $k$. Put $\ell=\lfloor d/k\rfloor\ge\ell_0$ and $j=d-k\ell\in\{1,\ldots,k-1\}$, and write $x=(x',x'')$ with $x'\in[0,1]^{k\ell}$ and $x''\in[0,1]^j$. Define
\[
 K'=K_{k,\ell}\times[0,1]^j,\qquad F'_R(x)=F_R(x').
\]

We check the properties of $F'_R$. Its partial derivatives in the coordinates of $x''$ vanish identically, so \eqref{eq:weak-def} and \eqref{eq:curv-def} hold for these coordinates with both sides equal to zero. Its other partial derivatives at $x$ are those of $F_R$ at $x'$. Hence $F'_R$ satisfies both conditions, and its gradient has the same norm bound and Lipschitz constant as $\nabla F_R$. If $\gamma=1$, its curvature is still exactly $c$.

Also $F'_R(\zero)=0$, $0\le F'_R\le1$ on $K'$, and $F'_R(x^R,\zero)=1$. The set $K'$ is full-dimensional, membership, linear optimization, and projection for $K'$ decompose over the two factors, and the coordinatewise infimum of $K'$ is $\zero\notin K'$.

We check that Lemma~\ref{lem:reference} still applies. The second factor of $K'$ is the whole box $[0,1]^j$, so the maximum-norm distance from $x$ to $K'$ equals the distance from $x'$ to $K_{k,\ell}$. Therefore $x\in\mathcal Q_{\eta_\epsilon}(K')$ if and only if $x'\in\mathcal Q_{\eta_\epsilon}(K_{k,\ell})$.

Put $G'(x)=G(x')$. If $F_R$ and $G$ agree on $\mathcal N_{\eta_\epsilon}(x')$, then $F'_R$ and $G'$ agree on $\mathcal N_{\eta_\epsilon}(x)$, because the first $k\ell$ coordinates of every point of $\mathcal N_{\eta_\epsilon}(x)$ form a point of $\mathcal N_{\eta_\epsilon}(x')$. For every fixed $x\in\mathcal Q_{\eta_\epsilon}(K')$, the point $x'$ belongs to $\mathcal Q_{\eta_\epsilon}(K_{k,\ell})$, and Lemma~\ref{lem:concentration} gives this agreement with probability at least $1-q_\ell$, where $q_\ell=2\exp(-k\ell\delta/64)$. This is \eqref{eq:reference-agreement} with $\mathcal P=\mathcal Q_{\eta_\epsilon}(K')$.

The bounds $F'_R\le1$ and $0\le G'\le\bar\alpha_\ell$ on $K'$ follow from those on $K_{k,\ell}$. All assumptions of Lemma~\ref{lem:reference} therefore hold for $K'$, $F'_R$, and $G'$, with the same $q_\ell$ and $\bar\alpha_\ell$.

Finally, $d<k(\ell+1)\le2k\ell$, so $Q+1\le\exp(a_\epsilon d/2)$ implies $Q+1\le\exp(a_\epsilon k\ell)$, and the computation above, applied with $k\ell\ge k\ell_0$ in place of $d$, gives some $R$ with $\E F'_R(X)\le\ajoint+\epsilon/2$ and
\[
 \Prob\{F'_R(X)>\ajoint+7\epsilon/64\}\le\min\{2\exp(-a_\epsilon k\ell),\,\epsilon/4\}\le\min\{2\exp(-a_\epsilon d/2),\,\epsilon/4\}.
\]
\end{proof}
\endgroup

\subsection{Consequences: online algorithms, stationary points, and the origin query}\label{sec:online-origin}

Theorem~\ref{thm:sharp} concerns algorithms that query one objective and return one point. Its hard instances also answer three related questions.

The first question is whether the online guarantee of Corollary~\ref{thm:upper} can be improved. Corollary~\ref{cor:online} shows that every coefficient larger than $\ajoint$ leads to linear regret, so $\ajoint$ is optimal online as well as offline. The second question is whether stationary points can be better than Corollary~\ref{cor:stationary} guarantees. They cannot in the worst case: the hard instances have a stationary point of projected gradient ascent whose value is within $O(\epsilon)$ of $\ajoint$ times the optimum.

The third question is what makes these instances hard. Proposition~\ref{prop:origin} shows that one gradient query at the infeasible origin reveals $R$, and with it an optimal point. The restriction to feasible queries is therefore the obstacle on these instances. Section~\ref{sec:origin} therefore studies queries on segments from the origin, and Section~\ref{sec:origin-converse} studies queries throughout the box.

We begin with online algorithms. Repeating one hard objective makes the cumulative comparator value equal to $T$. The bound on the learner's reward in Lemma~\ref{lem:reference}(b) then gives linear regret for every coefficient strictly larger than $\ajoint$.

\begin{corollary}\label{cor:online}
Let $k$, $\ell_0$, $a_\epsilon$, $\eta_\epsilon$, and the family $\{F_R\}$ be as in Theorem~\ref{thm:sharp}, and let $d=k\ell$ with $\ell\ge\ell_0$. Consider any horizon $T$ and any online algorithm that plays points of $K$ and makes at most $Q$ queries in total, placed in $\mathcal Q_{\eta_\epsilon}(K)$, to a local oracle of radius $\eta_\epsilon$. Suppose that $Q+1\le\exp(a_\epsilon d)$. For some $R$ and the sequence $F_t=F_R$,
\begin{equation}\label{eq:online-lower}
 \Reg_{\ajoint+\epsilon}(T)\ge\epsilon T/2.
\end{equation}
In a dimension $d\ge k\ell_0$ that is not a multiple of $k$, \eqref{eq:online-lower} holds for the instances on $K_{k,\ell}\times[0,1]^{d-k\ell}$ described in Theorem~\ref{thm:sharp} under $Q+1\le\exp(a_\epsilon d/2)$. Consequently, no online algorithm with queries in $\mathcal Q_{\eta_\epsilon}(K)$ to a local oracle of radius $\eta_\epsilon$ has a polynomial $(\ajoint+\epsilon)$-regret guarantee on $\Fjoint(1)$.
\end{corollary}
\begin{proof}
By Lemma~\ref{lem:hard-instance}, $F_R(x^R)=1$ and $F_R\le1$ on $K$, so $\max_{y\in K}\sum_tF_R(y)=T$. The proof of Theorem~\ref{thm:sharp} verifies the assumptions of Lemma~\ref{lem:reference} with $\bar\alpha=\bar\alpha_\ell$ and $\mu=q_\ell$. By part (b) of that lemma, some $R$ satisfies
\[
 \Reg_{\ajoint+\epsilon}(T)\ge(\ajoint+\epsilon)T-T\bigl[\bar\alpha_\ell+(Q+1)q_\ell\bigr].
\]
As in the proof of Theorem~\ref{thm:sharp}, $\bar\alpha_\ell\le\ajoint+\epsilon/4$ and $(Q+1)q_\ell\le\epsilon/4$, which gives \eqref{eq:online-lower}. When $d$ is not a multiple of $k$, the last part of that proof gives the same two estimates when $Q+1\le\exp(a_\epsilon d/2)$.

Every $F_R$ belongs to $\Fjoint(1)$ by Lemma~\ref{lem:hard-instance}. Suppose that some algorithm has a polynomial $(\ajoint+\epsilon)$-regret guarantee on $\Fjoint(1)$, with $\sigma$, $P_1$, and $P_2$ as in Section~\ref{sec:setup}. Choose an integer $n$ with $n\sigma>\deg P_2+1$ and set $T=d^n$. The guarantee bounds the regret by
\[
 P_2(d)\,T^{1-\sigma}=T\cdot P_2(d)\,d^{-n\sigma}<\frac{\epsilon T}2
\]
for all large $d$, because $P_2(d)d^{-n\sigma}\to0$. The query budget satisfies $Q+1\le P_1(d,d^n)+1\le\exp(a_\epsilon d)$ for all large $d$, because $P_1(d,d^n)$ is a polynomial in $d$. The lower bound \eqref{eq:online-lower} therefore applies when $d=k\ell$ with $\ell$ large, and it contradicts the displayed upper bound.
\end{proof}

Corollary~\ref{thm:upper} gives $\ajoint$-regret at most $\bjoint M\Delta_K\sqrt T$ on $\Fjoint(M)$ with one feasible gradient per round, a polynomial guarantee because $\Delta_K\le\sqrt d$. Corollary~\ref{cor:online} shows that $\ajoint$ cannot be replaced by a larger constant uniformly over all convex feasible sets. The inclusion $\Fjoint\subseteq\Ujoint$ also transfers Corollary~\ref{cor:online} to the up-concave class, as in Remark~\ref{rem:converse-upconcave}.

We next consider stationary points and show that the bound \eqref{eq:certificate} is tight, up to $O(\epsilon)$, for the fixed points of projected gradient ascent. Let $d=k\ell$ with $\ell\ge\ell_0$ and $\bar x=\frac{\ell+1}{k\ell}\one$, a point of the face $\one^\top x=\ell+1$ of $K$.

We first locate the aggregates of $\bar x$. For every $R$, the set $R$ contains $\ell$ of the $k\ell$ coordinates, so $u_R(\bar x)=ps_\ell$ and $v_R(\bar x)=(1-p)s_\ell$. Since $s_\ell-1=1/\ell$, these aggregates differ from $z_0=(p,1-p)$ by $\ell^{-1}(p,1-p)$, and
\[
 D\bigl(u_R(\bar x),v_R(\bar x)\bigr)=\frac{p^2+(1-p)^2}{\ell^2}\le\frac1{\ell^2}<\delta,
\]
because $\ell\ge8/\sqrt\delta$.

We next compute the value and the gradient of $F_R$ at $\bar x$. The aggregates depend continuously on $x$, so $D<\delta$ holds at all points near $\bar x$, and Lemma~\ref{lem:final-joint}(a) gives $F_R=G$ there. By \eqref{eq:joint-normalizer} and Lemma~\ref{lem:normalize}(c), $F_R(\bar x)=G(\bar x)=\bar\alpha_\ell\le\ajoint+7\epsilon/64$. Differentiating \eqref{eq:reference} gives
\[
 \nabla F_R(\bar x)=\frac{m+C'(s_\ell)}{\ell V_\ell}\,\one,
\]
which is a positive multiple of $\one$.

For $y\in K$, the inner product $\ip{\nabla F_R(\bar x)}{y-\bar x}$ is therefore a positive multiple of $\one^\top y-(\ell+1)$, which is at most zero. Thus $\mathcal G_K(\bar x)=0$, and $\bar x$ is a fixed point of projected gradient ascent for every positive step size.

Finally, we consider a query at the origin, which lies outside $\mathcal Q_{\eta_\epsilon}(K)$. The next proposition shows that its gradient reveals $R$, even if the gradient is reported with a small error.

\begin{proposition}\label{prop:origin}
For every instance $F_R$ of Theorem~\ref{thm:sharp}, $R$ is the set of coordinates that maximize $\partial_iF_R(\zero)$ within their blocks. This remains true if each coordinate of $\nabla F_R(\zero)$ is reported with absolute error less than $\Delta_0/(2\ell V_\ell)$, where $\Delta_0=\theta(a/\Gamma_p-1)>0$. The point $x^R$ of Lemma~\ref{lem:hard-instance} is then an optimal feasible point. Moreover, $\dist_\infty(\zero,K)=1/k>\eta_\epsilon$.
\end{proposition}
\begin{proof}
Lemma~\ref{lem:support} gives $\Phi=f+C(s)$ near $(0,0)$. The gradient of $C(s)$ has equal coordinates, so $\Phi_u(0,0)-\Phi_v(0,0)=f_u(0,0)-f_v(0,0)$. By \eqref{eq:joint-gradients}, \eqref{eq:phi-def}, and \eqref{eq:h-def}, $f_u(0,0)=\varphi'(0)a=\theta a/\Gamma_p$ and $f_v(0,0)=h'(0)+r=\theta$, so the difference is $\Delta_0$, which is positive by the test $a>\Gamma_p$.

We transfer this gap to $F_R$. The chain rule applied to \eqref{eq:aggregation} gives
\[
 \partial_iF_R(\zero)=\frac{\Phi_u(0,0)}{\ell V_\ell}\quad(i\in R),\qquad
 \partial_iF_R(\zero)=\frac{\Phi_v(0,0)}{\ell V_\ell}\quad(i\in[k\ell]\setminus R).
\]
Each block contains exactly one element of $R$. The partial derivative for this element exceeds the partial derivative for every other element of the block by $\Delta_0/(\ell V_\ell)$.

Suppose that each reported value has error less than half of this gap. Then the value reported for the element of $R$ is still larger than every other value reported in its block. Hence $R$ is the set of coordinates with the largest reported value in each block. Once $R$ is known, so is $x^R$, which is optimal by Lemma~\ref{lem:hard-instance}.

Finally, Lemma~\ref{lem:geometry} gives $\dist_\infty(\zero,K)=\min_{x\in K}\norm{x}_\infty=1/k$, and $\eta_\epsilon=\sqrt\delta/(8k)<1/k$ because $\delta<1$. In a dimension that is not a multiple of $k$, the extra coordinates have zero partial derivatives, the same argument applies to the first $k\ell$ coordinates, and $\dist_\infty(\zero,K_{k,\ell}\times[0,1]^j)=\dist_\infty(\zero,K_{k,\ell})=1/k$.
\end{proof}
By \eqref{eq:joint-normalizer}, $V_\ell\le V_{\max}=a+r+\max_{1\le s\le3/2}C(s)$ for $\ell\ge2$, a constant depending only on $(\gamma,c,\epsilon)$. Since also $\ell=\lfloor d/k\rfloor\le d/k$, the error allowed in Proposition~\ref{prop:origin} is at least $k\Delta_0/(2V_{\max}d)$, so the origin query remains informative under inverse-polynomial additive error.

Proposition~\ref{prop:origin} uses the structure of this hard family. Section~\ref{sec:origin-converse} determines how much infeasible queries improve the worst-case coefficient over all objectives.

\section{Achievability over Convex Sets Containing the Origin}\label{sec:origin}\label{sec:origin-bounds}
When the origin is feasible, an algorithm may query gradients on the segment from the origin to its current point. This section shows that such queries raise the achievable coefficient from $\ajoint$ to $\rho_{\gamma,c}$. Section~\ref{sec:origin-coefficient} studies the coefficient and proves that it is strictly larger than $\ajoint$ for $c>0$. Section~\ref{sec:origin-linearization} proves the linearization that attains it, and Section~\ref{sec:origin-achievable} gives the resulting regret bounds.

Throughout this section, $K\subseteq[0,1]^d$ is a compact convex set with $\zero\in K$, and the algorithms query only points of $K$. Section~\ref{sec:origin-achievable} also explains what they attain on sets that do not contain $\zero$. Section~\ref{sec:origin-converse} proves that the coefficient $\rho_{\gamma,c}$ attained here cannot be improved, even if queries may be placed anywhere in $[0,1]^d$.

\subsection{The coefficient and the separation}\label{sec:origin-coefficient}
This subsection explains the two terms that $\rho_{\gamma,c}$ balances, gives closed forms for it, and compares it with $\ajoint$ (Proposition~\ref{prop:origin-separation}).

If $\zero\in K$, then for every $x\in K$ and $z\in[0,1]$, convexity gives
\begin{equation}\label{eq:origin-radial-feasible}
 zx=(1-z)\zero+zx\in\operatorname{conv}\{\zero,x\}\subseteq K.
\end{equation}
A radial query at $zx$ can therefore also be a played action. Curvature bounds the directional derivatives toward a comparator from below and allows a linear correction computed from $\nabla F(\zero)$. The coefficient $\rho_{\gamma,c}$ in \eqref{eq:intro-origin-coefficient} balances these two contributions. For $0\le s\le1$ write
\begin{equation}\label{eq:origin-coefficient}
 \rho_s=r+c(1-e^{-\tau s})-r(1-\tau)s,
\end{equation}
so that $\rho_{\gamma,c}=\max_{0\le s\le1}\rho_s$. If $c=0$, then $\rho_s=1$ for every $s$. If $c>0$, the derivative $d\rho_s/ds=c\tau e^{-\tau s}-r(1-\tau)$ is decreasing in $s$, and it equals $\tau-r\ge0$ at $s=0$. The maximum is therefore attained at the zero of this derivative in $[0,1]$, or at $s=1$ if there is no zero:
\begin{equation}\label{eq:origin-time}
 s_*=
 \begin{cases}
  0,&c=0,\\
  1,&c>0\text{ and }(r=0\text{ or }\tau=1),\\
  \displaystyle\min\!\left\{1,\frac1\tau
   \log\frac{c\tau}{r(1-\tau)}\right\},
   &0<r\le\tau<1.
 \end{cases}
\end{equation}
The quantity $\tau(r+ce^{-\tau t})$ is at least $r$ on $[0,s_*]$ and at most $r$ on $(s_*,1]$. Integrating it on the first interval and the constant $r$ on the second gives
\begin{equation}\label{eq:origin-integral}
 \rho_{\gamma,c}=\int_0^1\max\bigl\{r,\tau(r+ce^{-\tau t})\bigr\}\,dt.
\end{equation}
The integrand lies in $(0,1]$, so $0<\rho_{\gamma,c}\le1$.

The maximum has two closed forms. If $c\tau e^{-\tau}\ge r(1-\tau)$, then $d\rho_s/ds\ge0$ on $[0,1]$, so $s=1$ is a maximizer and
\[
 \rho_{\gamma,c}=r\tau+c(1-e^{-\tau}).
\]
Otherwise $0<r\le\tau<1$. Put $\nu=r(1-\tau)/\tau$. The derivative $d\rho_s/ds$ then vanishes at $s_*=\tau^{-1}\log(c/\nu)$. At this point $ce^{-\tau s_*}=\nu$ and $r(1-\tau)s_*=\nu\tau s_*=\nu\log(c/\nu)$. Substituting both into \eqref{eq:origin-coefficient} and using $r+c=1$,
\[
 \rho_{\gamma,c}=r+c-\nu-\nu\log\frac c\nu=1-\nu\Bigl(1+\log\frac c\nu\Bigr).
\]
In every case, the choice $s=1$ in \eqref{eq:origin-coefficient} and $c=1-r$ give
\[
 \rho_{\gamma,c}\ge r\tau+c(1-e^{-\tau})=1-e^{-\tau}+r\bigl(\tau-1+e^{-\tau}\bigr),
\]
which is \eqref{eq:intro-origin-gain}.

The gain from a feasible origin is also strict relative to the optimal coefficient for general convex sets, except when curvature is zero and the objectives are affine.

\begin{proposition}\label{prop:origin-separation}
For every $\gamma\in(0,1]$ and $c\in(0,1]$, $\rho_{\gamma,c}>\ajoint$.
\end{proposition}
\begin{proof}
By \eqref{eq:origin-coefficient} with $s=1$, $\rho_{\gamma,c}\ge r\tau+c(1-e^{-\tau})$. Taylor's theorem with the Lagrange remainder gives $e^{-\tau}<1-\tau+\tau^2/2$ for $\tau>0$, so $1-e^{-\tau}>\tau-\tau^2/2$. Since $c>0$ and $r+c=1$,
\begin{equation}\label{eq:separation-lower}
 \rho_{\gamma,c}>r\tau+c\Bigl(\tau-\frac{\tau^2}2\Bigr)=\tau\Bigl(1-\frac{c\tau}2\Bigr).
\end{equation}
The denominator of $\ajoint$ is $1+\tau^2-r\tau=1-\tau+\tau^2+c\tau>0$. Multiplying by it and dividing by $\tau>0$ shows that the inequality $\tau(1-c\tau/2)\ge\ajoint$ is equivalent to $(1-c\tau/2)(1-\tau+\tau^2+c\tau)\ge\tau$.

We prove the last inequality with the identity
\begin{equation}\label{eq:separation-expansion}
 \Bigl(1-\frac{c\tau}2\Bigr)(1-\tau+\tau^2+c\tau)-\tau
 =(1-\tau)^2\Bigl(1-\frac{c\tau}2\Bigr)+c\tau\Bigl(1-\frac{(1+c)\tau}2\Bigr).
\end{equation}
To check it, expand both sides. Each equals $(1-\tau)^2+c\tau/2+c\tau^2/2-c\tau^3/2-c^2\tau^2/2$. The first term on the right of \eqref{eq:separation-expansion} is nonnegative because $c\tau\le1$, and the second because $(1+c)\tau\le2$. Hence $\tau(1-c\tau/2)\ge\ajoint$, and the strict inequality in \eqref{eq:separation-lower} gives $\rho_{\gamma,c}>\ajoint$.
\end{proof}

\subsection{A radial linearization}\label{sec:origin-linearization}
The linearization in Theorem~\ref{thm:linearization} uses only the gradient at $x$. Here we replace this gradient by a weighted average of gradients on the segment from $\zero$ to $x$ and add a multiple of $\nabla F(\zero)$ that accounts for curvature. This gives the larger coefficient $\rho_{\gamma,c}$. One gradient at a random point of the segment estimates the new vector field without bias, so an algorithm still needs only one feasible query per round.

The next theorem proves upper-linearizability in the sense of \citet[Section~3]{pedramfar2024linear} for every $s\in[0,1]$, where $s$ is the position at which the weights stop growing. The choice $s=s_*$, which requires knowledge of $\gamma$ and $c$, gives the coefficient $\rho_{\gamma,c}$.

\begin{theorem}\label{thm:origin-linearization}
Let $F\in\Ujoint$ and $s\in[0,1]$. Define
\begin{equation}\label{eq:origin-weight}
 w_s(z)=
 \begin{cases}e^{\tau(z-s)},&0\le z\le s,\\1,&s<z\le1,\end{cases}
 \qquad
 \lambda_s=r\left(s-\frac{1-e^{-\tau s}}\tau\right),
\end{equation}
and
\begin{equation}\label{eq:origin-field}
 G_s^F(x)=\int_0^1w_s(z)\nabla F(zx)\,dz
                 +\lambda_s\nabla F(\zero).
\end{equation}
For every $x,y\in[0,1]^d$,
\begin{equation}\label{eq:origin-linearization}
 \rho_sF(y)+(1-\rho_s)F(\zero)-F(x)
 \le\ip{G_s^F(x)}{y-x}.
\end{equation}
The nonnegative measure $w_s(z)\,dz+\lambda_s\delta_0$, where $\delta_0$ is the unit point mass at zero, has total mass
\begin{equation}\label{eq:origin-mass}
 \beta_s=1-cs+\frac c\tau(1-e^{-\tau s})\in(0,1].
\end{equation}
If $Z$ has the probability law obtained by dividing this measure by $\beta_s$, then
\begin{equation}\label{eq:origin-estimator}
 \E[\beta_s\nabla F(Zx)]=G_s^F(x).
\end{equation}
If $\zero,x\in K$, every realization of $Zx$ belongs to $\operatorname{conv}\{\zero,x\}\subseteq K$, so it is a feasible query and can be played.
\end{theorem}
\begin{proof}
Subtracting $F(\zero)$ does not change any gradient or structural assumption. Write $f(x)=F(x)-F(\zero)$ and $a=\nabla F(\zero)$, so that $f(\zero)=0$ and monotonicity gives $f\ge0$.

Fix $z\in[0,1]$, and put $x_z=zx$, $m=x_z\wedge y$, and $g_z=\nabla F(x_z)$. Since $x_z\le x_z\vee y$, the upper inequality in \eqref{eq:directional-tau} gives
\begin{equation}\label{eq:origin-join}
 \ip{g_z}{y-m}
 \ge\tau\bigl(f(x_z\vee y)-f(x_z)\bigr).
\end{equation}

Curvature compares every coordinate of the gradient with the same coordinate of $a$. The segment $y+t(x_z-m)$, $t\in[0,1]$, runs from $y$ to $x_z\vee y$, and $x_z-m\ge\zero$. Integrating the bound $\nabla F(y+t(x_z-m))\ge r a$ along this segment gives
\begin{equation}\label{eq:origin-union}
 f(x_z\vee y)-f(y)\ge r\ip{a}{x_z-m}.
\end{equation}

Since $m\ge\zero$, the same curvature condition gives $\ip{g_z}{m}\ge r\ip{a}{m}$. We add this inequality to \eqref{eq:origin-join} and bound $f(x_z\vee y)$ from below by \eqref{eq:origin-union}. With $x_z=zx$, this yields
\begin{align}
 \ip{g_z}{y}
 &\ge\tau\bigl(f(y)-f(x_z)\bigr)
      +r\tau\ip{a}{x_z-m}+r\ip{a}{m}\nonumber\\
 &=\tau\bigl(f(y)-f(x_z)\bigr)
      +r\tau z\ip{a}{x}+r(1-\tau)\ip{a}{m}\nonumber\\
 &\ge\tau\bigl(f(y)-f(x_z)\bigr)
      +r\tau z\ip{a}{x}.
 \label{eq:origin-early}
\end{align}
The last inequality drops the nonnegative term $r(1-\tau)\ip{a}{m}$.

A second bound follows by comparing $g_z$ with the gradients on the segment from $\zero$ to $y$. For every $u\in[0,1]$, curvature gives $g_z\ge r\nabla F(uy)$ coordinatewise. The points $zx$ and $uy$ need not be ordered here. Since $y\ge\zero$, integration proves
\begin{equation}\label{eq:origin-late}
 \ip{g_z}{y}
 \ge r\int_0^1\ip{\nabla F(uy)}{y}\,du
 =r f(y).
\end{equation}

Multiply \eqref{eq:origin-early} by $w_s(z)$ and integrate over $[0,s]$. On $[s,1]$, where $w_s=1$, integrate \eqref{eq:origin-late} instead. Since $w_s(z)=e^{\tau(z-s)}$ on $[0,s]$,
\[
 \int_0^s\tau w_s(z)\,dz=1-e^{-\tau s},
 \qquad
 \int_0^s r\tau z w_s(z)\,dz=r\left(s-\frac{1-e^{-\tau s}}\tau\right)=\lambda_s,
\]
where the second identity follows by integration by parts. Adding the two integrated bounds gives
\begin{align}
 \int_0^1w_s(z)\ip{g_z}{y}\,dz
 &\ge\bigl[1-e^{-\tau s}+r(1-s)\bigr]f(y)
      -\int_0^s\tau w_s(z)f(zx)\,dz
      +\lambda_s\ip{a}{x}.
 \label{eq:origin-integrated-y}
\end{align}

We next compute the corresponding integral with $x$ in place of $y$. The weight $w_s$ is continuous, with derivative $\tau w_s$ on $(0,s)$ and derivative zero on $(s,1)$. The chain rule gives $\frac{d}{dz}f(zx)=\ip{g_z}{x}$. Integration by parts over $[0,1]$ has the boundary terms $w_s(1)f(x)=f(x)$ and $w_s(0)f(\zero)=0$, and therefore
\begin{equation}\label{eq:origin-integrated-x}
 \int_0^1w_s(z)\ip{g_z}{x}\,dz
 =f(x)-\int_0^s\tau w_s(z)f(zx)\,dz.
\end{equation}
Subtracting \eqref{eq:origin-integrated-x} from \eqref{eq:origin-integrated-y} cancels the integrals containing $f(zx)$. Adding $\lambda_s\ip{a}{y-x}$ to both sides gives
\[
 \ip{G_s^F(x)}{y-x}
 \ge\bigl[1-e^{-\tau s}+r(1-s)\bigr]f(y)-f(x)
       +\lambda_s\ip{a}{y}.
\]

It remains to bound the last term. The upper inequality in \eqref{eq:directional-tau} for the pair $\zero\le y$ gives $\ip{a}{y}\ge\tau f(y)$, and we may multiply this inequality by $\lambda_s$, which is nonnegative because $1-e^{-\tau s}\le\tau s$. By \eqref{eq:origin-weight}, $\tau\lambda_s=r\tau s-r(1-e^{-\tau s})$, and so
\[
 1-e^{-\tau s}+r(1-s)+\tau\lambda_s
 =r+(1-r)(1-e^{-\tau s})-r(1-\tau)s=\rho_s
\]
by \eqref{eq:origin-coefficient}. Thus
\[
 \ip{G_s^F(x)}{y-x}
 \ge\bigl[1-e^{-\tau s}+r(1-s)+\tau\lambda_s\bigr]f(y)-f(x)
 =\rho_s f(y)-f(x).
\]
Replacing $f$ by $F-F(\zero)$ proves \eqref{eq:origin-linearization}.

Direct integration of the measure gives
\[
 \int_0^1w_s(z)\,dz+\lambda_s
 =1-s+\frac{1-e^{-\tau s}}\tau
   +r\left(s-\frac{1-e^{-\tau s}}\tau\right)
 =\beta_s.
\]
It is positive because $w_s$ is positive. The inequality $1-e^{-\tau s}\le\tau s$ also gives $\beta_s\le1$. By definition, $Z$ has law $\bigl(w_s(z)\,dz+\lambda_s\delta_0\bigr)/\beta_s$, so $\E[\beta_s\nabla F(Zx)]=\int_0^1w_s(z)\nabla F(zx)\,dz+\lambda_s\nabla F(\zero)=G_s^F(x)$, which is \eqref{eq:origin-estimator}. Since $Z\in[0,1]$, equation~\eqref{eq:origin-radial-feasible} proves feasibility.
\end{proof}
For $s=s_*$, dropping the nonnegative term $(1-\rho_{\gamma,c})F(\zero)$ in \eqref{eq:origin-linearization} gives the upper-linearization inequality with coefficient $\rho_{\gamma,c}$, vector field $G_{s_*}^F$, and identity action map. The atom at $z=0$ incorporates the term $\lambda_s\nabla F(\zero)$ into the single random query in \eqref{eq:origin-estimator}. To draw $Z$, take $Z=0$ with probability $\lambda_s/\beta_s$, take $Z=\tau^{-1}\log\bigl(1+U(e^{\tau s}-1)\bigr)\in[0,s]$ with probability $(1-e^{-\tau s})/(\tau\beta_s)$, and take $Z=s+(1-s)U$ with probability $(1-s)/\beta_s$, where $U$ is uniform on $[0,1]$.

As in Corollary~\ref{cor:stationary}, constrained stationary points certify the coefficient, but for an explicit potential whose gradient is $G_s^F$ rather than for $F$. For $x\in[0,1]^d$ put
\begin{equation}\label{eq:origin-potential}
 \Psi_s^F(x)=\int_0^1\frac{w_s(z)}z\bigl(F(zx)-F(\zero)\bigr)\,dz+\lambda_s\ip{\nabla F(\zero)}x.
\end{equation}
The integrand is bounded near $z=0$, because $(F(zx)-F(\zero))/z\to\ip{\nabla F(\zero)}x$ as $z\to0$. The gradient of $x\mapsto(F(zx)-F(\zero))/z$ is $\nabla F(zx)$, which is bounded on the box, so differentiation under the integral gives $\nabla\Psi_s^F(x)=G_s^F(x)$.

Let $x\in K$ be a constrained stationary point of $\Psi_s^F$ on $K$, that is, $\ip{G_s^F(x)}{y-x}\le0$ for every $y\in K$. Then \eqref{eq:origin-linearization} with $y$ a maximizer of $F$ on $K$ gives
\[
 F(x)\ge\rho_s\OPT(F,K)+(1-\rho_s)F(\zero).
\]
For $s=s_*$ this is the coefficient $\rho_{\gamma,c}$.

\subsection{Achievability under different feedback}\label{sec:origin-achievable}
This subsection turns Theorem~\ref{thm:origin-linearization} into algorithms with coefficient $\rho_{\gamma,c}$. With one gradient query per round, the regret is of order $\sqrt T$ (Corollary~\ref{cor:origin-regret}). Corollary~\ref{cor:origin-feedback} covers function values and feedback observed only at played points, with the rates listed in Table~\ref{tab:feedback}.

The upper-linearization noted after Theorem~\ref{thm:origin-linearization} lets the OMBQ reduction and the online-to-batch conversion of \citet{pedramfar2024linear} apply directly. The learner plays $x_t$ and queries $Z_tx_t$, both in $K$, and the regret counts the reward $F_t(x_t)$ at the played point.

Algorithm~\ref{alg:online} covers two methods that differ only in the query point. Its played-point mode is the method of Corollary~\ref{thm:upper}(a), which attains $\ajoint$ over every convex set and uses neither $\gamma$ nor $c$. Its radial mode is the method of this section, which attains $\rho_{\gamma,c}$. The update does not contain the factor $\beta_{s_*}$ from \eqref{eq:origin-estimator}, because the step size for the rescaled observation $\beta_{s_*}Y_t$ is $\Delta_K/(\beta_{s_*}B_1\sqrt T)$ and the two factors cancel.

\begin{algorithm2e}[ht]
\DontPrintSemicolon
\caption{Online gradient ascent with one feasible gradient query per round}\label{alg:online}
\KwIn{convex set $K$ with diameter $\Delta_K$, horizon $T$, observation bound $B_1$, starting point $x_1\in K$, and a query mode. The radial mode also needs $\gamma$ and $c$, and its queries are feasible if $\zero\in K$.}
\For{$t=1,\ldots,T$}{
 Play $x_t$.\;
 \lIf{the mode is played-point}{set $q_t=x_t$.}
 \lElse{draw $Z_t$, independently of the past, from the law of Theorem~\ref{thm:origin-linearization} with $s=s_*$ from \eqref{eq:origin-time}, and set $q_t=Z_tx_t$.}
 Query the gradient oracle of $F_t$ at $q_t$ and receive $Y_t$.\;
 Set $x_{t+1}=\Pi_K\bigl(x_t+\frac{\Delta_K}{B_1\sqrt T}\,Y_t\bigr)$.\;
}
\textbf{Offline version:} if $F_t=F$ for every $t$, return $x_J$ with $J$ uniform on $\{1,\ldots,T\}$ and independent of the run.\;
\end{algorithm2e}

The next corollary bounds the regret of the radial mode on every interval of rounds. It also covers the version that replaces projected gradient ascent by Improved Ader and competes with a changing comparator.

\begin{corollary}\label{cor:origin-regret}
Let $K\subseteq[0,1]^d$ be compact and convex with $\zero\in K$, and let $F_1,\ldots,F_T\in\Ujoint$ be fixed in advance. Suppose that the gradient oracle can be queried at every point $q\in K$ and returns a vector of norm at most $B_1>0$ whose conditional mean, given the history, the played point $x_t$, and $q$, is $\nabla F_t(q)$ or its projection onto $\operatorname{span}(K-K)$. Set $\rho=\rho_{\gamma,c}$ and $\beta=\beta_{s_*}$, with $s_*$ from \eqref{eq:origin-time}. Consider OMBQ with the following query algorithm: given $x_t$, draw $Z_t$ from the law of Theorem~\ref{thm:origin-linearization} with $s=s_*$, query the oracle at $Z_tx_t\in K$, and return $\beta$ times the response. Each version below plays $x_t\in K$ and makes one gradient query per round.
\begin{enumerate}[label=(\alph*)]
\item With projected online gradient ascent and step size $\Delta_K/(\beta B_1\sqrt T)$, for every interval $I\subseteq[T]$,
\begin{equation}\label{eq:origin-regret}
 \Reg_{\rho}(I)\le\beta\Delta_K B_1\sqrt T.
\end{equation}
\item With Improved Ader, for every deterministic comparator sequence $u\in K^T$,
\begin{equation}\label{eq:origin-dynamic}
 \operatorname{DReg}_\rho(u)\le O_K\!\left(\beta B_1\sqrt{T(1+P_T(u))}\right).
\end{equation}
\end{enumerate}
For a single objective $F\in\Ujoint$ with the same gradient oracle, the online-to-batch conversion of (a) returns, after $T$ queries, a random $X\in K$ satisfying
\begin{equation}\label{eq:origin-offline}
 \E F(X)\ge\rho\OPT(F,K)-\frac{\beta\Delta_K B_1}{\sqrt T}.
\end{equation}
\end{corollary}
\begin{proof}
By Theorem~\ref{thm:origin-linearization} with $s=s_*$, after the nonnegative term $(1-\rho)F(\zero)$ in \eqref{eq:origin-linearization} is dropped, every $F\in\Ujoint$ satisfies
\[
 \rho F(y)-F(x)\le\ip{G_{s_*}^F(x)}{y-x}\qquad(x,y\in K).
\]
Thus $\Ujoint$ is upper-linearizable in the sense of \citet[Section~3]{pedramfar2024linear}, with coefficient $\rho$, constant one, vector field $G_{s_*}^F$, and the identity map.

We check the conditions on the query algorithm. Let $V=\operatorname{span}(K-K)$, let $\Pi_V$ be the orthogonal projection onto $V$, and let $\mathcal H_t$ contain the history and $x_t$ before $Z_t$ is drawn. Write $q_t=Z_tx_t$ for the requested point and $Y_t$ for the response. The assumption on the oracle allows two values for $\E[Y_t\mid\mathcal H_t,q_t]$, namely $\nabla F_t(q_t)$ and $\Pi_V\nabla F_t(q_t)$. Since $\Pi_V$ is linear and $\Pi_V^2=\Pi_V$, both give
\[
 \E[\Pi_VY_t\mid\mathcal H_t,q_t]=\Pi_V\nabla F_t(q_t).
\]
We average over $q_t$. The draw of $Z_t$ is independent of $\mathcal H_t$, so iterated expectation and \eqref{eq:origin-estimator} give
\begin{equation}\label{eq:origin-projected-mean}
 \E[\beta\Pi_VY_t\mid\mathcal H_t]=\Pi_V\,\E[\beta\nabla F_t(Z_tx_t)\mid\mathcal H_t]=\Pi_VG_{s_*}^{F_t}(x_t).
\end{equation}
For $y\in K$, the difference $y-x_t$ belongs to $V$, and hence $\ip{w}{y-x_t}=\ip{\Pi_Vw}{y-x_t}$ for every vector $w$. Taking the inner product of \eqref{eq:origin-projected-mean} with $y-x_t$ therefore gives
\[
 \E[\ip{\beta Y_t}{y-x_t}\mid\mathcal H_t]=\ip{G_{s_*}^{F_t}(x_t)}{y-x_t}\qquad(y\in K).
\]

The output $\beta Y_t$ has norm at most $\beta B_1$. By \citet[Theorem~1]{pedramfar2024linear}, the $\rho$-regret is at most the regret of the base algorithm against linear rewards whose vectors have norm at most $\beta B_1$. The reduction compares the two sides in each round and then sums, as in \eqref{eq:ombq-transfer}, so the bound holds on every interval and against every comparator sequence.

For (a), the projected-gradient inequality of \citet{zinkevich2003online}, applied from the first to the last round of $I$ as in the proof of Corollary~\ref{thm:upper}(a), makes the linear regret on $I$ at most $\beta\Delta_KB_1\sqrt T$. If $\Delta_K=0$, then $K=\{\zero\}$ and the linear regret is zero. This proves \eqref{eq:origin-regret}.

For (b), Improved Ader has linear-reward regret $O_K(\beta B_1\sqrt{T(1+P_T(u))})$ against adaptively chosen vectors of norm at most $\beta B_1$ \citep[Theorem~10]{pedramfar2024linear}, which proves \eqref{eq:origin-dynamic}.

For \eqref{eq:origin-offline}, the online-to-batch conversion described before \eqref{eq:offline-average} runs the algorithm with $F_t=F$ and returns $X=x_J$ for an independent uniform index $J\in\{1,\ldots,T\}$. Then $\E F(X)=T^{-1}\sum_{t=1}^T\E F(x_t)$, and dividing \eqref{eq:origin-regret} with $I=[1,T]$ by $T$ proves \eqref{eq:origin-offline}.
\end{proof}

Theorem~\ref{thm:origin-linearization} holds for all $x$ and $y$ in the box, and the condition $\zero\in K$ is used only to make the queries $Z_tx_t$ feasible. For an arbitrary convex action set $K$, the same algorithm therefore attains $\rho_{\gamma,c}$ when queries are permitted in $\operatorname{conv}(\{\zero\}\cup K)=\{zx:x\in K,\ 0\le z\le1\}$, while actions and comparators remain in $K$. Compared with Theorem~\ref{thm:sharp}, the improvement from $\ajoint$ to $\rho_{\gamma,c}$ comes from the enlarged query region, with the optimization constraint unchanged. Corollary~\ref{cor:feasibility-cost} shows that enlarging the query region further, even to the whole box, does not improve the worst-case coefficient.

The first-order-to-zeroth-order (FOTZO) conversion of \citet{pedramfar2024linear} and its two-point version (FOTZO-2P) replace each gradient query in Corollary~\ref{cor:origin-regret} by one stochastic value or by two exact values, respectively, at feasible points. Their conversion Stochastic Full-information To Trivial query (SFTT) handles feedback observed only at played points. It divides the rounds into blocks, keeps a base action fixed within each block, and plays the query point on one uniformly sampled round of the block. It therefore observes the objective only at points that it plays.

\begin{corollary}\label{cor:origin-feedback}
Let $K\subseteq[0,1]^d$ be compact and convex with $\zero\in K$, and let $F_1,\ldots,F_T\in\Ujoint$ be fixed in advance, with $\norm{\nabla F_t}\le M_1$ and $0\le F_t\le M_0$ on $[0,1]^d$. Gradient observations are as in Corollary~\ref{cor:origin-regret}, and a value observation at $q\in K$ has conditional mean $F_t(q)$ and absolute value at most $B_0\ge M_0$. In both cases the conditioning is on the history and on every random choice of the current round made before the response, including the choices that determine $q$. For (a), (b), and (d), assume that the geometric data $V$, $x_\circ$, and $r_K$ of Section~\ref{sec:algorithm} are supplied. The following $\rho_{\gamma,c}$-regret bounds hold, with constants that depend on $K$ and these geometric data but not on $T$, $\gamma$, or $c$. All actions and queries lie in $K$. In (a) and (b), the learner may query feasible points after choosing its action. In (c) and (d), it observes only the played point.
\begin{enumerate}[label=(\alph*)]
\item With two exact function values per round: $O(M_1\sqrt T)$.
\item With one stochastic function value per round: $O\bigl((B_0+M_1)T^{3/4}\bigr)$.
\item With one stochastic gradient at the played point: $O(B_1T^{2/3})$.
\item With one stochastic function value at the played point: $O\bigl((B_0+M_1)T^{4/5}\bigr)$.
\end{enumerate}
With Improved Ader in place of projected gradient ascent, the bounds in (a) and (b), multiplied by $\sqrt{1+P_T(u)}$, also hold for the dynamic $\rho_{\gamma,c}$-regret against every deterministic comparator sequence $u\in K^T$.
\end{corollary}
Parts (a) and (b) apply FOTZO-2P and FOTZO to the algorithm of Corollary~\ref{cor:origin-regret}, and parts (c) and (d) then apply SFTT. The proof is in Appendix~\ref{app:origin-feedback}. It also checks that all radial and smoothed queries lie in $K$, which uses $\zero\in K$.

\section{Outer Bound over Convex Sets Containing the Origin}\label{sec:origin-converse}
The hard objectives of Section~\ref{sec:converse} cannot be reused here, because a gradient query at the origin reveals their hidden coordinates (Proposition~\ref{prop:origin}). The instances below instead adapt the construction of \citet[Proposition~14]{harshaw2019submodular}: when a query places little mass on the hidden coordinates, the objective depends only on its total mass. We also make the objective depend only on the total mass when this mass is large. For every query point in the box that is fixed in advance, the response then reveals nothing about the hidden coordinates, except with exponentially small probability over their choice.

The bound is Theorem~\ref{thm:origin-converse}. Sections~\ref{sec:origin-two-variable} and~\ref{sec:origin-lifting} prove it, and Section~\ref{sec:origin-consequences} derives consequences for online algorithms and for general convex sets.

At $\gamma=c=1$ the construction takes a simple form. As in Section~\ref{sec:converse}, write $u$ and $v$ for the masses that a point places on the hidden coordinates and on the others, both divided by $\ell$. Put $q(t)=1-e^{-t}$, fix a small $g>0$, and let
\[
 H(u,v)=q(w)+e^{-w}\max\{u-g,0\},\qquad w=v+\min\{u,g\}.
\]
When $u\le g$, the value $H(u,v)=q(u+v)$ depends only on the total mass. The feasible set allows total mass at most one, so every point with small hidden mass, including the origin, has value at most $q(1)=1-1/e$. The point that places all its mass on the hidden coordinates has $(u,v)=(1,0)$ and $w=g$, and its value is
\[
 q(g)+e^{-g}(1-g)=1-ge^{-g}\ge1-g.
\]

The partial derivatives of $H$ are
\[
 H_u=H_v=e^{-w}\quad(u<g),\qquad H_u=e^{-w},\quad H_v=e^{-w}(1-u+g)\quad(u>g).
\]
For $0\le u\le1$ and $v\ge0$, all these expressions are nonnegative and nonincreasing in $u$ and $v$, and they agree at $u=g$. Hence $H$ is monotone and DR-submodular.

This function does not hide the hidden coordinates from every query in the box. At the infeasible point $\one$ we have $u=1$ for every hidden set, and the two partial derivatives of $H$ there are $e^{-w}$ and $ge^{-w}$, so a gradient query reveals the hidden coordinates. When the query is chosen without knowledge of the hidden set, $u$ is large only if the total mass is large, except with small probability. We therefore change $H$ only where $w\ge2$, which does not affect points of total mass at most one. From $w=2$ on, the weight $e^{-w}$ of the hidden mass above $g$ is replaced by a linear function that reaches zero at $w=3$, and $q$ is continued with slope $e^{-2}$ up to $w=3$ and stays constant afterwards. The resulting function is constant for $w\ge3$. Since $w\ge u+v-1$, this covers every point of total mass at least four.

For general $(\gamma,c)$, the exponential derivative is clipped at a curvature-dependent floor, which gives the coefficient \eqref{eq:origin-integral}, and the linear continuation ends at the value $r$, which is also the slope of $q$ from there on. Averaging over small nonnegative shifts then makes the function smooth and preserves its dependence on the total mass alone. Throughout this section, put
\begin{equation}\label{eq:mass-threshold}
 S_\tau=3+\frac1\tau,
\end{equation}
which is the total mass beyond which the objective depends only on the total mass. The next theorem shows that no algorithm with polynomially many queries improves $\rho_{\gamma,c}$ by a fixed amount, wherever in the box it places them.

\begin{theorem}\label{thm:origin-converse}
Fix $\gamma\in(0,1]$, $c\in(0,1]$, and $\epsilon\in(0,1/4)$. Put $k=\lceil512S_\tau/\epsilon\rceil$, $\eta_\epsilon=\epsilon/512$, and $a_\epsilon=\epsilon/(512k)$, so that $a_\epsilon\ge\epsilon^2/(512\cdot513\,S_\tau)$. The following holds for every integer $\ell$ above a threshold that depends on $(\gamma,c,\epsilon)$. For $d=k\ell$, let
\begin{equation}\label{eq:origin-hard-set}
 K^0_{k,\ell}=\{x\in[0,1]^d:\one^\top x\le\ell\}.
\end{equation}
There is a finite family of $C^\infty$ functions $F_R\in\Fjoint$ with $F_R(\zero)=0$, $\max_{x\in K^0_{k,\ell}}F_R(x)=1$, $\norm{\nabla F_R(x)}\le1$ throughout the box, and $1$-Lipschitz gradients, for which the following statement holds. Consider a randomized algorithm that returns $X\in K^0_{k,\ell}$ after at most $Q$ queries to a local oracle of radius $\eta_\epsilon$. The queries may be placed at arbitrary points of $[0,1]^d$. If $Q+1\le\exp(a_\epsilon d)$, then some $F_R$ satisfies
\[
 \E F_R(X)\le\rho_{\gamma,c}+\epsilon/2\qquad\text{and}\qquad
 \Prob\{F_R(X)>\rho_{\gamma,c}+\epsilon/4\}\le\exp(-a_\epsilon d).
\]
Each maximum is attained at the incidence vector of a set of $\ell$ coordinates. In particular, $\rho_{\gamma,c}$ is the optimal approximation coefficient, in the worst case over compact convex sets containing $\zero$, for both $\Fjoint$ and $\Ujoint$. This holds for value-and-gradient queries that are restricted to the feasible set, and also when such queries may be placed anywhere in $[0,1]^d$.
\end{theorem}

The proof of Theorem~\ref{thm:origin-converse} has two stages. The first determines the coefficient $\rho_{\gamma,c}$. Section~\ref{sec:origin-two-variable} carries out the construction above for general $(\gamma,c)$ and smooths it, and Lemma~\ref{lem:origin-base} collects the properties of the resulting function $f(u,v)$. Unlike in Section~\ref{sec:agreement}, no further modification of $f$ is needed, because $f$ already depends only on $u+v$ where queries chosen without knowledge of the hidden set fall.

The second stage passes to $d$ coordinates and to adaptive algorithms. Section~\ref{sec:origin-lifting} evaluates $f$ at the masses $(u,v)$ of a point $x\in[0,1]^d$, which gives the objectives $F_R$. Lemma~\ref{lem:origin-instance} verifies the properties stated in the theorem and bounds the probability that a fixed query detects the hidden set. Lemma~\ref{lem:reference} then handles adaptive algorithms and completes the proof.

\subsection{The two-variable function}\label{sec:origin-two-variable}
This subsection constructs the function that hides the set $R$, both from queries with small hidden mass and from queries with large total mass. The next lemma builds a two-variable function whose maximum over the triangle $u,v\ge0$, $u+v\le1$ is close to one and is attained at $(1,0)$. When $u$ is small or $u+v$ is large, this function depends only on $u+v$. At points with small $u$ and total mass one, its value is at most $\rho_{\gamma,c}+\epsilon/4$ times that maximum.

\begin{lemma}\label{lem:origin-base}
Let $\gamma,c\in(0,1]$ and $\epsilon\in(0,1/4)$, put $g=\epsilon/64$ and $\delta=g/8$, and let $k\ge2$ be an integer. There are a $C^\infty$ function $f$ on a neighborhood of $[0,1]\times[0,k-1]$ and a nondecreasing function $\bar q:[0,\infty)\to[0,\infty)$ with the following properties.
\begin{enumerate}[label=(\alph*)]
\item On $[0,1]\times[0,k-1]$, $f$ is nonnegative, monotone, $\gamma$-weakly DR-submodular, and of curvature at most $c$, and both of its partial derivatives are at most one. Moreover $f(0,0)=0$.
\item $f(u,v)=\bar q(u+v)$ at every point of $[0,1]\times[0,k-1]$ with $u<g-\delta$ or $u+v\ge S_\tau$.
\item The maximum $m$ of $f$ over $\{(u,v):u,v\ge0,\ u+v\le1\}$ is attained at $(1,0)$. It satisfies $m\ge1/2$ and $\bar q(1)\le(\rho_{\gamma,c}+\epsilon/4)\,m$.
\end{enumerate}
\end{lemma}
\begin{proof}
We first define a function $H$ with the required structure and then smooth it. It is built from the function
\begin{equation}\label{eq:origin-clipped}
 a_0(t)=\max\Bigl\{\frac r\tau,\ r+ce^{-\tau t}\Bigr\}\qquad(t\ge0).
\end{equation}
Since $r\le\tau$ and $r+c=1$, we have $a_0(0)=1$. The function $a_0$ is continuous and nonincreasing, with values in $[r/\tau,1]$. It equals $r+ce^{-\tau t}$ up to some $t_0\in[0,\infty]$ and $r/\tau$ afterwards.

Put $t_1=2+1/\tau$ and define two functions on $[0,\infty)$ by
\begin{equation}\label{eq:origin-profile}
 e(t)=\begin{cases}a_0(t),&t<2,\\ a_0(2),&2\le t<t_1,\\ r/\tau,&t\ge t_1,\end{cases}\qquad
 a(t)=\begin{cases}a_0(t),&t<2,\\ a_0(2)-\tau\bigl(a_0(2)-r\bigr)(t-2),&2\le t<t_1,\\ r,&t\ge t_1.\end{cases}
\end{equation}
Finally let $q(t)=\int_0^t\tau e(z)\,dz$. The function $\tau e$ will be the slope of $H$ in the total mass when $u$ is small, and $a$ will be the weight of the hidden mass above $g$.

We record the properties of $e$ and $a$ that the proof uses. Since $a_0(2)\ge r/\tau\ge r$, both functions are nonincreasing. The function $a$ is continuous, because $\tau(t_1-2)=1$ makes the linear piece end at the value $r$. Moreover,
\begin{equation}\label{eq:origin-profile-ranges}
 \frac r\tau\le e(t)\le1,\qquad r\le a(t)\le e(t),\qquad a(t)=e(t)\ \text{ for }t<2.
\end{equation}
We verify the inequality $a\le e$ on the last two pieces. If $2\le t<t_1$, then $a(t)\le a_0(2)=e(t)$. If $t\ge t_1$, then $a(t)=r\le r/\tau=e(t)$.

The derivative of $a$ is related to $e$ in one of two ways. We call $t$ a \emph{sloped} point if $t<\min\{t_0,2\}$ or $2<t<t_1$, and a \emph{flat} point if $t_0<t<2$ or $t>t_1$. Every $t\ge0$ except $t_0$, $2$, and $t_1$ is of exactly one kind, and
\begin{equation}\label{eq:origin-profile-derivative}
 a'(t)=\begin{cases}-\tau\bigl(e(t)-r\bigr),&t\text{ sloped},\\ 0,&t\text{ flat},\end{cases}
 \qquad e(t)=\frac r\tau\ \text{ if $t$ is flat}.
\end{equation}
For $t<\min\{t_0,2\}$, this holds because $a'(t)=-\tau ce^{-\tau t}=-\tau(a_0(t)-r)$. For $2<t<t_1$, it is the slope of the linear piece in \eqref{eq:origin-profile}. On the flat points, $a$ is constant and $e=r/\tau$ by definition.

We next record the properties of $q$. The integrand $\tau e$ is nonnegative, nonincreasing, and at most one. Hence $q$ is nondecreasing, concave, and $1$-Lipschitz, and $q(0)=0$.

The function $e$ is continuous except possibly at $t_1$, so $q'(t)=\tau e(t)$ for every $t\ne t_1$. At $t_1$, the slope of $q$ changes from $\tau a_0(2)$ to $r$, and $q$ need not be differentiable there.

We also need the value of $q$ at one. For $t\le1$, $\tau e(t)=\tau a_0(t)=\max\{r,\tau(r+ce^{-\tau t})\}$ is the integrand in \eqref{eq:origin-integral}, and therefore
\begin{equation}\label{eq:origin-profile-value}
 q(1)=\rho_{\gamma,c}.
\end{equation}
For $t\ge t_1$, we have $q(t)=q(t_1)+r(t-t_1)$.

For $u,v\ge0$, put
\begin{equation}\label{eq:origin-raw-profile}
 w=v+\min\{u,g\},\qquad h=\max\{u-g,0\},
 \qquad H(u,v)=q(w)+a(w)h.
\end{equation}
The function $H$ is continuous and locally Lipschitz, and $w+h=u+v$. We show that it depends only on $u+v$ in two regions. If $u\le g$, then $h=0$ and $w=u+v$, so
\begin{equation}\label{eq:origin-raw-agreement}
 H(u,v)=q(u+v)\qquad(u\le g).
\end{equation}
If $w\ge t_1$, then $a(w)=r$, and $q$ has slope $r$ on $[w,w+h]$. Hence $q(w)+rh=q(w+h)$, and
\begin{equation}\label{eq:origin-raw-tail}
 H(u,v)=q(u+v)\qquad(w\ge t_1).
\end{equation}
At $(1,0)$, $w=g$ and $h=1-g$. Since $q(g)\ge0$ and $a(g)=a_0(g)\ge r+ce^{-\tau g}\ge e^{-\tau g}\ge1-g$,
\begin{equation}\label{eq:origin-raw-optimum}
 H(1,0)=q(g)+a(g)(1-g)\ge(1-g)^2\ge1-2g.
\end{equation}

We compute the partial derivatives of $H$ on the enlarged rectangle $[0,1+\delta]\times[0,k-1+\delta]$. There $w\ge0$, and $0\le h\le1+\delta-g<1$ because $\delta<g$. Call a point $(u,v)$ \emph{regular} if $u\ne g$ and $w\notin\{t_0,2,t_1\}$. The points that are not regular form a set of measure zero. At a regular point, $q$ and $a$ are differentiable at $w$ with $q'(w)=\tau e(w)$, and differentiating \eqref{eq:origin-raw-profile} gives
\begin{equation}\label{eq:origin-raw-partials}
 H_u=\begin{cases}\tau e(w),&u<g,\\a(w),&u>g,\end{cases}
 \qquad H_v=\tau e(w)+a'(w)h.
\end{equation}
Substituting \eqref{eq:origin-profile-derivative} into the formula for $H_v$,
\begin{equation}\label{eq:origin-bad-partial}
 H_v=\begin{cases}\tau\bigl[e(w)(1-h)+rh\bigr],&w\text{ sloped},\\ r,&w\text{ flat}.\end{cases}
\end{equation}

We claim that, at every regular point,
\begin{equation}\label{eq:origin-global-ranges}
 r\le H_u\le1,\qquad \tau r\le H_v\le\tau,\qquad\text{and}\qquad H_v\le H_u\ \text{ if }u+v<2.
\end{equation}
For $H_u$, the value is $\tau e(w)\in[r,\tau]$ or $a(w)\in[r,1]$ by \eqref{eq:origin-profile-ranges}, and $\tau\le1$. For $H_v$ at a sloped point, the bracket in \eqref{eq:origin-bad-partial} is an average of $e(w)$ and $r$ with weights $1-h$ and $h$. Both numbers lie in $[r,1]$, so $H_v\in[\tau r,\tau]$. At a flat point, $H_v=r$ satisfies $\tau r\le r\le\tau$.

For the last inequality in \eqref{eq:origin-global-ranges}, let $u+v<2$. Then $w<2$, and $a(w)=e(w)$ by \eqref{eq:origin-profile-ranges}. Since $a'(w)h\le0$, \eqref{eq:origin-raw-partials} gives $H_v\le\tau e(w)$. The value of $H_u$ is either $\tau e(w)$ or $a(w)=e(w)\ge\tau e(w)$, so $H_v\le H_u$ in both cases.

We next show that, for ordered regular points $(u,v)\le(u',v')$,
\begin{equation}\label{eq:origin-raw-weak}
 H_u(u,v)\ge\tau H_u(u',v'),\qquad H_v(u,v)\ge\tau H_v(u',v').
\end{equation}
Write $w,h$ and $w',h'$ for the corresponding values in \eqref{eq:origin-raw-profile}. Both $w$ and $h$ are nondecreasing in $u$ and $v$, so $w\le w'$ and $h\le h'$. Since $a$ and $e$ are nonincreasing, $a(w)\ge a(w')$ and $e(w)\ge e(w')$.

We prove the first inequality in \eqref{eq:origin-raw-weak}. If both points lie on the same side of the line $u=g$, then \eqref{eq:origin-raw-partials} and the monotonicity of $a$ and $e$ give $H_u(u,v)\ge H_u(u',v')$. The only other case is $u<g<u'$. Then $H_u(u,v)=\tau e(w)\ge\tau e(w')\ge\tau a(w')=\tau H_u(u',v')$, where $e(w')\ge a(w')$ is part of \eqref{eq:origin-profile-ranges}.

For the second inequality, suppose first that $w'$ is flat. Then $H_v(u',v')=r$, and \eqref{eq:origin-global-ranges} gives $H_v(u,v)\ge\tau r=\tau H_v(u',v')$.

Suppose next that $w$ and $w'$ are both sloped. The expression $e(1-h)+rh$ is nondecreasing in $e$, because $h<1$, and nonincreasing in $h$, because $e\ge r$. With $e(w)\ge e(w')$ and $h\le h'$, \eqref{eq:origin-bad-partial} gives $H_v(u,v)\ge H_v(u',v')$.

It remains to treat a flat $w$ and a sloped $w'$. By the definition of sloped and flat points and $w\le w'$, this is possible only if $t_0<w<2<w'<t_1$. In this case $a_0(2)=r/\tau$ because $t_0<2$, and hence $e(w')=r/\tau$. By \eqref{eq:origin-bad-partial},
\[
 H_v(u',v')=\tau\Bigl[\frac r\tau(1-h')+rh'\Bigr]=r(1-h')+\tau rh'\le r=H_v(u,v).
\]
This proves \eqref{eq:origin-raw-weak} in all cases.

We also need that $H$ itself is nondecreasing in each coordinate on the enlarged rectangle. We begin with $u$ and fix $v$. For $u\le g$, $H(u,v)=q(u+v)$ is nondecreasing in $u$. For $u\ge g$, the value $w=v+g$ does not depend on $u$, and
\[
 H(u,v)=q(v+g)+a(v+g)(u-g)
\]
is an affine function of $u$ with slope $a(v+g)\ge r\ge0$. Hence $H(\cdot,v)$ is nondecreasing.

Now fix $u$. If $u\le g$, then $H(u,v)=q(u+v)$ is nondecreasing in $v$. If $u>g$, then $w=v+g$, and $(u,v)$ is regular for all but at most three values of $v$. At the regular points, $H_v\ge\tau r\ge0$ by \eqref{eq:origin-global-ranges}. A continuous function whose derivative exists and is nonnegative at all but finitely many points is nondecreasing, and so $H(u,\cdot)$ is nondecreasing.

We now smooth $H$. Let $\zeta_\delta$ be a nonnegative $C^\infty$ function on $\R^2$ with integral one and with compact support in $(0,\delta)^2$, and define
\begin{equation}\label{eq:origin-mollification}
 \widetilde H(u,v)=\int_{\R^2}H(u+\vartheta_1,v+\vartheta_2)\zeta_\delta(\vartheta)\,d\vartheta,
 \qquad f(u,v)=\widetilde H(u,v)-\widetilde H(0,0).
\end{equation}
The support of $\zeta_\delta$ is a compact subset of $(0,\delta)^2$, so the shifted arguments remain nonnegative when $(u,v)$ ranges over a small neighborhood of $[0,1]\times[0,k-1]$. Hence $f$ is defined and $C^\infty$ on such a neighborhood. For fixed $(u,v)$, the point $(u+\vartheta_1,v+\vartheta_2)$ is regular for almost every $\vartheta$. The local Lipschitz bound on $H$ and dominated convergence permit differentiation under the integral, so
\begin{equation}\label{eq:origin-smooth-partials}
 f_i(z)=\int_{\R^2}H_i(z+\vartheta)\zeta_\delta(\vartheta)\,d\vartheta\qquad(i\in\{u,v\}).
\end{equation}

For (a), integrating the first two parts of \eqref{eq:origin-global-ranges} against $\zeta_\delta$ and using \eqref{eq:origin-smooth-partials} gives
\begin{equation}\label{eq:origin-smooth-ranges}
 r\le f_u\le1,\qquad\tau r\le f_v\le\tau
 \qquad\text{on }[0,1]\times[0,k-1].
\end{equation}
Hence $f$ is monotone with partial derivatives at most one, and $f(0,0)=0$ by definition, so $f\ge0$. For any two points $z,z'$ of the rectangle, \eqref{eq:origin-smooth-ranges} gives $f_u(z)\ge r\ge rf_u(z')$ and $f_v(z)\ge r\tau\ge rf_v(z')$. This is curvature at most $1-r=c$.

For weak diminishing returns, let $z\le z'$ be two points of the rectangle. For almost every $\vartheta$ in the support of $\zeta_\delta$, both $z+\vartheta$ and $z'+\vartheta$ are regular. These points are ordered and lie in the enlarged rectangle, so \eqref{eq:origin-raw-weak} gives $H_i(z+\vartheta)\ge\tau H_i(z'+\vartheta)$. Multiplying by $\zeta_\delta(\vartheta)\ge0$, integrating, and using \eqref{eq:origin-smooth-partials} gives $f_i(z)\ge\tau f_i(z')$. Since $\tau\ge\gamma$ and $f_i(z')\ge0$, $f$ is $\gamma$-weakly DR-submodular.

For (b), we show that
\begin{equation}\label{eq:origin-shifted-agreement}
 H(u+\vartheta_1,v+\vartheta_2)=q(u+v+\vartheta_1+\vartheta_2)
\end{equation}
for every $\vartheta$ in the support of $\zeta_\delta$, in each of the two regions. If $u<g-\delta$, then $u+\vartheta_1<g$, and \eqref{eq:origin-shifted-agreement} is \eqref{eq:origin-raw-agreement} at the shifted point. Now let $u+v\ge S_\tau=t_1+1$, and let $w$ and $h$ be the values \eqref{eq:origin-raw-profile} at the shifted point. Its total mass is at least $t_1+1$, and $h<1$ on the enlarged rectangle. Hence $w=u+v+\vartheta_1+\vartheta_2-h>t_1$, and \eqref{eq:origin-shifted-agreement} is \eqref{eq:origin-raw-tail} at the shifted point.

The point $(0,0)$ belongs to the first region, so $H(\vartheta_1,\vartheta_2)=q(\vartheta_1+\vartheta_2)$. Integrating \eqref{eq:origin-shifted-agreement} against $\zeta_\delta$ and subtracting $\widetilde H(0,0)$ gives $f(u,v)=\bar q(u+v)$ in both regions, with
\begin{equation}\label{eq:origin-exact-agreement}
 \bar q(t)=\int_{\R^2}\bigl[q(t+\vartheta_1+\vartheta_2)-q(\vartheta_1+\vartheta_2)\bigr]\zeta_\delta(\vartheta)\,d\vartheta.
\end{equation}
The function $\bar q$ is nonnegative and nondecreasing because $q$ is nondecreasing.

For (c), let $(u,v)$ belong to the triangle. By monotonicity, $f(u,v)\le f(1-v,v)$, so it suffices to maximize $f$ on the edge $u+v=1$. The derivative of $u\mapsto f(u,1-u)$ is $f_u-f_v$. On this edge, every shifted point in \eqref{eq:origin-smooth-partials} has total mass at most $1+2\delta<2$. The last part of \eqref{eq:origin-global-ranges} therefore gives $H_v\le H_u$ at almost every shifted point, and integration gives $f_v\le f_u$. The maximum is therefore attained at $u=1$, that is, at $(1,0)$, and $m=f(1,0)$.

We bound $m$ from below. Since $H$ is nondecreasing in each coordinate and the shifts are nonnegative, $\widetilde H(1,0)\ge H(1,0)\ge1-2g$ by \eqref{eq:origin-raw-optimum}. Each shift in the support of $\zeta_\delta$ satisfies $\vartheta_1+\vartheta_2\le2\delta$. Since $q(0)=0$ and $q$ is $1$-Lipschitz, \eqref{eq:origin-raw-agreement} gives $\widetilde H(0,0)\le2\delta$. Hence
\begin{equation}\label{eq:origin-smoothed-optimum}
 m=\widetilde H(1,0)-\widetilde H(0,0)\ge1-2g-2\delta\ge1-3g\ge\frac12.
\end{equation}
It remains to bound $\bar q(1)$. Since $q$ is concave and $q(0)=0$, $q(1+x)-q(x)\le q(1)$ for every $x\ge0$. Integrating this inequality with $x=\vartheta_1+\vartheta_2$ in \eqref{eq:origin-exact-agreement} and using \eqref{eq:origin-profile-value} gives $\bar q(1)\le\rho_{\gamma,c}$. By \eqref{eq:origin-smoothed-optimum}, $\rho_{\gamma,c}\le1$, and $g=\epsilon/64\le1/256$,
\[
 \frac{\bar q(1)}m\le\frac{\rho_{\gamma,c}}{1-3g}
 \le\rho_{\gamma,c}+\frac{3g}{1-3g}\le\rho_{\gamma,c}+4g\le\rho_{\gamma,c}+\frac\epsilon4.
\]
\end{proof}

\subsection{Lifting to \texorpdfstring{$d$}{d} coordinates and proof of Theorem~\ref{thm:origin-converse}}\label{sec:origin-lifting}
We now lift $f$ to $d=k\ell$ coordinates. As in Section~\ref{sec:embedding}, partition the coordinates into $\ell$ blocks of size $k$, choose one coordinate uniformly at random from each block, independently across blocks, and let $R$ be the set of chosen coordinates. Let $u_R$, $v_R$, and $s=u_R+v_R$ be the aggregates in \eqref{eq:aggregation}. With $g$, $\delta$, $f$, $\bar q$, and $m$ from Lemma~\ref{lem:origin-base}, define
\begin{equation}\label{eq:origin-normalization}
 F_R(x)=\frac{f(u_R(x),v_R(x))}{m},\qquad
 \bar G(x)=\frac{\bar q(s(x))}{m}.
\end{equation}
The reference function $\bar G$ does not depend on $R$. The next lemma verifies the assumptions of Lemma~\ref{lem:reference} for this family. It bounds $\bar G$ on the feasible set and shows that a query chosen without knowledge of $R$ distinguishes $F_R$ from $\bar G$ only with exponentially small probability.

\begin{lemma}\label{lem:origin-instance}
Let $k\ge512S_\tau/\epsilon$ be an integer, let $\eta_\epsilon=\epsilon/512$ and $d=k\ell$, and let $K^0_{k,\ell}$ be the set in \eqref{eq:origin-hard-set}.
\begin{enumerate}[label=(\alph*)]
\item Each $F_R$ is $C^\infty$, belongs to $\Fjoint$, and satisfies $F_R(\zero)=0$ and $\max_{x\in K^0_{k,\ell}}F_R(x)=F_R(\one_R)=1$, where $\one_R$ is the incidence vector of $R$. For every $\ell$ above a threshold that depends only on $(\gamma,c,\epsilon)$ and $k$, $\norm{\nabla F_R}\le1$ on $[0,1]^d$ and $\nabla F_R$ is $1$-Lipschitz.
\item For every $x\in K^0_{k,\ell}$, $0\le\bar G(x)\le\rho_{\gamma,c}+\epsilon/4$.
\item For each fixed $x\in[0,1]^d$, with probability at least $1-e^{-g\ell/4}$ over $R$, the functions $F_R$ and $\bar G$ agree on $\mathcal N_{\eta_\epsilon}(x)$.
\end{enumerate}
\end{lemma}
The proof is in Appendix~\ref{app:origin-instance}. For a point of large total mass, part (c) holds for every $R$ by Lemma~\ref{lem:origin-base}(b). For the other points, it follows from an exponential-moment bound for the hidden mass.

\begingroup\renewcommand{\proofname}{Proof of Theorem~\ref{thm:origin-converse}}
\begin{proof}
Let $F_R$ and $\bar G$ be as in \eqref{eq:origin-normalization}, with $k=\lceil512S_\tau/\epsilon\rceil$. Since $S_\tau/\epsilon\ge1$, we have $k\le513S_\tau/\epsilon$, and the constant $a_\epsilon=\epsilon/(512k)$ is at least $\epsilon^2/(512\cdot513\,S_\tau)$. Let $\ell$ be above the threshold in Lemma~\ref{lem:origin-instance}(a) and large enough that $e^{-a_\epsilon d}\le\epsilon/4$. Lemma~\ref{lem:origin-instance}(a) gives the stated properties of the functions $F_R$. There are $k^\ell$ choices of $R$, so the family is finite.

We apply Lemma~\ref{lem:reference} with $K=K^0_{k,\ell}$, $\mathcal P=[0,1]^d$, $\eta=\eta_\epsilon$, $\bar F=\bar G$, $\bar\alpha=\rho_{\gamma,c}+\epsilon/4$, and $\mu=e^{-g\ell/4}$, where $g=\epsilon/64$. Its assumptions hold by Lemma~\ref{lem:origin-instance}. Since $d=k\ell$, we have $a_\epsilon d=g\ell/8$. With $Q+1\le e^{a_\epsilon d}$,
\begin{equation}\label{eq:origin-exceptional}
 (Q+1)e^{-g\ell/4}\le e^{g\ell/8-g\ell/4}=e^{-a_\epsilon d}\le\frac\epsilon4.
\end{equation}
Lemma~\ref{lem:reference}(a) therefore gives some $R$ for which
\begin{align*}
 \Prob\{F_R(X)>\rho_{\gamma,c}+\epsilon/4\}&\le(Q+1)e^{-g\ell/4}\le e^{-a_\epsilon d},\\
 \E F_R(X)&\le\rho_{\gamma,c}+\frac\epsilon4+(Q+1)e^{-g\ell/4}\le\rho_{\gamma,c}+\frac\epsilon2.
\end{align*}

For the last statement, Corollary~\ref{cor:origin-regret} attains $\rho_{\gamma,c}$ on $\Ujoint$ with queries in the feasible set, and $\Ujoint$ contains $\Fjoint$ by Lemma~\ref{lem:structure}(b). The outer bound holds on $\Fjoint$, and hence on $\Ujoint$, for queries anywhere in $[0,1]^d$. Therefore $\rho_{\gamma,c}$ is the optimal coefficient for both classes, with or without the restriction to feasible queries.
\end{proof}
\endgroup

Theorem~\ref{thm:origin-converse} is stated for dimensions that are multiples of $k$. Let $d$ be sufficiently large and not a multiple of $k$. Put $\ell=\lfloor d/k\rfloor$ and $j=d-k\ell$, write $x=(x',x'')$ with $x'\in[0,1]^{k\ell}$ and $x''\in[0,1]^j$, and define
\[
 K'=K^0_{k,\ell}\times[0,1]^j,\qquad F'_R(x)=F_R(x'),\qquad \bar G'(x)=\bar G(x').
\]
The set $K'$ contains $\zero$. The partial derivatives of $F'_R$ in the coordinates of $x''$ are zero, and its other partial derivatives are those of $F_R$ at $x'$. Hence $F'_R$ keeps all the properties stated in the theorem, and its maximum over $K'$ is one.

We check that the two functions agree near a fixed query point $x\in[0,1]^d$. The first $k\ell$ coordinates of every point of $\mathcal N_{\eta_\epsilon}(x)$ form a point of $\mathcal N_{\eta_\epsilon}(x')$. By Lemma~\ref{lem:origin-instance}(c), $F'_R$ and $\bar G'$ therefore agree on $\mathcal N_{\eta_\epsilon}(x)$ with probability at least $1-e^{-g\ell/4}$, and Lemma~\ref{lem:reference} applies as in the proof of the theorem.

Finally, $d<k(\ell+1)\le2k\ell$. The condition $Q+1\le\exp(a_\epsilon d/2)$ thus implies $Q+1\le\exp(a_\epsilon k\ell)$, and both bounds of the theorem hold with $a_\epsilon/2$ in place of $a_\epsilon$.

The theorem excludes $c=0$. In that case the objectives are affine, and the coefficient is one by Lemma~\ref{lem:structure}(c).

\subsection{Consequences: online algorithms and the cost of feasible queries}\label{sec:origin-consequences}
Theorem~\ref{thm:origin-converse} concerns one objective and feasible sets that contain the origin. This section extends it to online algorithms and then uses it to measure what is lost, over general convex sets, when every query must be feasible.

Corollary~\ref{cor:origin-online} shows that $\rho_{\gamma,c}$ is also the best coefficient online, so the guarantee of Corollary~\ref{cor:origin-regret} cannot be improved. Corollary~\ref{cor:feasibility-cost} combines the outer bounds of this section and of Section~\ref{sec:converse} with the matching algorithms. It answers the main question of the paper: over general convex sets, restricting queries to the feasible set lowers the optimal coefficient from $\rho_{\gamma,c}$ to $\ajoint$. Proposition~\ref{prop:same-sets} then proves both outer bounds on the same polytopes, which rules out the feasible set as the cause of the difference.

We begin with online algorithms. As in Section~\ref{sec:online-origin}, repeating one hard objective gives an online outer bound: every coefficient larger than $\rho_{\gamma,c}$ incurs linear regret, wherever the learner places its queries.

\begin{corollary}\label{cor:origin-online}
Fix $\gamma\in(0,1]$, $c\in(0,1]$, and $\epsilon\in(0,1/4)$, and let $k$, $a_\epsilon$, $\eta_\epsilon$, and the family $\{F_R\}$ be as in Theorem~\ref{thm:origin-converse}, with $\ell$ sufficiently large and $d=k\ell$. Consider any horizon $T$ and any online algorithm that plays $x_1,\ldots,x_T\in K^0_{k,\ell}$ and makes at most $Q$ queries in total, at arbitrary points of $[0,1]^d$, to a local oracle of radius $\eta_\epsilon$, with $Q+1\le\exp(a_\epsilon d)$. For some $R$ and the sequence $F_t=F_R$,
\begin{equation}\label{eq:origin-online-lower}
 \Reg_{\rho_{\gamma,c}+\epsilon}(T)\ge\epsilon T/2.
\end{equation}
Consequently, no online algorithm with queries to a local oracle of radius $\eta_\epsilon$ has a polynomial $(\rho_{\gamma,c}+\epsilon)$-regret guarantee on $\Fjoint(1)$ over convex sets $K$ containing the origin, even with queries in $\mathcal Q_1(K)=[0,1]^d$.
\end{corollary}
\begin{proof}
The proof of Theorem~\ref{thm:origin-converse} verifies the assumptions of Lemma~\ref{lem:reference} with $\bar\alpha=\rho_{\gamma,c}+\epsilon/4$ and $\mu=e^{-g\ell/4}$. Part (b) of that lemma and \eqref{eq:origin-exceptional} give some $R$ with
\[
 \E\sum_{t=1}^TF_R(x_t)\le T\Bigl[\rho_{\gamma,c}+\frac\epsilon4+(Q+1)e^{-g\ell/4}\Bigr]\le T\Bigl(\rho_{\gamma,c}+\frac\epsilon2\Bigr).
\]
The maximum of $F_R$ over $K^0_{k,\ell}$ is one, so the comparator value is $T$ and
\[
 \Reg_{\rho_{\gamma,c}+\epsilon}(T)\ge(\rho_{\gamma,c}+\epsilon)T-T(\rho_{\gamma,c}+\epsilon/2)=\epsilon T/2,
\]
which is \eqref{eq:origin-online-lower}.

For the last claim, every $F_R$ belongs to $\Fjoint(1)$ by Theorem~\ref{thm:origin-converse}, and $\zero\in K^0_{k,\ell}$. Suppose that some algorithm has a polynomial $(\rho_{\gamma,c}+\epsilon)$-regret guarantee on $\Fjoint(1)$ over convex sets containing the origin. As shown in the proof of Corollary~\ref{cor:online}, there is an integer $n$ such that, for $T=d^n$ and all large $d$, such a guarantee makes the regret less than $\epsilon T/2$ and its query budget satisfies $Q+1\le\exp(a_\epsilon d)$. For $d=k\ell$ with $\ell$ large, this contradicts \eqref{eq:origin-online-lower}.
\end{proof}

We turn to general convex sets. The next corollary gives the optimal coefficient for feasible and for unrestricted queries, and the difference $\rho_{\gamma,c}-\ajoint$ is the cost of feasible queries.

\begin{corollary}\label{cor:feasibility-cost}
Let $\gamma\in(0,1]$ and $c\in(0,1]$, and consider objectives in $\Fjoint$ or in $\Ujoint$ over arbitrary compact convex sets $K\subseteq[0,1]^d$, with outputs in $K$ and value-and-gradient queries. The optimal approximation coefficient is $\ajoint$ if every query must lie in $K$, and it is $\rho_{\gamma,c}$ if queries may be placed anywhere in $[0,1]^d$. In the second case, queries in $\conv(\{\zero\}\cup K)$ suffice. The same coefficients are optimal if each query instead reveals the objective on an arbitrarily small neighborhood of the query point.
\end{corollary}
\begin{proof}
Suppose first that every query must lie in $K$. By \eqref{eq:offline-average}, $\ajoint$ is achievable on $\Ujoint$ with gradient queries.

For the outer bound, let $\epsilon\in(0,1/4)$. By Theorem~\ref{thm:sharp}, an algorithm with polynomially many queries in $K$ cannot guarantee the coefficient $\ajoint+\epsilon$ on $\Fjoint$, even if each query at $x$ reveals the objective on $\mathcal N_{\eta_\epsilon}(x)$. The same holds on the larger class $\Ujoint$.

This bound transfers to the two weaker types of query. A value-and-gradient query at $x$ is determined by the restriction of the objective to $\mathcal N_{\eta_\epsilon}(x)$. So is the response of an oracle that reveals the objective on an arbitrarily small neighborhood of $x$, by the convention in Section~\ref{sec:setup}. An algorithm that uses only such queries is therefore covered by the bound. Since $\epsilon$ is arbitrary, $\ajoint$ is the optimal coefficient for both classes and both types of query.

Suppose next that queries may be placed anywhere in $[0,1]^d$. For achievability, let $K$ be an arbitrary compact convex subset of $[0,1]^d$. If $K$ is a single point, that point is optimal. Otherwise run the algorithm of Corollary~\ref{cor:origin-regret}(a) on $K$. It plays points $x_t\in K$ and queries the gradient at $Z_tx_t$ with $Z_t\in[0,1]$, and these query points lie in $\conv(\{\zero\}\cup K)$.

The proof of Corollary~\ref{cor:origin-regret} uses the condition $\zero\in K$ in two places. The first is the feasibility of the queries $Z_tx_t$, which is not required here. The second is the case of a set with one point, which we have excluded. The remaining steps use \eqref{eq:origin-linearization}, which holds for all $x$ and $y$ in the box, and the projected-gradient bound for actions in $K$. The guarantee \eqref{eq:origin-offline} therefore holds for $K$, and $\rho_{\gamma,c}$ is achievable on $\Ujoint$.

For the outer bound, the sets $K^0_{k,\ell}$ in \eqref{eq:origin-hard-set} are compact and convex. Let $\epsilon\in(0,1/4)$. By Theorem~\ref{thm:origin-converse}, polynomially many queries in $[0,1]^d$ do not suffice for the coefficient $\rho_{\gamma,c}+\epsilon$ on $\Fjoint$ over these sets, even if each query reveals the objective on $\mathcal N_{\eta_\epsilon}(x)$. As in the first case, $\rho_{\gamma,c}$ is therefore the optimal coefficient for both classes and both types of query.
\end{proof}

The proof uses different feasible sets for the two outer bounds. For each $\epsilon$, the next proposition obtains both bounds on the same polytopes of Section~\ref{sec:converse} and with the same query budget. Only the permitted query points and the hard objectives then differ between the two models.

\begin{proposition}\label{prop:same-sets}
Let $\gamma,c\in(0,1]$ and $\epsilon\in(0,1/4)$. There are an integer $k$ and constants $a_*>0$ and $\eta_*>0$, depending only on $(\gamma,c,\epsilon)$, such that the following holds for all sufficiently large integers $\ell$, with $d=k\ell$ and $K=K_{k,\ell}$ from \eqref{eq:hard-K}. Consider randomized algorithms that return a point $X\in K$ after at most $Q$ queries to a local oracle of radius $\eta_*$, where $Q+1\le\exp(a_*d)$.
\begin{enumerate}[label=(\alph*)]
\item There is a finite family of functions in $\Fjoint(1)$, each with maximum one over $K$, such that every algorithm with queries in $\mathcal Q_{\eta_*}(K)$ satisfies $\E F(X)\le\ajoint+\epsilon$ for some member $F$ of the family.
\item There is a finite family of functions in $\Fjoint(1)$, each with maximum one over $K$, such that every algorithm with queries in $[0,1]^d$ satisfies $\E F(X)\le\rho_{\gamma,c}+\epsilon$ for some member $F$ of the family.
\end{enumerate}
\end{proposition}
\begin{proof}
We first choose $k$. The construction of Section~\ref{sec:converse} uses $k$ only through the tests \eqref{eq:parameter-tests-1}--\eqref{eq:parameter-tests-2} and the bounds $k\ge\max\{10,64/\epsilon\}$. By Lemma~\ref{lem:parameters}, these hold for every integer $k$ with $k\ge1/(\epsilon\pi_{\gamma,c})$ if $\gamma<1$, and for every integer $k\ge64/\epsilon$ if $\gamma=1$. Fix an integer $k$ that satisfies this condition and $k\ge512S_\tau/\epsilon$. Let $a_\epsilon$ and $\eta_\epsilon$ be the constants \eqref{eq:ell-threshold} for this $k$, and put
\[
 a_*=\min\Bigl\{a_\epsilon,\frac\epsilon{512k}\Bigr\},\qquad
 \eta_*=\min\Bigl\{\eta_\epsilon,\frac\epsilon{512}\Bigr\}.
\]

For (a), the proof of Theorem~\ref{thm:sharp} applies to this $k$ and gives a finite family on $K_{k,\ell}$ with the bound $\ajoint+\epsilon/2$. Decreasing the exponent, the query region, and the radius of the oracle only restricts the algorithm, so the bound also holds with $a_*$ and $\eta_*$.

For (b), let $f$, $\bar q$, $m$, $g$, and $\delta$ be as in Lemma~\ref{lem:origin-base} for this $k$. Points of $K$ have total mass between $1$ and $s_\ell=1+1/\ell$. We therefore first maximize $f$ over the set of $(u,v)$ with $u\in[0,1]$, $v\ge0$, and $u+v\le s_\ell$.

By monotonicity, $f(u,v)\le f(u,s_\ell-u)$, so it suffices to consider points with $u+v=s_\ell$. Along this line, the derivative of $u\mapsto f(u,s_\ell-u)$ is $f_u-f_v$. Every shifted point in \eqref{eq:origin-smooth-partials} has total mass at most $s_\ell+2\delta$, which is less than two for large $\ell$. The last part of \eqref{eq:origin-global-ranges} then gives $H_u\ge H_v$ at almost every shifted point, and integration gives $f_u\ge f_v$. The function $u\mapsto f(u,s_\ell-u)$ is thus nondecreasing, and it is largest at $u=1$. Hence the maximum is
\begin{equation}\label{eq:same-sets-maximum}
 m_\ell=f(1,1/\ell)\ge f(1,0)=m\ge\frac12.
\end{equation}

Define $R$, $u_R$, $v_R$, and $s$ as in \eqref{eq:aggregation}, and put
\[
 F_R(x)=\frac{f(u_R(x),v_R(x))}{m_\ell},\qquad \bar F(x)=\frac{\bar q(s(x))}{m_\ell}.
\]
By \eqref{eq:same-sets-maximum}, $F_R\le1$ on $K$. Equality holds at the incidence vector of $R$ and one further coordinate, which belongs to $K$ and has aggregates $(1,1/\ell)$. Lemma~\ref{lem:aggregation}(a), applied with $\Phi=f$ and $V=m_\ell$, gives $F_R\in\Fjoint$. Both partial derivatives of $f$ are at most one, so Lemma~\ref{lem:aggregation}(c) and $m_\ell\ge1/2$ give $\norm{\nabla F_R}\le2\sqrt{k/\ell}$. Hence $F_R\in\Fjoint(1)$ for every $\ell\ge4k$.

We bound $\bar F$ on $K$. By \eqref{eq:origin-exact-agreement} and the Lipschitz property of $q$, the function $\bar q$ is $1$-Lipschitz. It is also nonnegative and nondecreasing. For $x\in K$ and $\ell\ge8/\epsilon$, \eqref{eq:same-sets-maximum} and Lemma~\ref{lem:origin-base}(c) give
\[
 0\le\bar F(x)\le\frac{\bar q(s_\ell)}{m_\ell}\le\frac{\bar q(1)+1/\ell}m\le\rho_{\gamma,c}+\frac\epsilon4+\frac2\ell\le\rho_{\gamma,c}+\frac\epsilon2.
\]

It remains to apply Lemma~\ref{lem:reference} with $\mathcal P=[0,1]^d$, $\eta=\eta_*$, $\bar\alpha=\rho_{\gamma,c}+\epsilon/2$, and $\mu=e^{-g\ell/4}$.

We verify \eqref{eq:reference-agreement}. Fix $x\in[0,1]^d$. By Lemma~\ref{lem:origin-instance}(c), with probability at least $1-e^{-g\ell/4}$ the functions $f(u_R,v_R)$ and $\bar q(s)$ agree on the ball of radius $\epsilon/512$ around $x$. This ball contains $\mathcal N_{\eta_*}(x)$, because $\eta_*\le\epsilon/512$. Dividing both functions by $m_\ell$ shows that $F_R$ and $\bar F$ agree on $\mathcal N_{\eta_*}(x)$ with the same probability.

We bound the exceptional term. Since $\epsilon=64g$ and $d=k\ell$, we have $a_*d\le\epsilon\ell/512=g\ell/8$. For $Q+1\le\exp(a_*d)$ and $\ell$ large,
\[
 (Q+1)e^{-g\ell/4}\le e^{g\ell/8-g\ell/4}=e^{-g\ell/8}\le\frac\epsilon4.
\]
Lemma~\ref{lem:reference}(a) therefore gives some $R$ with $\E F_R(X)\le\rho_{\gamma,c}+\epsilon/2+\epsilon/4\le\rho_{\gamma,c}+\epsilon$.
\end{proof}

\section{Set Functions under Matroid and Cardinality Constraints}\label{sec:discrete}
Both continuous settings have counterparts for monotone set functions. When every query must be a base of a matroid, the empty set is excluded, as the origin may be excluded from a general convex set. When every query must be an independent set, the empty set is allowed, as the origin is allowed in Sections~\ref{sec:origin} and~\ref{sec:origin-converse}. The optimal coefficients are again $\ajoint$ and $\rho_{\gamma,c}$. Section~\ref{sec:discrete-matroid} attains $\ajoint$ with base queries by a deterministic local search, and Section~\ref{sec:discrete-base-converse} proves the matching outer bound. Section~\ref{sec:origin-discrete} attains $\rho_{\gamma,c}$ with independent-set queries by a randomized local search and proves that it cannot be improved, even with queries at arbitrary sets.

Let $N=[n]$ and let $f:2^N\to\R_{\ge0}$ be monotone. For $i\notin A$, write $f(i\mid A)=f(A\cup\{i\})-f(A)$. For $\gamma\in(0,1]$, the function $f$ is \emph{$\gamma$-weakly DR} \citep{harshaw2019submodular} if
\begin{equation}\label{eq:set-weak}
 f(i\mid A)\ge\gamma f(i\mid B)
 \quad\text{whenever }A\subseteq B\subseteq N\setminus\{i\}.
\end{equation}
For $\gamma=1$ this is submodularity. We use the division-free form of total curvature: $f$ has curvature at most $c\in[0,1]$ if
\begin{equation}\label{eq:set-curvature}
 f(i\mid A)\ge(1-c)f(i\mid B)
 \quad\text{for every }i\in N\text{ and }A,B\subseteq N\setminus\{i\}.
\end{equation}
For a monotone submodular function, \eqref{eq:set-curvature} is the usual total-curvature condition \citep{conforti1984submodular}, because the largest and smallest marginals of $i$ occur at $\varnothing$ and $N\setminus\{i\}$, respectively. It also covers elements with zero marginal value. For $\gamma<1$, the condition compares marginals at any two sets, as \eqref{eq:curv-def} compares derivatives at any two points. With $r=1-c$ and $\tau=\max\{\gamma,r\}$ as before, \eqref{eq:set-weak}, \eqref{eq:set-curvature}, and $f(i\mid B)\ge0$ give
\begin{equation}\label{eq:set-tau}
 f(i\mid A)\ge\tau f(i\mid B)
 \quad\text{whenever }A\subseteq B\subseteq N\setminus\{i\}.
\end{equation}

The feasible families come from matroids and cardinality bounds. A \emph{matroid} $\mathcal M=(N,\mathcal I)$ consists of the ground set $N$ and a nonempty family $\mathcal I$ of subsets of $N$, called \emph{independent sets}, with two properties. Every subset of an independent set is independent. If $A,B\in\mathcal I$ and $\abs A<\abs B$, then $A\cup\{j\}\in\mathcal I$ for some $j\in B\setminus A$. The maximal independent sets are the \emph{bases}, and they all have the same size, the \emph{rank} of $\mathcal M$. We write $\mathcal B$ for the family of bases. For example, the independent sets of the \emph{uniform matroid} of rank $U$ are the sets of size at most $U$, and its bases are the sets of size exactly $U$. Let $\mathcal M$ have rank $U\ge1$ and be given by an \emph{independence oracle}, which reports whether a given set is independent. An element that belongs to no independent set is a \emph{loop}. Loops can be deleted, so we assume that $\mathcal M$ has none and hence that every singleton is independent.

For integers $1\le L\le U\le n$, define
\begin{equation}\label{eq:cardinality-family}
 \mathcal C_{L,U}=\{S\subseteq N:L\le |S|\le U\},\qquad
 P_{L,U}=\{x\in[0,1]^n:L\le\one^\top x\le U\}.
\end{equation}
The polytope $P_{L,U}$ is the convex hull of the incidence vectors of $\mathcal C_{L,U}$ and excludes the origin. Thus the bases of the uniform matroid of rank $U$ form $\mathcal C_{U,U}$. For a feasible family $\mathcal C$, which is $\mathcal B$, $\mathcal I$, or some $\mathcal C_{L,U}$, the algorithm may query $f(S)$ only for $S\in\mathcal C$, and the output must belong to $\mathcal C$. We write $\OPT(f,\mathcal C)=\max_{A\in\mathcal C}f(A)$. The ground set, the independence oracle, and the cardinality bounds are public. Query counts refer to evaluations of $f$, and computation between queries is unrestricted.

The parameters $\gamma$ and $c$ are fixed, as in Section~\ref{sec:setup}. A coefficient $\alpha$ is \emph{achievable} with polynomially many queries if, for every $\xi\in(0,1)$, an algorithm whose number of permitted queries is polynomial in $n$ and $1/\xi$ returns a feasible set $S$ with $\E f(S)\ge(\alpha-\xi)\OPT(f,\mathcal C)$. It is the \emph{optimal coefficient} if, in addition, no larger coefficient is achievable in the worst case over the families $\mathcal C$ under consideration. For a fixed lower cardinality bound $L$, the polynomial may depend on $L$.

The algorithm of Corollary~\ref{thm:discrete-achievable} queries sets of size $U$ and works for every $1\le L\le U$, while the matching outer bound of Theorem~\ref{thm:discrete-converse} treats $L=U$ and $L=U-1$, with $U$ growing with $n$. A positive lower cardinality bound does not by itself force the coefficient $\ajoint$. For every fixed $L$, Corollary~\ref{cor:fixed-lower} attains $\rho_{\gamma,c}-\epsilon$ over $\mathcal C_{L,U}$ with polynomially many feasible queries.

\subsection{Base queries: achievability}\label{sec:discrete-matroid}
This subsection shows that $\ajoint$ is achievable over every matroid when each query must be a base. The algorithm is swap local search, which moves from a base to a base that differs from it in one element. The exchange argument for swap local search is classical \citep{bruggmann2019submodular}, and the curvature term follows the comparison of marginals in \citet{conforti1984submodular}. In the version below, the initial base is found with base queries only, and the exchange step uses the basis-exchange bijection of \citet{brualdi1969comments}. Weak diminishing returns is used twice, first to bound the marginals of the incoming elements and then to bound the sum of the marginals of the outgoing elements. Together these two steps give the coefficient $\ajoint$ of the continuous setting.

\begin{theorem}\label{thm:matroid-bases}
Let $f$ satisfy \eqref{eq:set-weak} and \eqref{eq:set-curvature}, and let $\zeta\in(0,1]$. A deterministic algorithm that queries only bases of $\mathcal M$ uses $O\bigl(n+nU^2\zeta^{-1}\log(1+U/\tau)\bigr)$ value queries and returns $S\in\mathcal B$ with
\begin{equation}\label{eq:matroid-bases}
 f(S)\ge\frac{\tau^2\OPT(f,\mathcal B)+(1-r\tau)f(\varnothing)}{1+\tau^2-r\tau+\zeta\tau}\ge(\ajoint-\zeta)\OPT(f,\mathcal B).
\end{equation}
The algorithm does not need $\gamma$, $c$, or $f(\varnothing)$.
\end{theorem}
\begin{proof}
For each $i\in N$, use the independence oracle to compute a base $B_i$ containing $i$. It exists because $\{i\}$ is independent and every independent set extends to a base. Query the at most $n$ bases $B_i$ and let $S_0$ be one of largest value. Each $i$ belongs to $B_i$, so monotonicity gives
\begin{equation}\label{eq:discrete-init-singleton}
 f(S_0)\ge\max_{i\in N}f(\{i\}).
\end{equation}

Let $O$ be an optimal base, which has $U$ elements. Enumerate $O=\{o_1,\ldots,o_U\}$. By \eqref{eq:set-tau} with $A=\varnothing$, each successive marginal satisfies $f(o_t\mid\{o_1,\ldots,o_{t-1}\})\le\tau^{-1}\bigl(f(\{o_t\})-f(\varnothing)\bigr)$. Summing over $t$,
\begin{align}
 f(O)&\le f(\varnothing)+\frac1\tau\sum_{i\in O}\bigl(f(\{i\})-f(\varnothing)\bigr)\notag\\
 &\le\frac U\tau\max_{i\in N}f(\{i\})\le\frac U\tau f(S_0),\label{eq:discrete-initial-bound}
\end{align}
where the second inequality uses $f(\varnothing)\ge0$ and $U/\tau\ge1$, and the third uses \eqref{eq:discrete-init-singleton}. If $f(S_0)=0$, \eqref{eq:discrete-initial-bound} proves that the optimum is zero, and the algorithm returns $S_0$.

Otherwise, start at $S_0$. At the current base $S$, consider the pairs $i\in S$, $j\notin S$ for which $S\setminus\{i\}\cup\{j\}$ is a base, query these bases, and accept any pair for which
\begin{equation}\label{eq:discrete-swap-rule}
 f(S\setminus\{i\}\cup\{j\})>
       \left(1+\frac\zeta U\right)f(S).
\end{equation}
Stop when no such pair exists.

We bound the number of accepted swaps. Suppose $m\ge1$ swaps are accepted. Each multiplies the value by more than $1+\zeta/U$, so the final value exceeds $(1+\zeta/U)^m f(S_0)$. It cannot exceed $f(O)$, which is at most $(U/\tau)f(S_0)$ by \eqref{eq:discrete-initial-bound}. Since $f(S_0)>0$, taking logarithms gives
\[
 m\le\frac{\log(U/\tau)}{\log(1+\zeta/U)}
 \le\frac{2U\log(U/\tau)}{\zeta},
\]
where $\log(1+t)\ge t/2$ for $0\le t\le1$ gives the last inequality.

We count the queries. Each pass over the available pairs queries at most $U(n-U)$ bases, including the final pass that certifies termination, and the initialization queries at most $n$ bases. This proves the stated query bound.

Let $S$ be the terminal base, and put $I=S\setminus O$ and $J=O\setminus S$. The basis-exchange bijection of \citet[Theorem~1 and Corollary~2]{brualdi1969comments} can be chosen to fix $S\cap O$. Its restriction gives a bijection $\pi:J\to I$ such that $S\setminus\{\pi(j)\}\cup\{j\}$ is a base for every $j\in J$.

For $i\in I$, let $d_i=f(S)-f(S\setminus\{i\})=f(i\mid S\setminus\{i\})$, which is nonnegative by monotonicity. For each $j\in J$, the stopping rule applies to the base $S\setminus\{\pi(j)\}\cup\{j\}$, so
\begin{equation}\label{eq:discrete-swap-marginal}
 f(j\mid S\setminus\{\pi(j)\})
 =f(S\setminus\{\pi(j)\}\cup\{j\})-f(S)+d_{\pi(j)}
 \le d_{\pi(j)}+\frac\zeta U f(S).
\end{equation}

We bound $f(S\cup O)$ from above by adding the elements of $J$ to $S$. Enumerate $J=\{j_1,\ldots,j_q\}$ and put $P_t=S\cup\{j_1,\ldots,j_{t-1}\}$. Then $S\setminus\{\pi(j_t)\}\subseteq P_t$ and $j_t\notin P_t$, so \eqref{eq:set-tau} and \eqref{eq:discrete-swap-marginal} give
\[
 f(j_t\mid P_t)\le\frac1\tau f(j_t\mid S\setminus\{\pi(j_t)\})\le\frac1\tau d_{\pi(j_t)}+\frac{\zeta}{U\tau}f(S).
\]
We sum over $t$. Since $\pi$ is a bijection from $J$ to $I$, $\sum_td_{\pi(j_t)}=\sum_{i\in I}d_i$, and hence
\begin{equation}\label{eq:discrete-union-upper}
 f(S\cup O)-f(S)
 =\sum_{t=1}^qf(j_t\mid P_t)
 \le\frac1\tau\sum_{i\in I}d_i+\frac{|J|\zeta}{U\tau}f(S).
\end{equation}

We bound $f(S\cup O)$ from below by adding the elements of $I$ to $O$. Let $A$ be the current set just before $i$ is added. It does not contain $i$, so \eqref{eq:set-curvature} with $B=S\setminus\{i\}$ gives $f(i\mid A)\ge rf(i\mid S\setminus\{i\})=rd_i$. Summing over $i\in I$ yields
\begin{equation}\label{eq:discrete-union-lower}
 f(S\cup O)-f(O)\ge r\sum_{i\in I}d_i.
\end{equation}
Subtracting \eqref{eq:discrete-union-lower} from \eqref{eq:discrete-union-upper} and using $|J|\le U$ gives
\begin{equation}\label{eq:discrete-exchange-bound}
 f(O)\le\Bigl(1+\frac\zeta\tau\Bigr)f(S)+\Bigl(\frac1\tau-r\Bigr)\sum_{i\in I}d_i.
\end{equation}

It remains to bound $\sum_{i\in I}d_i$. Build $S$ by adding the elements of $I$ to $S\cap O$, and let $A$ be the current set just before $i$ is added. Then $A\subseteq S\setminus\{i\}$, so \eqref{eq:set-tau} gives $f(i\mid A)\ge\tau f(i\mid S\setminus\{i\})=\tau d_i$. Summing over $i\in I$,
\begin{equation}\label{eq:discrete-build}
 \tau\sum_{i\in I}d_i\le f(S)-f(S\cap O).
\end{equation}
The coefficient $\tau^{-1}-r$ in \eqref{eq:discrete-exchange-bound} is nonnegative because $r\tau\le1$. Substituting \eqref{eq:discrete-build} into \eqref{eq:discrete-exchange-bound} and multiplying by $\tau^2$,
\[
 \tau^2f(O)\le(\tau^2+\zeta\tau)f(S)+(1-r\tau)\bigl(f(S)-f(S\cap O)\bigr).
\]
Moving $f(S\cap O)$ to the left side gives
\[
 \tau^2f(O)+(1-r\tau)f(S\cap O)\le(1+\tau^2-r\tau+\zeta\tau)f(S).
\]
Monotonicity gives $f(S\cap O)\ge f(\varnothing)$. Dividing by the positive coefficient of $f(S)$ proves the first inequality in \eqref{eq:matroid-bases}.

For the second inequality, drop the nonnegative term $(1-r\tau)f(\varnothing)$ and put $D=1+\tau^2-r\tau$, so that $\ajoint=\tau^2/D$. Since $D\ge1$ and $\tau\le1$,
\[
 \ajoint-\frac{\tau^2}{D+\zeta\tau}=\frac{\tau^3\zeta}{D(D+\zeta\tau)}\le\zeta.
\]

All queried sets are bases. The values at $S\cup O$, $P_t$, $S\setminus\{i\}$, $S\cap O$, and $\varnothing$ occur in the proof and require no additional queries.
\end{proof}

At $\gamma=1$, \eqref{eq:matroid-bases} reads $f(S)\ge(\OPT(f,\mathcal B)+cf(\varnothing))/(1+c+\zeta)$. The next corollary applies the theorem to cardinality constraints. By monotonicity, some optimum over $\mathcal C_{L,U}$ has exactly $U$ elements, so it suffices to query sets of size $U$.

\begin{corollary}\label{thm:discrete-achievable}
Let $f$ satisfy \eqref{eq:set-weak} and \eqref{eq:set-curvature}, let $1\le L\le U\le n$, and let $\zeta\in(0,1]$. A deterministic algorithm that queries only sets of cardinality $U$ uses $O\bigl(n+nU^2\zeta^{-1}\log(1+U/\tau)\bigr)$ value queries and returns $S\in\mathcal C_{L,U}$ with
\begin{equation}\label{eq:discrete-upper}
 f(S)\ge\frac{\tau^2\OPT(f,\mathcal C_{L,U})+(1-r\tau)f(\varnothing)}{1+\tau^2-r\tau+\zeta\tau}.
\end{equation}
\end{corollary}
\begin{proof}
Apply Theorem~\ref{thm:matroid-bases} to the uniform matroid of rank $U$ on $N$. Its bases are the sets of size $U$, which belong to $\mathcal C_{L,U}$ because $L\le U$. Hence every query and the output are feasible for $\mathcal C_{L,U}$. Every $A\in\mathcal C_{L,U}$ has $\abs A\le U\le n$, so $A$ is contained in a set of size $U$, whose value is at least $f(A)$ by monotonicity. Therefore the optimum over $\mathcal C_{L,U}$ equals the optimum over bases, and \eqref{eq:matroid-bases} becomes \eqref{eq:discrete-upper}.
\end{proof}

\subsection{Base queries: matching outer bound}\label{sec:discrete-base-converse}
We now show that no algorithm with polynomially many base queries improves the coefficient $\ajoint$ of Theorem~\ref{thm:matroid-bases}. The outer bound comes from the continuous one. The hard functions of Section~\ref{sec:converse} attain their maximum at an incidence vector, so their restrictions to incidence vectors keep the optimum. A set-value query then reveals no more than a local query at the corresponding incidence vector. As in the symmetry-gap method of \citet{vondrak2013symmetry}, the restriction to $\{0,1\}^n$ turns the continuous diminishing-returns and curvature conditions into their set versions.

\begin{theorem}\label{thm:discrete-converse}
Fix $\gamma\in(0,1]$, $c\in(0,1]$, and $\epsilon\in(0,1/4)$. There are an integer $k$ and a constant $a_\epsilon>0$, depending only on $(\gamma,c,\epsilon)$, with the following property. Let $\ell$ be sufficiently large, let $n=k\ell$ and $U=\ell+1$, and let both queries and outputs be restricted to one of the families
\[
 \mathcal C_{U,U}\qquad\text{and}\qquad\mathcal C_{U-1,U}.
\]
There is a finite family of monotone $\gamma$-weakly DR functions $f_R:2^{[n]}\to\R_{\ge0}$ with $f_R(\varnothing)=0$, curvature at most $c$, and optimum equal to one over either family. For every randomized algorithm with at most $Q$ feasible set-value queries, where $Q+1\le\exp(a_\epsilon n)$, there is an index $R$ such that the set $S$ returned for the objective $f_R$ satisfies
\begin{equation}\label{eq:discrete-lower}
 \E[f_R(S)]\le\ajoint+\frac\epsilon2.
\end{equation}
For $\gamma=1$ the functions are submodular, and $a_\epsilon=\Omega(c^2\epsilon^2)$ with an absolute constant. Together with Corollary~\ref{thm:discrete-achievable}, $\ajoint$ is the optimal coefficient, up to arbitrarily small additive losses, for each of these two families of constraints. At $\gamma=1$ the coefficient is $1/(1+c)$, and at $\gamma=c=1$ it is $1/2$.
\end{theorem}
\begin{proof}
Use the family $F_R$ from Theorem~\ref{thm:sharp} with the given $(\gamma,c,\epsilon)$, and define
\begin{equation}\label{eq:discrete-restriction}
 f_R(A)=F_R(\one_A)\qquad(A\subseteq[n]),
\end{equation}
where $\one_A$ is the incidence vector of $A$. Nonnegativity, monotonicity, and $f_R(\varnothing)=0$ follow from the same properties of $F_R$.

To check weak diminishing returns, let $A\subseteq B\subseteq[n]\setminus\{i\}$. The fundamental theorem of calculus gives
\begin{equation}\label{eq:discrete-marginal-integral}
 f_R(i\mid A)=\int_0^1\partial_iF_R(\one_A+t e_i)\,dt,
 \qquad
 f_R(i\mid B)=\int_0^1\partial_iF_R(\one_B+t e_i)\,dt.
\end{equation}
The two points in the integrands are ordered coordinatewise. Condition \eqref{eq:weak-def} for $F_R$ therefore bounds the first integrand below by $\gamma$ times the second at each $t$. Integrating proves \eqref{eq:set-weak}, which is submodularity when $\gamma=1$.

For arbitrary $A,B\subseteq[n]\setminus\{i\}$, condition~\eqref{eq:curv-def} instead bounds the first integrand below by $(1-c)$ times the second. Integrating proves \eqref{eq:set-curvature}.

Every incidence vector of a set in either displayed family belongs to $K_{k,\ell}$ of \eqref{eq:hard-K}, because its coordinate sum is either $\ell$ or $\ell+1$. By Lemma~\ref{lem:hard-instance}, the incidence vector $x^R=\one_{R\cup\{i_0\}}$ has coordinate sum $\ell+1$ and value one, while $F_R\le1$ on $K_{k,\ell}$. Thus the discrete optimum is one in both models.

Given an algorithm for either discrete model, we construct an algorithm for the continuous problem. It answers each set-value query at $A$ by a feasible local query to $F_R$ at $\one_A$ and passes only the value to the discrete algorithm. When the discrete algorithm returns $S$, it returns $\one_S$. The two algorithms make the same number of queries, and by \eqref{eq:discrete-restriction} their outputs have the same value. All queries and the output lie in $K_{k,\ell}$, so Theorem~\ref{thm:sharp} applies and gives \eqref{eq:discrete-lower}.

For $\gamma=1$, the order of $a_\epsilon$ is the one proved for that theorem. Finally, Corollary~\ref{thm:discrete-achievable} attains $\ajoint-\zeta$ for every $\zeta>0$ with polynomially many feasible queries, so $\ajoint$ is the optimal coefficient.
\end{proof}

The family $\mathcal C_{U,U}$ consists of the bases of the uniform matroid of rank $U$. For $c>0$, Theorems~\ref{thm:matroid-bases} and~\ref{thm:discrete-converse} together therefore show that $\ajoint$ is the optimal coefficient, in the worst case over matroids of growing rank, when only bases may be queried.

At $c=0$, condition \eqref{eq:set-curvature} gives $f(i\mid A)=f(i\mid\varnothing)$ for all $A$, so $f(S)=f(\varnothing)+\sum_{i\in S}w_i$ with $w_i=f(\{i\})-f(\varnothing)$. The next proposition shows that an exact optimum then needs at most $n$ base queries.

\begin{proposition}\label{prop:modular-bases}
Let $f$ be monotone with curvature at most $0$. A deterministic algorithm that queries at most $n$ bases of $\mathcal M$ returns an optimal base.
\end{proposition}
The proof is in Appendix~\ref{app:modular-bases}.

\subsection{Independent-set queries}\label{sec:origin-discrete}
We now consider the independent-set model, in which every set-value query and the output must lie in $\mathcal I$. All subsets of a base are then available, including $\varnothing$ and the singletons, and the optimal coefficient rises to $\rho_{\gamma,c}$. Theorem~\ref{thm:matroid-independent} attains it with polynomially many queries, and Theorem~\ref{cor:independent-converse} proves that it is optimal. The corollaries at the end of the subsection treat cardinality constraints and compare the two query models on the same ground set.

For $i\in N$ and $A\subseteq N$, write
\begin{equation}\label{eq:singleton-gains}
 f_0(A)=f(A)-f(\varnothing),\qquad a_i=f_0(\{i\}),\qquad a(A)=\sum_{i\in A}a_i.
\end{equation}
The values $a_i$ play the role of the partial derivatives at the origin.

We use a local search whose potential function averages $f_0$ over random subsets of the current base. This approach follows \citet{filmus2014monotone} and \citet[Section~5]{sviridenko2017optimal}, who added a modular term to handle curvature. The potential below is the set version of \eqref{eq:origin-potential}. Its weights depend on both $\gamma$ and $c$, and all of its evaluations use independent sets.

The next lemma collects the inequalities between two bases that the analysis needs. Its part (b) considers a subset $A$ of the current base $S$ and compares the gains of the elements of another base $O$ with $f_0(O)$, $f_0(A)$, and $a(A)$.

\begin{lemma}\label{lem:set-exchange}
Let $f$ be monotone and satisfy \eqref{eq:set-weak} and \eqref{eq:set-curvature}. Let $S$ and $O$ be bases of $\mathcal M$.
\begin{enumerate}[label=(\alph*)]
\item Every $A\subseteq N$ satisfies $\tau f_0(A)\le a(A)$.
\item Let $\pi:O\to S$ be a bijection with $\pi(j)=j$ for every $j\in S\cap O$. For $A\subseteq S$, put
\begin{equation}\label{eq:exchange-sum}
 D(A)=\sum_{j\in O}f\bigl(j\mid A\setminus\{\pi(j)\}\bigr).
\end{equation}
Then
\begin{align}
 D(A)&\ge\tau\bigl(f_0(O)-f_0(A)\bigr)+r\tau a(A),\label{eq:exchange-early}\\
 D(A)&\ge rf_0(O).\label{eq:exchange-late}
\end{align}
\item There is a bijection $\pi$ as in (b) such that $S\setminus\{\pi(j)\}\cup\{j\}$ is a base for every $j\in O$.
\end{enumerate}
\end{lemma}
\begin{proof}
For (a), enumerate $A=\{i_1,\ldots,i_q\}$ and put $A_t=\{i_1,\ldots,i_{t-1}\}$. By \eqref{eq:set-tau} for the pair $\varnothing\subseteq A_t$, $\tau f(i_t\mid A_t)\le f(i_t\mid\varnothing)=a_{i_t}$. Summing over $t$ gives $\tau f_0(A)\le a(A)$.

For (b), we first check that every marginal in \eqref{eq:exchange-sum} is defined, that is, $j\notin A\setminus\{\pi(j)\}$ for $j\in O$. If $j\notin S$, this holds because $A\subseteq S$. If $j\in S$, then $\pi(j)=j$ has been removed.

We prove \eqref{eq:exchange-early} by computing $f_0(O\cup A)$ in two orders. First add the elements $j_1,\ldots,j_q$ of $O\setminus A$ to $A$, and let $P_t=A\cup\{j_1,\ldots,j_{t-1}\}$. Since $A\setminus\{\pi(j_t)\}\subseteq P_t$ and $j_t\notin P_t$, \eqref{eq:set-tau} gives $f(j_t\mid P_t)\le\tau^{-1}f(j_t\mid A\setminus\{\pi(j_t)\})$. Summing over $t$,
\begin{equation}\label{eq:exchange-union-upper}
 f_0(O\cup A)-f_0(A)\le\frac1\tau\sum_{j\in O\setminus A}f\bigl(j\mid A\setminus\{\pi(j)\}\bigr).
\end{equation}

Next add the elements of $A\setminus O$ to $O$. By \eqref{eq:set-curvature} with $B=\varnothing$, the marginal of each such $i$ is at least $ra_i$, whatever set it is added to. Hence
\begin{equation}\label{eq:exchange-union-lower}
 f_0(O\cup A)-f_0(O)\ge ra(A\setminus O).
\end{equation}
Combining \eqref{eq:exchange-union-upper} and \eqref{eq:exchange-union-lower} and multiplying by $\tau$,
\begin{equation}\label{eq:exchange-outside}
 \sum_{j\in O\setminus A}f\bigl(j\mid A\setminus\{\pi(j)\}\bigr)\ge\tau\bigl(f_0(O)-f_0(A)\bigr)+r\tau a(A\setminus O).
\end{equation}

The terms of $D(A)$ with $j\in O\cap A$ remain. For these, \eqref{eq:set-curvature} with $B=\varnothing$ gives $f(j\mid A\setminus\{\pi(j)\})\ge ra_j\ge r\tau a_j$, because $a_j\ge0$ and $\tau\le1$. Their sum is at least $r\tau a(A\cap O)$. Adding this to \eqref{eq:exchange-outside} and using $a(A\setminus O)+a(A\cap O)=a(A)$ proves \eqref{eq:exchange-early}.

For \eqref{eq:exchange-late}, enumerate $O=\{o_1,\ldots,o_U\}$. By \eqref{eq:set-curvature}, applied to two sets that need not be nested,
\[
 f\bigl(o_t\mid A\setminus\{\pi(o_t)\}\bigr)\ge rf\bigl(o_t\mid\{o_1,\ldots,o_{t-1}\}\bigr).
\]
Summing over $t$ gives $D(A)\ge rf_0(O)$.

For (c), the bijection of \citet[Theorem~1 and Corollary~2]{brualdi1969comments} can be chosen to fix $S\cap O$. Its restriction to $O\setminus S$ maps onto $S\setminus O$ and satisfies the exchange condition. For $j\in S\cap O$, $\pi(j)=j$, and the exchanged set is $S$ itself.
\end{proof}

Let $s\in[0,1]$, and let $w_s$, $\lambda_s$, and $\beta_s$ be as in \eqref{eq:origin-weight} and \eqref{eq:origin-mass}. For $A\subseteq N$ and $z\in[0,1]$, let $A_z$ be the random subset of $A$ that contains each element independently with probability $z$. For a base $S$, define
\begin{equation}\label{eq:set-potential}
 \mathcal L_s(S)=\int_0^1\frac{w_s(z)}z\,\E f_0(S_z)\,dz+\lambda_sa(S).
\end{equation}
The function $z\mapsto\E f_0(S_z)$ is a polynomial that vanishes at $z=0$, so the integrand is bounded. The next lemma shows that a base for which no exchange increases $\mathcal L_s$ has value at least $\rho_sf_0(O)$, with $\rho_s$ from \eqref{eq:origin-coefficient}. It also expresses the effect of an exchange as an expectation that can be estimated with independent-set queries.

\begin{lemma}\label{lem:set-potential}
Let $f$ be monotone and satisfy \eqref{eq:set-weak} and \eqref{eq:set-curvature}, let $S$ and $O$ be bases, and let $s\in[0,1]$.
\begin{enumerate}[label=(\alph*)]
\item Let $i\in S$ and $j\notin S$ be such that $S'=S\setminus\{i\}\cup\{j\}$ is a base, and put $T=S\setminus\{i\}$. Let $Z$ have the law of Theorem~\ref{thm:origin-linearization}, and given $Z$, let $B$ contain each element of $T$ independently with probability $Z$. Then
\begin{equation}\label{eq:set-potential-gain}
 \mathcal L_s(S')-\mathcal L_s(S)=\beta_s\,\E\bigl[f(B\cup\{j\})-f(B\cup\{i\})\bigr].
\end{equation}
\item If $\pi$ is the bijection of Lemma~\ref{lem:set-exchange}(c), then
\begin{equation}\label{eq:set-potential-sum}
 \sum_{j\in O\setminus S}\Bigl[\mathcal L_s\bigl(S\setminus\{\pi(j)\}\cup\{j\}\bigr)-\mathcal L_s(S)\Bigr]\ge\rho_sf_0(O)-f_0(S).
\end{equation}
\item Let $W=\max_{i\in N}a_i$. Then $0\le\mathcal L_s(S)\le UW/\tau$.
\end{enumerate}
\end{lemma}
\begin{proof}
We first compute the effect of adding one element. Let $T\subseteq N$ and $j\notin T$. The random set $(T\cup\{j\})_z$ contains $j$ with probability $z$, independently of its other elements, which form a copy of $T_z$. Therefore
\begin{equation}\label{eq:thinning-step}
 \E f_0\bigl((T\cup\{j\})_z\bigr)=\E f_0(T_z)+z\,\E f(j\mid T_z).
\end{equation}

For (a), apply \eqref{eq:thinning-step} to $S'=T\cup\{j\}$ and to $S=T\cup\{i\}$ and subtract. The terms $\E f_0(T_z)$ cancel, and the factor $z$ cancels the denominator in \eqref{eq:set-potential}:
\begin{equation}\label{eq:set-potential-difference}
 \mathcal L_s(S')-\mathcal L_s(S)
 =\int_0^1w_s(z)\,\E\bigl[f(j\mid T_z)-f(i\mid T_z)\bigr]dz+\lambda_s(a_j-a_i).
\end{equation}
At $z=0$ the set $T_z$ is empty, and $f(j\mid\varnothing)-f(i\mid\varnothing)=a_j-a_i$. The right side of \eqref{eq:set-potential-difference} is thus the integral of $\E[f(j\mid T_z)-f(i\mid T_z)]$ with respect to the measure $w_s(z)\,dz+\lambda_s\delta_0$. By Theorem~\ref{thm:origin-linearization}, this measure is $\beta_s$ times the law of $Z$. Since $f(j\mid B)-f(i\mid B)=f(B\cup\{j\})-f(B\cup\{i\})$, this proves \eqref{eq:set-potential-gain}.

For (b), apply \eqref{eq:set-potential-difference} with $i=\pi(j)$ to each term of \eqref{eq:set-potential-sum}, which has $j\in O\setminus S$. For $j\in O\cap S$ we have $\pi(j)=j$, and both differences on the right side of \eqref{eq:set-potential-difference} vanish when $i=j$. The right side may therefore be summed over all $j\in O$. Since $\pi$ maps $O$ bijectively onto $S$, the sum equals
\begin{equation}\label{eq:set-potential-split}
 \int_0^1w_s(z)\,D_{\mathrm{in}}(z)\,dz-\int_0^1w_s(z)\,D_{\mathrm{out}}(z)\,dz+\lambda_s\bigl(a(O)-a(S)\bigr),
\end{equation}
where
\[
 D_{\mathrm{in}}(z)=\sum_{j\in O}\E f\bigl(j\mid(S\setminus\{\pi(j)\})_z\bigr),\qquad
 D_{\mathrm{out}}(z)=\sum_{i\in S}\E f\bigl(i\mid(S\setminus\{i\})_z\bigr).
\]
These are the expected marginals of the incoming and the outgoing elements. We bound the first integral from below and compute the second.

For the first integral, $S_z\setminus\{\pi(j)\}$ has the same distribution as $(S\setminus\{\pi(j)\})_z$. Hence $D_{\mathrm{in}}(z)=\E D(S_z)$ with $D$ from \eqref{eq:exchange-sum}. Write $h(z)=\E f_0(S_z)$ and observe that $\E a(S_z)=za(S)$. Taking expectations in \eqref{eq:exchange-early} and \eqref{eq:exchange-late} with $A=S_z$ gives
\begin{equation}\label{eq:set-two-bounds}
 D_{\mathrm{in}}(z)\ge\tau f_0(O)-\tau h(z)+r\tau za(S),\qquad D_{\mathrm{in}}(z)\ge rf_0(O).
\end{equation}
The proof of Theorem~\ref{thm:origin-linearization} computes
\[
 \int_0^s\tau w_s(z)\,dz=1-e^{-\tau s},\qquad\int_0^sr\tau zw_s(z)\,dz=\lambda_s.
\]
Multiplying the first bound in \eqref{eq:set-two-bounds} by $w_s(z)$ and integrating over $[0,s]$ therefore gives
\[
 \int_0^sw_s\,D_{\mathrm{in}}\,dz\ge(1-e^{-\tau s})f_0(O)-\int_0^s\tau w_s(z)h(z)\,dz+\lambda_sa(S).
\]
On $[s,1]$ we have $w_s=1$, and the second bound gives $\int_s^1w_s\,D_{\mathrm{in}}\,dz\ge r(1-s)f_0(O)$. Adding the two estimates,
\begin{equation}\label{eq:set-first-integral}
 \int_0^1w_s\,D_{\mathrm{in}}\,dz\ge\bigl[1-e^{-\tau s}+r(1-s)\bigr]f_0(O)-\int_0^s\tau w_s(z)h(z)\,dz+\lambda_sa(S).
\end{equation}

For the second integral, we claim that $h'(z)=D_{\mathrm{out}}(z)$. Let $X$ contain the elements of $S$ independently with probabilities $z_i$, $i\in S$, and write $H(z_i:i\in S)=\E f_0(X)$. Fix $i\in S$ and condition on whether $i\in X$. The set $X\setminus\{i\}$ is independent of this event and does not depend on $z_i$, so
\[
 H=\E f_0(X\setminus\{i\})+z_i\,\E f(i\mid X\setminus\{i\}),\qquad
 \frac{\partial H}{\partial z_i}=\E f(i\mid X\setminus\{i\}).
\]
When all $z_i$ equal $z$, $X$ has the law of $S_z$, and $X\setminus\{i\}$ has the law of $(S\setminus\{i\})_z$. The chain rule then gives $h'(z)=\sum_{i\in S}\partial H/\partial z_i=D_{\mathrm{out}}(z)$.

The weight $w_s$ is continuous, with derivative $\tau w_s$ on $(0,s)$ and zero on $(s,1)$. Integrating by parts with $h(0)=0$, $h(1)=f_0(S)$, and $w_s(1)=1$,
\begin{equation}\label{eq:set-second-integral}
 \int_0^1w_s\,D_{\mathrm{out}}\,dz=f_0(S)-\int_0^s\tau w_s(z)h(z)\,dz.
\end{equation}

Insert \eqref{eq:set-first-integral} and \eqref{eq:set-second-integral} into \eqref{eq:set-potential-split}. The integrals of $\tau w_sh$ cancel, and so do the terms $\lambda_sa(S)$. The sum in \eqref{eq:set-potential-sum} is therefore at least
\[
 \bigl[1-e^{-\tau s}+r(1-s)\bigr]f_0(O)+\lambda_sa(O)-f_0(S).
\]
By Lemma~\ref{lem:set-exchange}(a), $a(O)\ge\tau f_0(O)$. The proof of Theorem~\ref{thm:origin-linearization} shows that $1-e^{-\tau s}+r(1-s)+\tau\lambda_s=\rho_s$. This proves \eqref{eq:set-potential-sum}.

For (c), both terms of \eqref{eq:set-potential} are nonnegative because $f$ is monotone. For the upper bound, Lemma~\ref{lem:set-exchange}(a) gives $f_0(S_z)\le a(S_z)/\tau$. Taking expectations, $\E f_0(S_z)\le za(S)/\tau\le zUW/\tau$. Since also $a(S)\le UW\le UW/\tau$,
\[
 \mathcal L_s(S)\le\frac{UW}\tau\Bigl(\int_0^1w_s(z)\,dz+\lambda_s\Bigr)=\frac{UW}\tau\beta_s\le\frac{UW}\tau,
\]
where the last two steps use \eqref{eq:origin-mass}.
\end{proof}

By \eqref{eq:set-potential-gain}, the gain of an exchange is the mean of a random variable that is computed from two value queries. Algorithm~\ref{alg:local} estimates this mean by averaging and accepts an exchange when the estimate is large enough. For accuracy $\epsilon$ and failure probability $\delta$ in $(0,1)$, let $W=\max_{i\in N}a_i$ and let $s=s_*$ from \eqref{eq:origin-time}, so that $\rho_s=\rho_{\gamma,c}$. The threshold $h$, the bound $J$ on the number of passes, and the number $m_0$ of samples per test are
\begin{equation}\label{eq:independent-parameters}
 h=\frac{\epsilon W}{4U},\qquad J=\Bigl\lceil\frac{4U^2}{\tau\epsilon}\Bigr\rceil,\qquad
 N_0=nUJ,\qquad m_0=\Bigl\lceil\frac{32U^2}{\tau^2\epsilon^2}\log\frac{2N_0}\delta\Bigr\rceil.
\end{equation}
To test the exchange of $i\in S$ for $j\notin S$, the algorithm draws $m_0$ independent copies of the pair $(Z,B)$ from Lemma~\ref{lem:set-potential}(a) and averages the values
\begin{equation}\label{eq:independent-sample}
 Y=\beta_s\bigl[f(B\cup\{j\})-f(B\cup\{i\})\bigr].
\end{equation}
Each pass of the algorithm tests the exchanges available at the current base until one is accepted.

\begin{algorithm2e}[t]
\DontPrintSemicolon
\caption{Local search with independent-set queries}\label{alg:local}
\KwIn{matroid $\mathcal M$ of rank $U$ on $N$, value oracle for $f$ on $\mathcal I$, parameters $\gamma$ and $c$, accuracy $\epsilon$, failure probability $\delta$.}
\KwOut{a base $S$.}
Query $f(\varnothing)$ and $f(\{i\})$ for every $i\in N$, and compute $a_i=f(\{i\})-f(\varnothing)$ and $W=\max_ia_i$.\;
Let $S$ be any base.\;
\lIf{$W=0$ or $\tau\le\epsilon$}{return $S$.}
Set $s=s_*$ and compute $h$, $J$, and $m_0$ from \eqref{eq:independent-parameters}.\;
\For{$\mathrm{pass}=1,\ldots,J$}{
 \ForEach{$i\in S$ and $j\notin S$ such that $S\setminus\{i\}\cup\{j\}$ is a base}{
  Repeat $m_0$ times independently: draw $Z$ from the law of Theorem~\ref{thm:origin-linearization}, let $B$ contain each element of $S\setminus\{i\}$ independently with probability $Z$, and compute $Y$ in \eqref{eq:independent-sample}.\;
  Let $\widehat\Delta$ be the average of the $m_0$ values of $Y$.\;
  \lIf{$\widehat\Delta>2h$}{replace $S$ by $S\setminus\{i\}\cup\{j\}$ and begin the next pass.}
 }
 \lIf{no exchange was accepted in this pass}{return $S$.}
}
Return $S$.\;
\end{algorithm2e}

The next theorem shows that a polynomial number of independent-set queries suffices for the coefficient $\rho_{\gamma,c}$ up to $\epsilon$.

\begin{theorem}\label{thm:matroid-independent}
Let $f$ be monotone and satisfy \eqref{eq:set-weak} and \eqref{eq:set-curvature} with known $\gamma\in(0,1]$ and $c\in[0,1]$, and let $\epsilon,\delta\in(0,1)$. Algorithm~\ref{alg:local} queries only sets in $\mathcal I$. It uses
\begin{equation}\label{eq:independent-budget}
 O\Bigl(n+\frac{nU^5}{\tau^3\epsilon^3}\log\frac n{\epsilon\delta}\Bigr)
\end{equation}
value queries and returns, with probability at least $1-\delta$, a base $S$ with
\begin{equation}\label{eq:matroid-independent}
 f(S)\ge(\rho_{\gamma,c}-\epsilon)\OPT(f,\mathcal B)+(1-\rho_{\gamma,c}+\epsilon)f(\varnothing).
\end{equation}
\end{theorem}
\begin{proof}
We first treat the two cases in which the algorithm returns an arbitrary base without testing any exchange. We show that every base then satisfies \eqref{eq:matroid-independent}.

The first case is $W=0$. Then Lemma~\ref{lem:set-exchange}(a) gives $f_0(A)\le a(A)/\tau=0$ for every $A$, so $f(S)=f(\varnothing)=\OPT(f,\mathcal B)$ for every base $S$.

The second case is $\tau\le\epsilon$. The integrand in \eqref{eq:origin-integral} is at most $\tau$, so $\rho_{\gamma,c}\le\tau\le\epsilon$. The right side of \eqref{eq:matroid-independent} equals $f(\varnothing)+(\rho_{\gamma,c}-\epsilon)\bigl(\OPT(f,\mathcal B)-f(\varnothing)\bigr)$. Since $\OPT(f,\mathcal B)\ge f(\varnothing)$, this is at most $f(\varnothing)$, which is at most $f(S)$ for every base $S$.

Assume from now on that $W>0$ and $\tau>\epsilon$.

All queried sets are independent. The singletons are independent because $\mathcal M$ has no loops. In a test, $B\cup\{i\}\subseteq S$, and $B\cup\{j\}$ is a subset of the base $S\setminus\{i\}\cup\{j\}$.

We count the queries. Each pass tests at most $nU$ pairs, so there are at most $N_0$ tests, each with $2m_0$ queries. The total is at most $n+1+2N_0m_0$. By \eqref{eq:independent-parameters},
\[
 J=O\Bigl(\frac{U^2}{\tau\epsilon}\Bigr),\qquad
 N_0=nUJ=O\Bigl(\frac{nU^3}{\tau\epsilon}\Bigr),\qquad
 m_0=O\Bigl(\frac{U^2}{\tau^2\epsilon^2}\log\frac{N_0}\delta\Bigr).
\]
Since $U\le n$ and $\tau>\epsilon$, we have $\log(N_0/\delta)=O(\log(n/(\epsilon\delta)))$ for $n\ge2$. For $n=1$ no pair is ever tested. Multiplying $N_0$ and $m_0$ proves \eqref{eq:independent-budget}.

We next bound the estimation error. We first bound the variable $Y$ in \eqref{eq:independent-sample}. By \eqref{eq:set-tau}, $0\le f(j\mid B)\le a_j/\tau\le W/\tau$, and the same bounds hold for $f(i\mid B)$. Since $Y=\beta_s[f(j\mid B)-f(i\mid B)]$ and $\beta_s\le1$, we have $\abs Y\le W/\tau$. By \eqref{eq:set-potential-gain}, the mean of $Y$ is the gain $\Delta$ of the exchange in $\mathcal L_s$.

The current base and the tested pair may depend on earlier samples. We therefore condition on everything drawn before the test, which fixes the base, the pair, and $\Delta$. The $m_0$ samples of the test use new randomness. Conditionally, they are independent, have mean $\Delta$, and lie in the interval $[-W/\tau,W/\tau]$ of length $2W/\tau$. Hoeffding's inequality \citep[Theorem~2]{hoeffding1963probability} and the choices of $h$ and $m_0$ in \eqref{eq:independent-parameters} give, conditionally on the earlier draws,
\[
 \Prob\{\abs{\widehat\Delta-\Delta}>h\}
 \le2\exp\Bigl(-\frac{2m_0h^2}{(2W/\tau)^2}\Bigr)
 =2\exp\Bigl(-\frac{m_0\tau^2\epsilon^2}{32U^2}\Bigr)\le\frac\delta{N_0}.
\]
For each $\nu\in\{1,\ldots,N_0\}$, the probability that the algorithm performs a $\nu$-th test and that this test has $\abs{\widehat\Delta-\Delta}>h$ is thus at most $\delta/N_0$. Summing over $\nu$, with probability at least $1-\delta$ every performed test has $\abs{\widehat\Delta-\Delta}\le h$. We assume this event for the rest of the proof.

On this event the algorithm ends with a pass that accepts no exchange. Every accepted exchange has $\Delta\ge\widehat\Delta-h>h$, so it increases $\mathcal L_s$ by more than $h$. By Lemma~\ref{lem:set-potential}(c), $\mathcal L_s$ stays in $[0,UW/\tau]$. The number of accepted exchanges is therefore less than $UW/(\tau h)=4U^2/(\tau\epsilon)$, and hence at most $J-1$. Some pass among the first $J$ accepts no exchange, and the algorithm stops there.

Let $S$ be the returned base and $O$ an optimal base. In the last pass every pair has $\widehat\Delta\le2h$, and therefore $\Delta\le3h$. Lemma~\ref{lem:set-potential}(b) and $\abs{O\setminus S}\le U$ give
\begin{equation}\label{eq:independent-terminal}
 \rho_{\gamma,c}f_0(O)-f_0(S)\le3hU=\frac{3\epsilon W}4.
\end{equation}
Every element $i$ belongs to some base $A$, so $a_i\le f_0(A)\le f_0(O)$ by monotonicity and optimality, and $W\le f_0(O)$. Thus \eqref{eq:independent-terminal} gives $f_0(S)\ge(\rho_{\gamma,c}-\epsilon)f_0(O)$. Adding $f(\varnothing)$ to both sides and substituting $f_0(O)=\OPT(f,\mathcal B)-f(\varnothing)$,
\[
 f(S)\ge f(\varnothing)+(\rho_{\gamma,c}-\epsilon)\bigl(\OPT(f,\mathcal B)-f(\varnothing)\bigr),
\]
which is \eqref{eq:matroid-independent}.
\end{proof}

The number of queries also has a bound that is uniform in $\gamma$ and $c$. If $\tau\le\epsilon$, Algorithm~\ref{alg:local} makes only the $n+1$ initial queries. If $\tau>\epsilon$, then $\tau^{-3}<\epsilon^{-3}$ in \eqref{eq:independent-budget}. In both cases the number of queries is
\begin{equation}\label{eq:independent-uniform}
 O\Bigl(n+\frac{nU^5}{\epsilon^6}\log\frac n{\epsilon\delta}\Bigr).
\end{equation} Since $\rho_{\gamma,c}\le1$, the last term in \eqref{eq:matroid-independent} is nonnegative and can be dropped. For submodular functions, $\gamma=1$ and $\rho_{1,c}=1-c/e$. This is the coefficient of \citet[Theorem~6.1]{sviridenko2017optimal}, whose modular term has weights $f(j\mid N\setminus\{j\})$. Those weights require values at sets that need not be independent, whereas the weights $a_j$ in \eqref{eq:set-potential} use only $\varnothing$ and singletons.

The next theorem shows that the coefficient is optimal for every $\gamma\in(0,1]$ and $c\in(0,1]$, even if the algorithm may query arbitrary sets. Its hard instances are the restrictions of the functions of Section~\ref{sec:origin-converse} to incidence vectors.

\begin{theorem}\label{cor:independent-converse}
Fix $\gamma\in(0,1]$, $c\in(0,1]$, and $\epsilon\in(0,1/4)$. There are an integer $k$ and a constant $a_\epsilon>0$, depending only on $(\gamma,c,\epsilon)$, such that the following holds for every sufficiently large $\ell$, with $n=k\ell$ and $U=\ell$. There is a finite family of monotone $\gamma$-weakly DR functions $f_R:2^{[n]}\to\R_{\ge0}$ with $f_R(\varnothing)=0$, curvature at most $c$, and $\max_{\abs A\le U}f_R(A)=1$. Consider a randomized algorithm that queries at most $Q$ subsets of $[n]$, of arbitrary sizes, and returns a set $S$ with $\abs S\le U$. If $Q+1\le\exp(a_\epsilon n)$, then there is an index $R$ such that the set $S$ returned for the objective $f_R$ satisfies
\[
 \E f_R(S)\le\rho_{\gamma,c}+\frac\epsilon2.
\]
Hence $\rho_{\gamma,c}$ is the optimal coefficient, in the worst case over matroids and already over cardinality constraints. This holds in the independent-set model and also when value queries are unrestricted.
\end{theorem}
\begin{proof}
Let $F_R$ be the functions of Theorem~\ref{thm:origin-converse} and put $f_R(A)=F_R(\one_A)$ for $A\subseteq[n]$. Then $f_R$ is nonnegative and monotone, and $f_R(\varnothing)=F_R(\zero)=0$.

The functions $F_R$ satisfy \eqref{eq:weak-def} and \eqref{eq:curv-def}. As in the proof of Theorem~\ref{thm:discrete-converse}, integrating these inequalities between partial derivatives in \eqref{eq:discrete-marginal-integral} shows that $f_R$ satisfies \eqref{eq:set-weak} and \eqref{eq:set-curvature}.

If $\abs A\le\ell$, then $\one_A$ belongs to the set $K^0_{k,\ell}$ of \eqref{eq:origin-hard-set}. By Theorem~\ref{thm:origin-converse}, $F_R\le1$ on this set, with equality at the incidence vector of a set of $\ell$ coordinates. Hence $\max_{\abs A\le\ell}f_R(A)=1$.

Given an algorithm for set functions, we construct an algorithm for the continuous problem. It answers a query at $A\subseteq[n]$ by the value of $F_R$ at $\one_A\in[0,1]^n$, and it returns $\one_S\in K^0_{k,\ell}$ when the given algorithm returns $S$. The two algorithms use the same number of queries, and their outputs have the same value. Theorem~\ref{thm:origin-converse} permits queries at arbitrary points of the box, so it applies and gives the bound.

It remains to compare this bound with Theorem~\ref{thm:matroid-independent}. The sets of size at most $U$ are the independent sets of a uniform matroid. Let $0<\xi<\rho_{\gamma,c}$ and apply that theorem with $\epsilon=\delta=\xi/2$. With probability at least $1-\xi/2$ the returned set satisfies $f(S)\ge(\rho_{\gamma,c}-\xi/2)\OPT(f,\mathcal B)$, and $f(S)\ge0$ always. Hence
\[
 \E f(S)\ge\Bigl(1-\frac\xi2\Bigr)\Bigl(\rho_{\gamma,c}-\frac\xi2\Bigr)\OPT(f,\mathcal B)\ge(\rho_{\gamma,c}-\xi)\OPT(f,\mathcal B),
\]
with polynomially many independent-set queries. This proves the last claim.
\end{proof}

Two special cases of the outer bound for unrestricted value queries are known. For $\gamma=1$ it is due to \citet[Theorem~7.1]{sviridenko2017optimal} if $0<c<1$ and to \citet{nemhauser1978best} if $c=1$. For $c=1$ and general $\gamma$ it is due to \citet[Theorem~12]{harshaw2019submodular}. Theorem~\ref{cor:independent-converse} covers every pair $(\gamma,c)$ with $c>0$.

The algorithm uses $\gamma$ and $c$ only through $r$ and $\tau$, and the proof of Theorem~\ref{thm:matroid-independent} uses only the inequalities \eqref{eq:set-tau} and \eqref{eq:set-curvature}. These remain valid when $r$ and $\tau$ are replaced by smaller nonnegative numbers. The partial derivatives of $\rho_s$ in $r$ and $\tau$, with $c=1-r$, are
\[
 e^{-\tau s}-(1-\tau)s\in[0,1],\qquad (1-r)se^{-\tau s}+rs\in[0,1].
\]
The first is at most one, and $e^{-\tau s}\ge1-\tau s$ shows that it is at least $1-\tau s-(1-\tau)s=1-s\ge0$. The second is nonnegative and at most $(1-r)s+rs=s\le1$. Hence rounding both numbers down to multiples of $\epsilon/4$ lowers each $\rho_s$, and therefore $\max_s\rho_s$, by at most $\epsilon/2$.

This gives an algorithm for unknown $\gamma$ and $c$. Query the value of an arbitrary base first. Then consider all pairs $r'\le\tau'$ of multiples of $\epsilon/4$ in $[0,1]$ with $\tau'>\epsilon/2$. For each pair, run the algorithm with $\gamma'=\tau'$, $c'=1-r'$, accuracy $\epsilon/2$, and failure probability $\delta$, and query the value of the base that it returns. The limits on the number of passes and samples apply to every pair, including pairs for which \eqref{eq:set-tau} or \eqref{eq:set-curvature} fails. Finally return a base of largest value among those whose values were queried.

To verify the guarantee, let $r'$ and $\tau'$ be obtained by rounding $r$ and $\tau$ down to multiples of $\epsilon/4$. 

Suppose first that $\tau'\le\epsilon/2$. Then $\rho_{\gamma,c}\le\tau<\tau'+\epsilon/4\le3\epsilon/4$, so $\rho_{\gamma,c}-\epsilon<0$. The right side of \eqref{eq:matroid-independent} is $f(\varnothing)+(\rho_{\gamma,c}-\epsilon)\bigl(\OPT(f,\mathcal B)-f(\varnothing)\bigr)\le f(\varnothing)$, and every base has at least this value.

If $\tau'>\epsilon/2$, the run for this pair satisfies the assumptions of Theorem~\ref{thm:matroid-independent}, and its coefficient is at least $\rho_{\gamma,c}-\epsilon/2$. With probability at least $1-\delta$ it returns a base that satisfies \eqref{eq:matroid-independent}, and the final output has at least the same value. Only this run has to succeed, because the returned bases are compared by their exact values. There are $O(\epsilon^{-2})$ pairs, and each run uses at most \eqref{eq:independent-uniform} queries.

Upper cardinality bounds are the uniform-matroid case. For submodular functions, greedy also queries only sets of size at most $U$. For $0<c\le1$, its guarantee, uniformly over $U$, is $(1-e^{-c})/c$ \citep[Corollary~5.9]{conforti1984submodular}, which is smaller than $1-c/e$ for $0<c<1$.

\begin{corollary}\label{cor:cardinality-independent}
Let $1\le U\le n$, let $f$ be as in Theorem~\ref{thm:matroid-independent}, and let $\epsilon\in(0,\rho_{\gamma,c})$ and $\delta\in(0,1)$. There is a randomized algorithm that queries only sets of size at most $U$ and whose number of value queries is bounded by \eqref{eq:independent-budget}. With probability at least $1-\delta$, it returns a set $S$ with $\abs S=U$ and
\[
 f(S)\ge(\rho_{\gamma,c}-\epsilon)\max_{\abs A\le U}f(A).
\]
\end{corollary}
\begin{proof}
Apply Theorem~\ref{thm:matroid-independent} to the uniform matroid of rank $U$ on $N$. Its independent sets are the sets of size at most $U$, so every query satisfies the constraint. Every singleton is independent because $U\ge1$. The bases are the sets of size $U$, so the returned set has size $U$.

We compare the two optima. By monotonicity, every set of size at most $U$ is contained in a set of size $U$ with at least the same value. Hence the optimum over bases equals $\max_{\abs A\le U}f(A)$.

It remains to simplify \eqref{eq:matroid-independent}. Since $\epsilon<\rho_{\gamma,c}\le1$, the coefficient $1-\rho_{\gamma,c}+\epsilon$ is positive. The term $(1-\rho_{\gamma,c}+\epsilon)f(\varnothing)$ is therefore nonnegative and can be dropped.
\end{proof}

A fixed lower cardinality bound can be handled by enumerating the sets of that size and applying Corollary~\ref{cor:cardinality-independent} to the remaining elements.

\begin{corollary}\label{cor:fixed-lower}
Let $f$ be as in Theorem~\ref{thm:matroid-independent}. Let $L\ge1$ be fixed, let $L\le U\le n$, and let $\epsilon\in(0,\rho_{\gamma,c})$ and $\delta\in(0,1)$. There is a randomized algorithm that queries only sets in $\mathcal C_{L,U}$ and uses at most $n^L$ times a polynomial in $n$, $1/\epsilon$, and $\log(1/\delta)$ value queries. With probability at least $1-\delta$, it returns a set $S\in\mathcal C_{L,U}$ with
\[
 f(S)\ge(\rho_{\gamma,c}-\epsilon)\OPT(f,\mathcal C_{L,U}).
\]
\end{corollary}
\begin{proof}
If $U=L$, querying all sets of size $L$ and returning one of largest value is exact and uses at most $n^L$ queries.

If $U>L$, then for each $A\subseteq N$ with $\abs A=L$, query $f(A)$ and put $h_A(B)=f(A\cup B)-f(A)$ for $B\subseteq N\setminus A$. The function $h_A$ is monotone with $h_A(\varnothing)=0$. Its marginals are $h_A(i\mid B)=f(i\mid A\cup B)$, so it satisfies \eqref{eq:set-weak} and \eqref{eq:set-curvature} because $f$ does.

Apply Corollary~\ref{cor:cardinality-independent} to $h_A$ on the ground set $N\setminus A$, with cardinality bound $U-L\ge1$, accuracy $\epsilon$, and failure probability $\delta$. Each value $h_A(B)$ with $\abs B\le U-L$ comes from one query $f(A\cup B)$ and the stored value $f(A)$. Since $L\le\abs{A\cup B}\le U$, every query lies in $\mathcal C_{L,U}$. Query $f$ at every returned set $A\cup B$ and output one of largest value.

We compare the output with an optimum. By monotonicity, some optimum $O$ over $\mathcal C_{L,U}$ has $\abs O=U$. Fix $A\subseteq O$ with $\abs A=L$ and put $B^*=O\setminus A$. Then $\abs{B^*}=U-L$, so $B^*$ is feasible for the run for $A$, and $h_A(B^*)=f(O)-f(A)$. By Corollary~\ref{cor:cardinality-independent}, with probability at least $1-\delta$ this run returns a set $B$ with $h_A(B)\ge(\rho_{\gamma,c}-\epsilon)h_A(B^*)$.

Suppose that this event occurs, and write $\alpha=\rho_{\gamma,c}-\epsilon\in(0,1)$. Since $f(A\cup B)=f(A)+h_A(B)$ and $f(A)\ge0$,
\[
 f(A\cup B)\ge f(A)+\alpha\bigl(f(O)-f(A)\bigr)=\alpha f(O)+(1-\alpha)f(A)\ge\alpha f(O).
\]
The output has at least this value. There are at most $n^L$ sets $A$, which gives the query bound.
\end{proof}

For $c>0$ and fixed $L$, the coefficient $\rho_{\gamma,c}$ cannot be improved. The hard instances of Theorem~\ref{cor:independent-converse} have an optimal set of size $U$, which belongs to $\mathcal C_{L,U}$ once $U\ge L$, and that theorem allows queries at arbitrary sets.

Theorem~\ref{thm:discrete-converse} takes $U=\ell+1$, whereas Theorem~\ref{cor:independent-converse} takes $U=\ell$, and the two theorems choose $k$ separately. The next corollary uses a common $k$, fixes both the ground set and the rank, and requires the output to have exactly $U$ elements in both query models.

\begin{corollary}\label{cor:same-rank}
Let $\gamma,c\in(0,1]$ and $\epsilon\in(0,1/4)$, and let $k$ and $a_*$ be as in Proposition~\ref{prop:same-sets}. For every sufficiently large integer $\ell$, put $n=k\ell$ and $U=\ell+1$. Consider randomized algorithms that return a set $S\subseteq[n]$ with $\abs S=U$ after at most $Q$ value queries, where $Q+1\le\exp(a_*n)$.
\begin{enumerate}[label=(\alph*)]
\item There is a finite family of monotone $\gamma$-weakly DR functions $f:2^{[n]}\to\R_{\ge0}$ with curvature at most $c$ and $\max_{\abs A=U}f(A)=1$, such that every algorithm that queries only sets of size $U$ satisfies $\E f(S)\le\ajoint+\epsilon$ for some member $f$ of the family.
\item There is a finite family with the same properties, such that every algorithm with queries at arbitrary subsets of $[n]$ satisfies $\E f(S)\le\rho_{\gamma,c}+\epsilon$ for some member $f$ of the family.
\end{enumerate}
With polynomially many queries and outputs of size $U$, the coefficient $\ajoint$ is achievable with queries at sets of size $U$, and $\rho_{\gamma,c}$ is achievable with queries at sets of size at most $U$.
\end{corollary}
\begin{proof}
We restrict the two families of Proposition~\ref{prop:same-sets} to incidence vectors. Let $F$ be a member of either family, and put $f(A)=F(\one_A)$ for $A\subseteq[n]$. Then $f$ is nonnegative and monotone. The proof of Theorem~\ref{thm:discrete-converse} derives \eqref{eq:set-weak} and \eqref{eq:set-curvature} from \eqref{eq:discrete-marginal-integral}, \eqref{eq:weak-def}, and \eqref{eq:curv-def}, and the same argument applies to $F$.

We next show that the maximum of $f$ over sets of size $U$ is one. If $\abs A=U=\ell+1$, then $\one_A$ has coordinate sum $\ell+1$, so it belongs to the polytope $K_{k,\ell}$ of \eqref{eq:hard-K}. Hence $f(A)=F(\one_A)\le1$. In the family of (a), the value one is attained at the point $x^R$ of Lemma~\ref{lem:hard-instance}. In the family of (b), it is attained at a point with aggregates $(1,1/\ell)$, as noted after \eqref{eq:same-sets-maximum}. Both points are incidence vectors of sets of size $\ell+1$.

Given an algorithm for set functions, we construct an algorithm for the continuous problem. It answers a query at $A$ by the value $F(\one_A)$, which a local query at $\one_A$ provides, and it returns $\one_S\in K_{k,\ell}$ when the given algorithm returns $S$. The number of queries and the value of the output are unchanged. In (a), every queried set has size $\ell+1$, so every query point lies in $K_{k,\ell}$. In (b), every query point lies in $[0,1]^n$. Proposition~\ref{prop:same-sets}(a) and~(b) therefore give the two bounds.

For the last statement, Corollary~\ref{thm:discrete-achievable} with $L=U$ attains $\ajoint-\zeta$ for every $\zeta\in(0,1]$ with queries and outputs of size $U$. Corollary~\ref{cor:cardinality-independent} attains $\rho_{\gamma,c}$ with queries at sets of size at most $U$ and returns a set of size $U$. The passage from its probability guarantee to an expected value is the one at the end of the proof of Theorem~\ref{cor:independent-converse}.
\end{proof}

For every $\gamma\in(0,1]$ and $c\in(0,1]$, Proposition~\ref{prop:origin-separation} gives $\rho_{\gamma,c}>\ajoint$. Allowing independent subsets of bases thus strictly improves the optimal coefficient, as a feasible origin does for convex feasible sets.

\section{Conclusion}\label{sec:conclusion}
This paper asks how well a monotone DR-submodular function can be maximized over a convex set when the objective may be queried only at feasible points. The worst-case answer depends on whether the feasible sets contain the origin.

For $\gamma$-weakly DR-submodular objectives with curvature at most $c$, the optimal coefficient in the worst case over general convex sets is $\ajoint$ in \eqref{eq:intro-coefficient}. Restricting to convex sets that contain the origin raises it to $\rho_{\gamma,c}$ in \eqref{eq:intro-origin-coefficient}. For $\gamma=c=1$, the two values are $1/2$ and $1-1/e$. They differ whenever $c>0$, which establishes the query-complexity form of the separation conjectured by \citet{pedramfar2023unified}. The larger coefficient is also the best possible over general convex sets when the objective may be queried at arbitrary points of the box. The difference between the two is therefore the worst-case cost of querying only feasible points.

With feasible queries, a first-order method attains the optimal coefficient in both settings with one gradient per round. The same method works online. With one function value per round it attains the same coefficients at slower regret rates, and with two exact values per round it keeps the $\sqrt T$ rate (Table~\ref{tab:feedback}). Improving either coefficient by a fixed amount requires exponentially many local-oracle queries. For weakly DR set functions, in the worst case over matroids, the optimal coefficient is again $\ajoint$ when every queried set must be a base, and it is again $\rho_{\gamma,c}$ when queries may be placed at independent sets, or at arbitrary sets. For submodular functions these values are $1/(1+c)$ and $1-c/e$.

\section*{AI Disclosure}
ChatGPT and Claude were used as assistants in revising the manuscript and its proofs, checking the proofs, and surveying the literature. The authors are responsible for the mathematical claims, originality, and attribution.
\bibliography{references}
\appendix
\section{Proofs of Auxiliary Results for the Outer Bound over General Convex Sets}\label{app:base}
This appendix proves the lemmas of Section~\ref{sec:converse} whose proofs are not given there, and the orders in $\epsilon$ and $c$ of the constants in Theorem~\ref{thm:sharp}, which are stated after the theorem.

\subsection{Proof of Lemma~\ref{lem:geometry}: Geometry of the hard polytope}\label{app:geometry}

\begin{proof}
Let $z=\frac{\ell+1/2}{k\ell}\one$. Its coordinate sum is $\ell+1/2$. The hyperplanes $\one^\top x=\ell$ and $\one^\top x=\ell+1$ have normal vector $\one$, so the Euclidean distance from $z$ to each of them is
\[
 \frac{1/2}{\norm\one}=\frac1{2\sqrt{k\ell}}.
\]
Each coordinate of $z$ equals $1/k+1/(2k\ell)$. It is at least $1/k$, and it is at most $3/(2k)\le3/8$ because $k\ge4$. Hence the distance from $z$ to the boundary of the box is at least $1/k$.

Consider the ball of radius $1/(4\sqrt{k\ell})$ centered at $z$. This radius is smaller than the distance $1/(2\sqrt{k\ell})$ to the two hyperplanes. It is also smaller than $1/k$, because $\ell\ge k$ gives $\sqrt{k\ell}\ge k$. The ball therefore stays inside the box and between the two hyperplanes, that is, inside $K$.

Membership checks $2d+2$ linear inequalities, and any violated inequality is a separating hyperplane.

For linear optimization, we show that every vertex of $K$ is a $0/1$ vector with $\ell$ or $\ell+1$ ones.

Suppose first that $x\in K$ has two fractional coordinates $i\neq j$. For $t>0$, put $x^+=x+t(e_i-e_j)$ and $x^-=x-t(e_i-e_j)$. Both points have the same coordinate sum as $x$, so they satisfy the two sum constraints. If $t$ is small, they also stay in the box, because $x_i$ and $x_j$ lie strictly between $0$ and $1$ and the other coordinates are unchanged. Hence $x$ is the midpoint of two distinct points of $K$, and it is not a vertex.

Suppose next that $x\in K$ has exactly one fractional coordinate $i$. Then its coordinate sum is not an integer, so $\ell<\one^\top x<\ell+1$. For small $t>0$, both points $x\pm te_i$ belong to $K$, and again $x$ is not a vertex. Hence every vertex is integral, and its sum is $\ell$ or $\ell+1$.

A linear function attains its maximum over $K$ at a vertex. To maximize $\ip wx$, it therefore suffices to sort the coefficients $w_i$ and to compare the sum of the $\ell$ largest with the sum of the $\ell+1$ largest.

For projection, let $y\in\R^d$ and let $\bar y$ be $y$ clipped to $[0,1]$ coordinatewise, which is the projection onto the box. If $\bar y\in K$, then $\bar y$ is the projection onto $K$. Otherwise $\one^\top\bar y<\ell$ or $\one^\top\bar y>\ell+1$. We treat the first case. The second case reduces to it, because the map $x\mapsto\one-x$ preserves the box and distances and turns the constraint $\one^\top x\le\ell+1$ into $\one^\top x\ge d-\ell-1$, a constraint of the same form.

For $t\in\R$, let $x(t)$ be $y-t\one$ clipped to $[0,1]$. Each of its coordinates is continuous and nonincreasing in $t$, and therefore so is the sum $\one^\top x(t)$. At $t=0$ this sum is $\one^\top\bar y<\ell$. For $t\le\min_iy_i-1$, every coordinate of $x(t)$ equals one, and the sum is $d\ge\ell$. By the intermediate value theorem, some $t^*<0$ satisfies $\one^\top x(t^*)=\ell$.

The value $t^*$ can be computed in polynomial time. The sum $\one^\top x(t)$ is affine between consecutive points among the $2d$ breakpoints $y_i$ and $y_i-1$. After sorting the breakpoints, we check whether the sum equals $\ell$ at one of them. If it does not, we find two consecutive breakpoints whose sums lie strictly on opposite sides of $\ell$, and we solve one affine equation between them.

We show that $x(t^*)$ is the projection of $y$ onto $\widehat K=\{x\in[0,1]^d:\one^\top x\ge\ell\}$. For fixed $t^*$, the function
\[
 \tfrac12\norm{x-y}^2+t^*(\one^\top x-\ell)
\]
separates over the coordinates. Its minimizer over $[0,1]$ in coordinate $i$ is $y_i-t^*$ clipped to $[0,1]$, so its minimizer over the box is $x(t^*)$. For $x\in \widehat K$, the second term is nonpositive because $t^*<0$, and it vanishes at $x(t^*)$. Therefore
\[
 \tfrac12\norm{x-y}^2\ge\tfrac12\norm{x-y}^2+t^*(\one^\top x-\ell)\ge\tfrac12\norm{x(t^*)-y}^2\qquad(x\in \widehat K).
\]
Since $\one^\top x(t^*)=\ell$, the point $x(t^*)$ belongs to $K$. As $K\subseteq \widehat K$, it is also the projection of $y$ onto $K$.

We next determine the coordinatewise infimum of $K$. Fix a coordinate $i$. Since $d-1\ge\ell$, there is a $0/1$ vector with exactly $\ell$ ones, none of them in coordinate $i$. This vector belongs to $K$, and its $i$-th coordinate is zero. Hence the infimum of every coordinate over $K$ is zero, and the coordinatewise infimum is $\zero$.

A coordinatewise least point of $K$ would have to equal this infimum. However, $\zero\notin K$, because its coordinate sum is less than $\ell$. Therefore $K$ has no coordinatewise least point.

It remains to compute the distance from the origin. Let $x\in K$. The largest coordinate of $x$ is at least the average of its coordinates, so
\[
 \norm x_\infty\ge\frac{\one^\top x}d\ge\frac\ell{k\ell}=\frac1k.
\]
The point $\one/k$ has coordinate sum $\ell$, so it belongs to $K$ and attains this bound. The distance from $\zero$ to $x$ in the maximum norm is $\norm x_\infty$, and hence $\dist_\infty(\zero,K)=\min_{x\in K}\norm x_\infty=1/k$.
\end{proof}

\subsection{Proof of Lemma~\ref{lem:step}: The smooth step}\label{app:step}

\begin{proof}
For $t>0$, every derivative of $\psi(t)=e^{-1/t}$ is $e^{-1/t}$ times a polynomial in $1/t$, and such products tend to zero as $t\downarrow0$. Hence $\psi$ is $C^\infty$ on $\R$ and all its derivatives vanish at $0$.

The denominator $\psi(t)+\psi(1-t)$ in \eqref{eq:smooth-step} is positive for every real $t$, because at least one of $t$ and $1-t$ is positive. Therefore $S$ is $C^\infty$. For $t\le0$ the numerator vanishes and $S(t)=0$, and for $t\ge1$ the term $\psi(1-t)$ vanishes and $S(t)=1$. Since $S$ is $C^\infty$ and constant on each of these two half-lines, every derivative of positive order vanishes at $0$ and at $1$.

Exchanging $t$ and $1-t$ in \eqref{eq:smooth-step} gives $S(1-t)=1-S(t)$. Integrating this identity over $[0,1]$ gives $\int_0^1S=\int_0^1(1-S)$, that is, $\int_0^1S=1/2$.

For $0<t<1$, dividing numerator and denominator of \eqref{eq:smooth-step} by $\psi(t)$ gives $S(t)=(1+e^{-w(t)})^{-1}$ with
\[
 w(t)=\frac1{1-t}-\frac1t,\qquad
 w'(t)=\frac1{(1-t)^2}+\frac1{t^2}>0,\qquad
 w''(t)=\frac2{(1-t)^3}-\frac2{t^3}.
\]
Differentiating, $S'=S(1-S)w'$ and $S''=S(1-S)\bigl(w''+(1-2S)(w')^2\bigr)$. The first formula shows $S'\ge0$ on $(0,1)$, so $S$ is nondecreasing with values in $[0,1]$. We bound $S'$ and $S''$ on three intervals.

Consider first the interval $[1/4,3/4]$. The function $w'$ is convex on $(0,1)$ and symmetric about $1/2$, so on this interval it is largest at the endpoints. The function $w''$ is a difference of two positive terms, each at most $2/(1/4)^3$. Hence
\[
 w'(t)\le16+\frac{16}9\le18,\qquad \abs{w''(t)}\le\frac2{(1/4)^3}=128,\qquad S(1-S)\le\frac14.
\]
The formulas for $S'$ and $S''$ and $\abs{1-2S}\le1$ then give $S'\le18/4<5$ and $\abs{S''}\le(128+18^2)/4=113$.

Consider next the interval $(0,1/4)$ and put $y=1/t\ge4$. Here $1/(1-t)\le4/3$, which gives $w\le4/3-y$. Since $S=(1+e^{-w})^{-1}\le e^w$ and $e^{4/3}\le4$, we get $S\le4e^{-y}$. The derivatives of $w$ satisfy
\[
 w'\le\Bigl(\frac43\Bigr)^2+y^2\le y^2+2,\qquad
 \abs{w''}\le2\Bigl(\frac43\Bigr)^3+2y^3\le2y^3+5.
\]
Inserting these bounds into the formulas for $S'$ and $S''$, with $1-S\le1$ and $\abs{1-2S}\le1$,
\[
 S'\le4e^{-y}(y^2+2),\qquad
 \abs{S''}\le4e^{-y}\bigl(2y^3+5+(y^2+2)^2\bigr)=4e^{-y}(y^4+2y^3+4y^2+9).
\]
For $0\le j\le4$ the function $e^{-y}y^j$ is nonincreasing on $[4,\infty)$, so the right-hand sides are at most their values at $y=4$, which are $72e^{-4}<2$ and $1828e^{-4}<37$.

The identity $S(1-t)=1-S(t)$ gives $S'(1-t)=S'(t)$ and $S''(1-t)=-S''(t)$, so the same bounds hold on $(3/4,1)$. Outside $(0,1)$ both derivatives vanish.
\end{proof}

\subsection{Proof of Lemma~\ref{lem:parameters}: Choice of the parameters}\label{app:parameters}

\begin{proof}
For (a), put $p_*=\epsilon\pi_{\gamma,c}$, so that $p=1/k\le p_*$. Since $(1-\tau)^2\le1$, the third term in the definition of $\pi_{\gamma,c}$ gives $p_*\le\epsilon/768$. Hence $k\ge768/\epsilon\ge\max\{10,64/\epsilon\}$. Since $\epsilon<1/4$, also $p\le1/3072$, and therefore $\Gamma_p=1-\frac52p(1-\theta)\ge3/4$.

We next record bounds on $\theta$. By \eqref{eq:theta-choice}, $\tau<\theta\le(1+\tau)/2$. The lower bound gives $\theta\ge\tau\ge\gamma$, and the upper bound gives $1-\theta\ge(1-\tau)/2$. The function $t\mapsto t+t^{-1}$ is decreasing on $(0,1]$, so
\[
 \theta+\theta^{-1}\le\tau+\tau^{-1}\le\frac2\tau.
\]
Put $\sigma=\theta-r$. Since $\tau\ge r$,
\begin{equation}\label{eq:sigma-bound}
 \sigma\ge\theta-\tau=\min\Bigl\{\frac{1-\tau}2,\frac\epsilon{64}\Bigr\}\ge\frac{(1-\tau)\epsilon}{64}.
\end{equation}

We first expand $a$ in powers of $p$. By \eqref{eq:joint-parameters-a}, $\Gamma_pm/\theta=\Gamma_p/\theta-cp$, so \eqref{eq:joint-parameters-b} gives $a=h_0+\Gamma_p/\theta-cp$. Substituting $h_0$ and $\Gamma_p$,
\[
 a=(\theta-r)(1-p)+\tfrac32p(1-\theta)+\frac1\theta-\frac{5p(1-\theta)}{2\theta}-cp.
\]
The terms without $p$ sum to $\theta+\theta^{-1}-r$. Since $c=1-r$, the coefficient of $p$ is
\[
 -(\theta-r)+\tfrac32(1-\theta)-\tfrac52(\theta^{-1}-1)-(1-r)=2r+3-\tfrac52(\theta+\theta^{-1}).
\]
Hence
\begin{equation}\label{eq:a-expansion}
 a=a_*+pA_1,\qquad a_*=\theta+\theta^{-1}-r,\qquad A_1=2r+3-\tfrac52(\theta+\theta^{-1}).
\end{equation}

We expand $f_0=h_0+pm+r(1-p)$ in the same way. The definitions of $m$ and $h_0$ give
\[
 pm=p-\frac{c\theta p^2}{\Gamma_p},\qquad h_0+r(1-p)=\theta(1-p)+\tfrac32p(1-\theta).
\]
In the sum of these two expressions, the coefficient of $p$ is $-\theta+\frac32(1-\theta)+1=\frac52(1-\theta)$. Hence
\begin{equation}\label{eq:f0-expansion}
 f_0=\theta+\tfrac52(1-\theta)p-\frac{c\theta p^2}{\Gamma_p}.
\end{equation}

We bound $A_1$ and $a_*$. Since $2\le\theta+\theta^{-1}\le2/\tau$ and $0\le r\le1$,
\[
 A_1\le2+3-5=0,\qquad A_1\ge3-\frac5\tau\ge-\frac5\tau=-A,
\]
and therefore $\abs{A_1}\le A$. Moreover, $a_*-1=\theta+\theta^{-1}-1-r\ge1-r=c$, and $a_*\le\theta+\theta^{-1}\le2/\tau$.

We now bound $a$. Since $p\le p_*\le\epsilon c/(2(A+3))$ and $\epsilon<1/4$,
\[
 pA\le p(A+3)\le\frac{\epsilon c}2\le\frac c8.
\]
With \eqref{eq:a-expansion}, $\abs{A_1}\le A$, and the bounds on $a_*$, this gives
\[
 a\ge1+c-\frac c8\ge1+\frac c2,\qquad a\le\frac2\tau+\frac c8\le\frac3\tau.
\]
In particular $a>1\ge\Gamma_p$.

We next bound $f_0$. Since $\Gamma_p\ge3/4$ and $c\le1$, the last term of \eqref{eq:f0-expansion} is at most $\frac43\theta p^2$. Dropping the nonnegative second term of \eqref{eq:f0-expansion} gives
\[
 f_0\ge\theta-\tfrac43\theta p^2\ge\frac\theta2\ge\frac\gamma2>0.
\]
The same expansion also gives $\abs{f_0-\theta}\le\frac52p+\frac43p^2\le3p$.

For the difference $a-f_0$, we subtract \eqref{eq:f0-expansion} from \eqref{eq:a-expansion}:
\[
 a-f_0=(a_*-\theta)+pA_1-(f_0-\theta)\ge(\theta^{-1}-r)-p(A+3)\ge c-\frac c8\ge\frac c2,
\]
where the second inequality uses $\theta^{-1}-r\ge1-r=c$ and $p(A+3)\le c/8$. Also $m=1-c\theta p/\Gamma_p\ge1-\frac43cp>1-c=r$. This proves the first four tests in \eqref{eq:parameter-tests-1} and the first three bounds in \eqref{eq:parameter-bounds}.

We turn to the tests in \eqref{eq:parameter-tests-2}. Since $h_{\max}=a(\theta-r)/\theta=\sigma a/\theta$ and $h_0=\sigma(1-p)+\frac32p(1-\theta)$,
\[
 h_{\max}-h_0=\sigma\Bigl(\frac a\theta-1+p\Bigr)-\frac32p(1-\theta).
\]
By \eqref{eq:a-expansion}, $a/\theta-1=(a_*/\theta-1)+pA_1/\theta$. The definition of $a_*$ gives $a_*/\theta-1=(\theta^{-1}-r)/\theta=(1-r\theta)/\theta^2$. Hence
\begin{equation}\label{eq:cap-expansion}
 h_{\max}-h_0=\sigma\Bigl[\frac{1-r\theta}{\theta^2}+p\Bigl(\frac{A_1}\theta+1\Bigr)\Bigr]-\frac32p(1-\theta).
\end{equation}

We bound the three terms in \eqref{eq:cap-expansion}. For the first, since $r\le1$ and $\theta\le1$, $(1-r\theta)/\theta^2\ge1-\theta\ge(1-\tau)/2$.

For the second, since $\theta\ge\tau$ and $A=5/\tau$, $\abs{A_1/\theta+1}\le A/\tau+1\le6/\tau^2$. With $p\le\tau^2(1-\tau)/24$, the term $\sigma p\abs{A_1/\theta+1}$ is at most $\sigma(1-\tau)/4$.

For the third, since $p\le(1-\tau)^2\epsilon/768\le\sigma(1-\tau)/12$ by \eqref{eq:sigma-bound}, the last term in \eqref{eq:cap-expansion} is at most $\sigma(1-\tau)/8$. Therefore
\[
 h_{\max}-h_0\ge\sigma\frac{1-\tau}2-\sigma\frac{1-\tau}4-\sigma\frac{1-\tau}8=\sigma\frac{1-\tau}8>0,
\]
which is the first test in \eqref{eq:parameter-tests-2}. By the definition of $\nu$, $c\le1$, and \eqref{eq:sigma-bound},
\[
 \nu=\frac{2(h_{\max}-h_0)}c\ge\frac{\sigma(1-\tau)}4\ge\frac{(1-\tau)^2\epsilon}{256}.
\]
This is the last bound in \eqref{eq:parameter-bounds}.

For the second test, $h_0\ge0$, $h_{\max}\le a$, and $a\le3/\tau$ give $\nu\le2a/c\le6/(c\tau)$. The bound $p\le c\tau/8$ gives $k\ge8/(c\tau)$, and $8/(c\tau)\ge2+6/(c\tau)$ because $c\tau\le1$. Therefore $k\ge2+\nu$, and hence $1-p+\nu\le k-1$.

For the last test, dividing the numerator and denominator of $\Afun(\theta,r)=\theta^2/(1+\theta^2-r\theta)$ by $\theta$ gives $\Afun(\theta,r)=\theta/a_*$. The numerator below is $f_0a_*-\theta a=(f_0-\theta)a_*-\theta(a-a_*)$. Since $a\ge1$, $a_*\ge1$, and $\theta\le1$,
\[
 \Bigl\lvert\frac{f_0}a-\Afun(\theta,r)\Bigr\rvert=\frac{\abs{f_0a_*-\theta a}}{aa_*}\le\frac{\abs{f_0-\theta}}a+\frac{\theta\abs{a-a_*}}{aa_*}\le3p+pA\le\frac\epsilon{32},
\]
using $p\le\epsilon/(32(A+3))$. This is the last test in \eqref{eq:parameter-tests-2}.

For (b), $\theta=1$ and hence $\Gamma_p=1$. Substituting $\theta=1$, $\Gamma_p=1$, and $r=1-c$ into \eqref{eq:joint-parameters-a}--\eqref{eq:joint-parameters-b} gives \eqref{eq:dr-scalars}. Since $\epsilon<1/4$, $k\ge64/\epsilon>256$. Hence $k\ge\max\{10,64/\epsilon\}$ and $p<1/256$.

We check the tests in \eqref{eq:parameter-tests-1}. The first holds because $\Gamma_p=1$. The others follow from \eqref{eq:dr-scalars}, since $0<p<1/256$ and $c>0$:
\begin{align*}
 a-\Gamma_p&=c(1-2p)>0,& a-f_0&=c(1-p)^2>0,\\
 f_0&=1-cp^2>0,& m-r&=c(1-p)>0.
\end{align*}
For the first two tests in \eqref{eq:parameter-tests-2}, the definition of $\nu$ gives $h_{\max}-h_0=c\nu/2$, which is positive because $\nu\ge2c(1-p)>0$. Also $\nu\le2$ and $k>256$, so $1-p+\nu\le3\le k-1$.

For the last test, $\Afun(1,r)=1/(2-r)=1/(1+c)$ and
\begin{equation}\label{eq:dr-ratio}
 \frac{f_0}a-\frac1{1+c}=\frac{cp\bigl[2-(1+c)p\bigr]}{(1+c)(1+c-2cp)}\le\frac p2\le\frac\epsilon{128}.
\end{equation}
After multiplication by $2(1+c)(1+c-2cp)/p$, the first inequality in \eqref{eq:dr-ratio} reads $4c-2c(1+c)p\le(1+c)^2-2c(1+c)p$, that is, $4c\le(1+c)^2$. The second uses $p\le1/k\le\epsilon/64$. Hence $f_0/a\le\Afun(1,r)+\epsilon/32$, which is the last test in \eqref{eq:parameter-tests-2}.
\end{proof}

\subsection{Proof of Lemma~\ref{lem:taylor}: Cutoff interpolation}\label{app:taylor}

\begin{proof}
For (a), $\nabla D=2(z-z_0)$, so $\abs{D_i}=2\abs{z_i-z_{0,i}}\le2\norm{z-z_0}=2\sqrt D$, and $\nabla^2D=2I$.

For (b), differentiate $\Psi=f-\chi(D)H$ once:
\[
 \Psi_i=f_i-\chi'(D)D_iH-\chi(D)H_i.
\]
Differentiating again and collecting terms,
\[
 \Psi_{ij}=f_{ij}-\chi(D)H_{ij}-\chi'(D)\bigl(D_{ij}H+D_iH_j+D_jH_i\bigr)-\chi''(D)D_iD_jH.
\]
Since $\bar f$ is affine, $H_{ij}=f_{ij}$, so $f_{ij}-\chi H_{ij}=(1-\chi)f_{ij}$, which proves the formula for $\nabla^2\Psi$. 

It remains to bound the error terms at a point where the two bounds on $H$ hold. By part (a),
\begin{align*}
 \abs{H_iD_j}&\le\Lambda_0\sqrt D\cdot2\sqrt D=2\Lambda_0D,\\
 \abs{HD_{ij}}&\le\frac{\Lambda_0D}2\cdot2=\Lambda_0D,\\
 \abs{HD_iD_j}&\le\frac{\Lambda_0D}2\cdot4D=2\Lambda_0D^2.
\end{align*}
Hence the coefficient of $\abs{\chi'}$ in $\abs{\Xi_{ij}}$ is at most $2\Lambda_0D+2\Lambda_0D+\Lambda_0D=5\Lambda_0D$, and that of $\abs{\chi''}$ is at most $2\Lambda_0D^2$.
\end{proof}

\subsection{Proof of Lemma~\ref{lem:final-joint}: The corrected function}\label{app:final-joint}

\begin{proof}
In both parameter regimes $\beta\le\beta_0$, so Lemma~\ref{lem:support} applies and gives $\Psi=f$ near $(0,0)$. Where $D\le\delta$ we have $\chi=1$, hence $\Psi=\bar f$ and $\Phi=\bar f(s)+C(s)$.

Equations~\eqref{eq:bump} and~\eqref{eq:repair} give $C(0)=0$ and $C(s)\ge0$ for $s\ge0$: the integrands in $J_w$ and all coefficients are nonnegative. Therefore $\Phi(0,0)=f(0,0)=0$, and Lemma~\ref{lem:support} gives $\Phi\ge0$ on $\mathcal U$. The cutoff \eqref{eq:cutoff} is $C^\infty$ because $S$ is flat at $0$ and $1$.

We next bound the errors that the cutoff creates in the derivatives. Since $\Psi-f=-\chi(D)H$ and $\partial_us=\partial_vs=1$,
\begin{equation}\label{eq:repair-gradient}
 \Phi_i=f_i+E_i+C'(s),\qquad E_i=-\chi(D)H_i-\chi'(D)D_iH,
\end{equation}
and $\abs{D_i}\le2\sqrt D$ because $\nabla D=2\bigl((u,v)-z_0\bigr)$. Lemma~\ref{lem:taylor}, applied with \eqref{eq:matching-bounds} and $\Lambda_0=2$ on $\{D<\beta\}\subseteq\mathcal U_0$, gives
\begin{equation}\label{eq:repair-hessian}
 \nabla^2\Psi=(1-\chi)\nabla^2f+(\Xi_{ij}),\qquad
 \abs{\Xi_{ij}}\le10D\abs{\chi'}+4D^2\abs{\chi''}\quad\text{where }D<\beta,
\end{equation}
and $\chi'$ and $\chi''$ vanish unless $D<\beta$.

We bound these two derivatives. The argument of $S$ in \eqref{eq:cutoff} has derivative $4/(3\beta)$ in $D$. The bounds $\abs{S'}\le5$ and $\abs{S''}\le120$ of Lemma~\ref{lem:step} therefore give
\[
 \abs{\chi'}\le5\cdot\frac4{3\beta}=\frac{20}{3\beta},\qquad
 \abs{\chi''}\le120\cdot\Bigl(\frac4{3\beta}\Bigr)^2=\frac{1920}{9\beta^2}.
\]

If $D<\beta$, then \eqref{eq:matching-bounds} and \eqref{eq:repair-gradient} give
\[
 \abs{E_i}\le2\sqrt D+\frac{20}{3\beta}\cdot2\sqrt D\cdot D\le\sqrt\beta\Bigl(2+\frac{40}3\Bigr)\le16\sqrt\beta,
\]
and \eqref{eq:repair-hessian} gives
\begin{equation}\label{eq:hessian-error}
 \abs{\Xi_{ij}}\le10\cdot\frac{20}3+4\cdot\frac{1920}9=920.
\end{equation}
If $D\ge\beta$, then $E_i=0$ and $\Xi_{ij}=0$. A $2\times2$ matrix has operator norm at most twice its largest absolute entry, so $\norm{(\Xi_{ij})}\le1840$ on $\mathcal U$, and $\norm{(1-\chi)\nabla^2f}\le\Lambda$ by Lemma~\ref{lem:base-joint}(vi).

For (a) and (b), suppose $\gamma<1$. Then $C(s)=\lambda s$, so $C(0)=0$ and $C'=\lambda=\epsilon/64$. Since $a\ge1$ by \eqref{eq:parameter-bounds}, $C(1)=\lambda\le\epsilon a/64$. By the choice of $\beta$, on all of $\mathcal U$
\begin{equation}\label{eq:weak-perturbation}
 \abs{E_i}\le\bar E:=16\sqrt\beta\le\frac{\lambda\kappa}2.
\end{equation}
By \eqref{eq:repair-gradient}, $\Phi_i=f_i+E_i+\lambda$. Since $f_i\ge0$ and $\kappa\le1$, we get $\Phi_i\ge\lambda-\bar E\ge\lambda/2$, which proves monotonicity.

For weak DR-submodularity, let $z\le z'$. Lemma~\ref{lem:base-joint}(ii) and $\theta\ge\gamma$ give $f_i(z)\ge\gamma f_i(z')$, and \eqref{eq:weak-perturbation} with $\kappa\le(1-\gamma)/(1+\gamma)$ gives $(1+\gamma)\bar E\le(1-\gamma)\lambda/2$. Therefore
\begin{align*}
 \Phi_i(z)-\gamma\Phi_i(z')
 &=\bigl(f_i(z)-\gamma f_i(z')\bigr)+\bigl(E_i(z)-\gamma E_i(z')\bigr)+(1-\gamma)\lambda\\
 &\ge-(1+\gamma)\bar E+(1-\gamma)\lambda\ge\frac{(1-\gamma)\lambda}2.
\end{align*}
For curvature, let $z,z'\in\mathcal U$ be arbitrary. Lemma~\ref{lem:base-joint}(iii) gives $f_i(z)\ge rf_i(z')$, and \eqref{eq:weak-perturbation} with $\kappa\le(1-r)/(1+r)$ gives $(1+r)\bar E\le(1-r)\lambda/2$. Therefore
\begin{align*}
 \Phi_i(z)-r\Phi_i(z')
 &=\bigl(f_i(z)-rf_i(z')\bigr)+\bigl(E_i(z)-rE_i(z')\bigr)+(1-r)\lambda\\
 &\ge-(1+r)\bar E+(1-r)\lambda\ge\frac{(1-r)\lambda}2\ge0.
\end{align*}
This proves (a).

For (b), the term $\lambda s$ has zero Hessian, so $\norm{\nabla^2\Phi}\le\Lambda+1840$. Finally, $\Phi_i=f_i+E_i+\lambda\le\max\{a/\Gamma_p,1\}+\lambda/2+\lambda$ by \eqref{eq:global-ranges} and \eqref{eq:weak-perturbation}.

For (a) and (c), suppose $\gamma=1$. Since $\beta\le1/64$, we have $w\le1/8$. We first describe $B_w$. By Lemma~\ref{lem:step}, the first factor in \eqref{eq:bump} vanishes for $s\le1-3w$ and equals one for $s\ge1-2w$. The second factor equals one for $s\le1+2w$ and vanishes for $s\ge1+3w$. Hence $B_w$ is a $C^\infty$ function with values in $[0,1]$, and
\[
 B_w(s)=1\ \text{ if }\abs{s-1}\le2w,\qquad B_w(s)=0\ \text{ if }\abs{s-1}\ge3w.
\]
The interval $[1-3w,1+3w]$ is contained in $(0,k)$, because $3w<1$ and $k\ge10$.

Using $\int_0^1S=\int_0^1(1-S)=1/2$ on the two transition intervals,
\[
 \int_{\R}B_w(s)\,ds=\frac w2+4w+\frac w2=5w.
\]

Differentiating $J_w$ in \eqref{eq:bump} gives
\[
 J_w(0)=0,\qquad J_w'(s)=2\int_s^\infty B_w(z)\,dz,\qquad J_w''=-2B_w.
\]
Hence $J_w$ is $C^\infty$ and $J_w'$ is nonincreasing. For $s\le1-3w$ the integral contains the whole support of $B_w$, so $J_w'(s)=10w$. For $s\ge1+3w$ the integrand vanishes, so $J_w'(s)=0$. Consequently $C(0)=0$ and
\begin{equation}\label{eq:dr-slope}
 \omega\le C'(s)\le\omega+10\lambda w\quad(s\in[0,k]),\qquad C'(0)=\omega+10\lambda w,\qquad C'(k)=\omega.
\end{equation}

By \eqref{eq:dr-repair-parameters} and $r+c=1$, $\omega+10\lambda w=10\lambda w(r/c+1)=10\lambda w/c$. The choice of $\beta$ gives $w=\sqrt\beta\le c\epsilon/(640\lambda)$, so this quantity is at most $\epsilon/64$. Since $a>1$ by \eqref{eq:dr-scalars}, $C(1)=\int_0^1C'\le\epsilon/64\le\epsilon a/64$. This proves the statements about $C$ in (a).

To verify DR-submodularity, we show that every second derivative $\Phi_{ij}$ is nonpositive on $\mathcal U$. Since $\partial_us=\partial_vs=1$ and $J_w''=-2B_w$, differentiating \eqref{eq:repair} twice gives
\[
 \Phi_{ij}=\Psi_{ij}+\lambda J_w''(s)=\Psi_{ij}-2\lambda B_w(s).
\]

Suppose first that $D<\beta$. As in the proof of Lemma~\ref{lem:support}, $\abs{s-1}\le\sqrt{2D}<\sqrt2\,w<2w$, and therefore $B_w(s)=1$. By \eqref{eq:repair-hessian}, $\Psi_{ij}=(1-\chi)f_{ij}+\Xi_{ij}$. The first term is nonpositive by Lemma~\ref{lem:base-joint}(ii), and $\Xi_{ij}\le920=\lambda$ by \eqref{eq:hessian-error}. Hence $\Phi_{ij}\le\lambda-2\lambda=-\lambda<0$.

Suppose next that $D\ge\beta$. There $\chi=0$ and $\Xi_{ij}=0$, so $\Psi_{ij}=f_{ij}\le0$ and $\Phi_{ij}=f_{ij}-2\lambda B_w(s)\le0$.

Both cases give $\Phi_{ij}\le0$. We integrate this inequality along a segment. For $z\le z'$ in $\mathcal U$,
\[
 \Phi_i(z')-\Phi_i(z)=\int_0^1\sum_j\Phi_{ij}\bigl(z+t(z'-z)\bigr)(z'_j-z_j)\,dt\le0,
\]
because $z'-z\ge0$. This is \eqref{eq:weak-def} with $\gamma=1$.

Since $\Phi$ is DR-submodular, each $\Phi_i$ is nonincreasing in both coordinates, so its maximum over $\mathcal U$ is attained at $(0,0)$ and its minimum at $(1,k-1)$. We compute $\Phi_i$ at these two points. Lemma~\ref{lem:support} gives $\Psi=f$ near both of them, so $\Phi_i=f_i+C'(s)$ there. Moreover $\varphi'\equiv1$, because $\theta=\Gamma_p=1$.

At $(0,0)$ we have $s=0$, $h(0)=0$, and $h'(0)=c$. By \eqref{eq:joint-gradients}, $f_u=a$ and $f_v=c+r=1$ there.

At $(1,k-1)$ we have $s=k$ and $\varphi(1)=1$, and $h(k-1)=h_{\max}=ca$ by \eqref{eq:h-properties} and \eqref{eq:dr-scalars}. By \eqref{eq:joint-gradients}, $f_u=a-ca=ra$ and $f_v=r$ there.

Adding the values of $C'$ from \eqref{eq:dr-slope},
\begin{align*}
 \Phi_u(0,0)&=a+\omega+10\lambda w,&\Phi_u(1,k-1)&=ra+\omega,\\
 \Phi_v(0,0)&=1+\omega+10\lambda w,&\Phi_v(1,k-1)&=r+\omega.
\end{align*}
The minima are nonnegative, so $\Phi$ is monotone.

For the curvature, we compare the values of $\Phi_i$ at the two corners. The definition of $\omega$ in \eqref{eq:dr-repair-parameters} is equivalent to $c\,\omega=10r\lambda w$. Substituting $c=1-r$ and moving $r\omega$ to the right side gives $\omega=r(\omega+10\lambda w)$. The corner values therefore satisfy
\begin{align*}
 \Phi_u(1,k-1)&=ra+\omega=r(a+\omega+10\lambda w)=r\Phi_u(0,0),\\
 \Phi_v(1,k-1)&=r+\omega=r(1+\omega+10\lambda w)=r\Phi_v(0,0).
\end{align*}
Moreover, $\Phi_i(0,0)\ge1>0$ for both $i$, because $a>1$.

Let $z,z'\in\mathcal U$. The minimum of $\Phi_i$ over $\mathcal U$ is $\Phi_i(1,k-1)$ and its maximum is $\Phi_i(0,0)$, so
\[
 \Phi_i(z)\ge\Phi_i(1,k-1)=r\Phi_i(0,0)\ge r\Phi_i(z').
\]
Hence the curvature is at most $1-r=c$. If the curvature were at most some $c'<c$, then $\Phi_i(1,k-1)\ge(1-c')\Phi_i(0,0)>r\Phi_i(0,0)$, which is false. The curvature is therefore exactly $c$. This completes (a) and proves the first two statements of (c).

The same corner values give $0\le\Phi_i\le a+\omega+10\lambda w$, since $a>1$. For the Lipschitz constant, the Hessian of $\Phi$ is the sum of three matrices. The first, $(1-\chi)\nabla^2f$, has norm at most $\Lambda$. The second, $(\Xi_{ij})$, has norm at most $1840=2\lambda$. The third is the Hessian $-2\lambda B_w(s)\one\one^\top$ of $\lambda J_w(s)$, and its norm is at most $4\lambda$ because $\norm{\one\one^\top}=2$. Hence $\norm{\nabla^2\Phi}\le\Lambda+6\lambda$.
\end{proof}

\subsection{Proof of Lemma~\ref{lem:aggregation}: Aggregation of coordinates}\label{app:aggregation}

\begin{proof}
Write $A_Rx=(u_R(x),v_R(x))$. Each coordinate $i$ enters exactly one aggregate, with coefficient $1/\ell$: the first if $i\in R$ and the second otherwise. Let $\iota(i)\in\{u,v\}$ denote that aggregate. The chain rule gives
\begin{equation}\label{eq:lift-gradient}
 \partial_iF_R(x)=\frac1{\ell V}\Phi_{\iota(i)}(A_Rx).
\end{equation}
For (a), we first describe the map $A_R$. Its coefficients are nonnegative, so $x\le y$ implies $A_Rx\le A_Ry$. For $x\in[0,1]^d$, the aggregate $u_R(x)$ is $1/\ell$ times a sum of $\abs R=\ell$ numbers in $[0,1]$, and $v_R(x)$ is $1/\ell$ times a sum of $\abs{[d]\setminus R}=(k-1)\ell$ such numbers. Hence $A_Rx\in[0,1]\times[0,k-1]=\mathcal U$.

The function $F_R$ is the composition of the linear map $A_R$ with $\Phi/V$, where $V>0$. It is therefore nonnegative or $C^\infty$ whenever $\Phi$ is.

For the derivative conditions, let $i\in[d]$ and $x,y\in[0,1]^d$. By \eqref{eq:lift-gradient}, $\partial_iF_R(x)\ge0$ if $\Phi_{\iota(i)}\ge0$ on $\mathcal U$, which transfers monotonicity. For every $\kappa\ge0$, dividing by $\ell V>0$ also gives
\[
 \Phi_{\iota(i)}(A_Rx)\ge\kappa\Phi_{\iota(i)}(A_Ry)\quad\Longrightarrow\quad\partial_iF_R(x)\ge\kappa\,\partial_iF_R(y).
\]
Weak DR-submodularity is the case $\kappa=\gamma$ and $x\le y$, for which $A_Rx\le A_Ry$. Curvature is the case $\kappa=1-c$ with arbitrary $x$ and $y$.

For (b), DR-submodularity makes each $\Phi_i$ nonincreasing in both coordinates, so its maximum over $\mathcal U$ is $\Phi_i(0,0)$ and its minimum is $\Phi_i(1,k-1)=r\Phi_i(0,0)$. Part (a) gives curvature at most $c$. Since $A_R\zero=(0,0)$ and $A_R\one=(1,k-1)$, \eqref{eq:lift-gradient} gives $\partial_iF_R(\one)=r\,\partial_iF_R(\zero)$ with $\partial_iF_R(\zero)>0$ for every $i$, so no smaller curvature is possible.

For (c), each of the $k\ell$ partial derivatives in \eqref{eq:lift-gradient} is at most $B/(\ell V)$ in absolute value, so $\norm{\nabla F_R}\le\sqrt{k\ell}\,B/(\ell V)=(B/V)\sqrt{k/\ell}$. 

For the second bound, \eqref{eq:lift-gradient} reads $\nabla F_R(x)=A_R^\top\nabla\Phi(A_Rx)/V$, where $A_R$ is the $2\times d$ matrix whose rows are $\ell^{-1}$ times the indicator vectors of $R$ and of its complement. The two rows have disjoint supports, so $A_RA_R^\top$ is diagonal. Its diagonal entries are the squared norms of the rows, $1/\ell$ and $(k-1)/\ell$. Since $k\ge2$, the larger one is $(k-1)/\ell$, and
\[
 \norm{A_R}^2=\norm{A_R^\top}^2=\norm{A_RA_R^\top}=\frac{k-1}\ell.
\]
Hence
\[
 \norm{\nabla F_R(x)-\nabla F_R(y)}\le\frac{\norm{A_R^\top}\,\Lambda'\,\norm{A_R(x-y)}}V\le\frac{\Lambda'(k-1)}{\ell V}\norm{x-y}.
\]
\end{proof}

\subsection{Proof of Lemma~\ref{lem:concentration}: Agreement at a fixed query}\label{app:concentration}

\begin{proof}
Let $y\in K$ with $\norm{x-y}_\infty\le\eta_\epsilon$. Then $\abs{\one^\top x-\one^\top y}\le d\eta_\epsilon$, so $\abs{s(x)-s(y)}\le k\eta_\epsilon$. Since $1\le s(y)\le1+1/\ell$,
\begin{equation}\label{eq:sum-near-one}
 \abs{s(x)-1}\le\frac1\ell+k\eta_\epsilon\le\frac{\sqrt\delta}8+\frac{\sqrt\delta}8=\frac{\sqrt\delta}4.
\end{equation}
The last inequality uses $\ell\ge8/\sqrt\delta$ and $\eta_\epsilon=\sqrt\delta/(8k)$.

For each block $b$, let $Z_b$ be the coordinate of $x$ chosen in block $b$. The $\ell$ variables $Z_b$ are independent, take values in $[0,1]$, and satisfy $\ell u_R(x)=\sum_bZ_b$. The chosen index is uniform on the $k$ indices of its block, so $\E Z_b$ is $p=1/k$ times the sum of the coordinates of $x$ in block $b$. Summing over the blocks,
\[
 \E u_R(x)=\frac p\ell\,\one^\top x=p\,s(x).
\]

We also need the second moments. Since $0\le Z_b\le1$, we have $\E Z_b^2\le\E Z_b$. By \eqref{eq:sum-near-one}, $s(x)\le3/2$. Hence
\[
 \sum_b\E Z_b^2\le\ell ps(x)\le\tfrac32\ell p=:\varsigma.
\]

Put $Y_b=Z_b-\E Z_b$. These independent variables have mean zero, satisfy $\abs{Y_b}\le1$, and obey $\sum_b\E Y_b^2=\sum_b\operatorname{Var}(Z_b)\le\sum_b\E Z_b^2\le\varsigma$. Bernstein's inequality \citep[Section 2.8]{boucheron2013concentration}, applied separately to $\sum_bY_b$ and $-\sum_bY_b$, therefore gives
\[
 \Prob\Bigl\{\Bigl\lvert\sum_bY_b\Bigr\rvert>t\Bigr\}
 \le2\exp\Bigl(-\frac{t^2}{2(\varsigma+t/3)}\Bigr)\qquad(t>0).
\]

Take $t=\ell\sqrt\delta/4$. Then $t^2=\ell^2\delta/16$ and $2(\varsigma+t/3)=3\ell p+\ell\sqrt\delta/6$. Since $\sum_bY_b=\ell\bigl(u_R(x)-ps(x)\bigr)$,
\[
 \Prob\Bigl\{\abs{u_R(x)-ps(x)}>\frac{\sqrt\delta}4\Bigr\}
 \le2\exp\Bigl(-\frac{\ell^2\delta/16}{3\ell p+\ell\sqrt\delta/6}\Bigr)
 =2\exp\Bigl(-\frac{\ell\delta}{48p+8\sqrt\delta/3}\Bigr).
\]

It remains to compare the exponent with that of $q_\ell$. In both cases $\beta\le p^2$ by \eqref{eq:weak-repair-parameters} and \eqref{eq:dr-repair-parameters}, so $\sqrt\delta=\sqrt\beta/2\le p/2$ and $48p+8\sqrt\delta/3<64p$. The right side is therefore at most $2\exp(-\ell\delta/(64p))$. Since $\ell/p=k\ell=d$, this equals $q_\ell$.

On the complementary event, $\abs{u_R(x)-ps(x)}\le\sqrt\delta/4$. Using $v_R=s-u_R$,
\[
 \bigl(u_R(x),v_R(x)\bigr)-z_0=\bigl(u_R(x)-ps(x)\bigr)(1,-1)+\bigl(s(x)-1\bigr)(p,1-p).
\]
Since $\norm{(1,-1)}=\sqrt2$ and $\norm{(p,1-p)}\le1$, the triangle inequality and \eqref{eq:sum-near-one} give
\[
 \norm{\bigl(u_R(x),v_R(x)\bigr)-z_0}\le\sqrt2\cdot\frac{\sqrt\delta}4+\frac{\sqrt\delta}4=\frac{\sqrt2+1}4\sqrt\delta<\sqrt\delta.
\]

We extend this estimate from $x$ to the points of $\mathcal N_{\eta_\epsilon}(x)$. Let $x'\in\mathcal N_{\eta_\epsilon}(x)$. The aggregate $u_R$ in \eqref{eq:aggregation} is $1/\ell$ times a sum of $\ell$ coordinates, and $v_R$ is $1/\ell$ times a sum of $(k-1)\ell$ coordinates. Hence $\abs{u_R(x')-u_R(x)}\le\eta_\epsilon$ and $\abs{v_R(x')-v_R(x)}\le(k-1)\eta_\epsilon$, and
\[
 \norm{\bigl(u_R(x'),v_R(x')\bigr)-\bigl(u_R(x),v_R(x)\bigr)}\le\sqrt{1+(k-1)^2}\,\eta_\epsilon\le k\eta_\epsilon=\frac{\sqrt\delta}8.
\]

Adding the two bounds, the distance from $\bigl(u_R(x'),v_R(x')\bigr)$ to $z_0$ is at most $\bigl((\sqrt2+1)/4+1/8\bigr)\sqrt\delta<\sqrt\delta$. Since $D$ is the squared distance to $z_0$, this means $D\bigl(u_R(x'),v_R(x')\bigr)<\delta$. Lemma~\ref{lem:final-joint}(a) then gives $\Phi=\bar f(s)+C(s)$ at $\bigl(u_R(x'),v_R(x')\bigr)$. Since $u_R(x')+v_R(x')=s(x')$, we conclude that $F_R(x')=G(x')$.
\end{proof}

\subsection{Dependence of the constants in Theorem~\ref{thm:sharp} on \texorpdfstring{$\epsilon$}{epsilon} and \texorpdfstring{$c$}{c}}\label{app:rates}

\begin{proof}
Let $\gamma=1$. We bound the constants in \eqref{eq:ell-threshold} in terms of $c$ and $\epsilon$, starting with $\beta_0$ in \eqref{eq:beta-zero}. Since $k=\lceil64/\epsilon\rceil\le65/\epsilon$, we have $\epsilon/65\le p\le1/256$. By \eqref{eq:dr-scalars},
\[
 f_0\ge1-p^2\ge0.99,\qquad a-f_0=c(1-p)^2\ge0.99c,\qquad 1+m+r\le3,\qquad \nu\ge2c(1-p)\ge c.
\]
Substituting these bounds and $1+m\le2$ into \eqref{eq:beta-zero},
\[
 \beta_0\ge\min\Bigl\{\frac1{64},\ \frac{0.99^2}{128},\ \frac{(0.99c)^2}{288}\Bigr\}\ge\frac{c^2}{300}.
\]

We next bound $\beta$ in \eqref{eq:dr-repair-parameters}, where $\lambda=920$. The four terms in its definition are at least $c^2/300$, $\epsilon^2/(4\cdot65^2)$, $c^2/64$, and $c^2\epsilon^2/(640\lambda)^2$. The last bound is the smallest, because $c\le1$, $\epsilon\le1$, and $640\lambda\ge130$. Therefore
\[
 \delta=\frac\beta4\ge c_1c^2\epsilon^2,\qquad c_1=\frac1{(1280\lambda)^2}.
\]
The constant $c_1$ is absolute. It follows that $a_\epsilon=\delta/128=\Omega(c^2\epsilon^2)$. Since $8k\le520/\epsilon$, it also follows that
\[
 \eta_\epsilon=\frac{\sqrt\delta}{8k}\ge\frac{\sqrt{c_1}\,c\epsilon^2}{520}=\Omega(c\epsilon^2).
\]

We next bound the terms in \eqref{eq:ell-threshold}. We have $1<a\le2$ and $B_\Phi=a+\omega+10\lambda w\le3$, and $\Lambda'=\Lambda+6\lambda$ is an absolute constant. Since $k=O(1/\epsilon)$, the terms $k$, $64/\epsilon$, $B_\Phi^2k/a^2$, and $\Lambda'(k-1)/a$ are all $O(1/\epsilon)$. By the lower bound on $\delta$,
\[
 \frac8{\sqrt\delta}=O\Bigl(\frac1{c\epsilon}\Bigr),\qquad
 \frac{128}{k\delta}\log\frac8\epsilon=O\Bigl(\frac1{c^2\epsilon}\log\frac1\epsilon\Bigr),
\]
where the second bound also uses $k\ge64/\epsilon$. Therefore $\ell_0=O(c^{-2}\epsilon^{-1}\log(1/\epsilon))$, and the dimension threshold $k\ell_0$ is $O(c^{-2}\epsilon^{-2}\log(1/\epsilon))$.

Now let $\gamma<1$, with $\gamma$ and $c$ fixed, so that the constants in the orders below may depend on them. We first bound the parameters of the construction. By Lemma~\ref{lem:parameters}, $k=\Theta(1/\epsilon)$, so $p=\Theta(\epsilon)$, and $\nu=\Omega(\epsilon)$. The same lemma gives $1<a\le3/\tau$, $f_0\ge\gamma/2$, and $a-f_0\ge c/2$. Since $m\le1$ and $1+m+r\le3$, \eqref{eq:beta-zero} gives $\beta_0\ge\min\{1/64,\gamma^2/512,c^2/1152\}$, a positive constant.

By \eqref{eq:weak-repair-parameters}, $\lambda=\epsilon/64$. In the minimum that defines $\beta$ in \eqref{eq:weak-repair-parameters}, $\beta_0$ is bounded below by a constant, and $p^2/4$, $\nu^2/64$, and $(\lambda\kappa/32)^2$ are all $\Omega(\epsilon^2)$. The last of these is also $O(\epsilon^2)$, so $\beta=\Theta(\epsilon^2)$. Hence $\delta=\beta/4=\Theta(\epsilon^2)$, $a_\epsilon=\delta/128=\Theta(\epsilon^2)$, and $\eta_\epsilon=\sqrt\delta/(8k)=\Theta(\epsilon^2)$.

We bound the terms in \eqref{eq:ell-threshold}. Since $a$ and $\Gamma_p$ are bounded above and below by positive constants, $B_\Phi=\max\{a/\Gamma_p,1\}+3\lambda/2=O(1)$. Hence
\[
 k,\quad\frac{64}\epsilon,\quad\frac8{\sqrt\delta},\quad\text{and}\quad\frac{B_\Phi^2k}{a^2}
\]
are all $O(1/\epsilon)$. The logarithmic term satisfies $(128/(k\delta))\log(8/\epsilon)=O(\epsilon^{-1}\log(1/\epsilon))$, because $k\delta=\Theta(\epsilon)$. For the last term, $\Lambda=4+10a/p+5/p+10/\nu=O(1/\epsilon)$ and $\Lambda'=\Lambda+1840$, so $\Lambda'(k-1)/a=O(\epsilon^{-2})$. The last term dominates, so $\ell_0=O(\epsilon^{-2})$ and $k\ell_0=O(\epsilon^{-3})$.
\end{proof}

\section{Proofs of the Guarantees with Value Feedback and Played-Point Feedback}\label{app:feedback}
This appendix proves Corollaries~\ref{cor:bandit}, \ref{cor:two-point}, and~\ref{cor:origin-feedback}. The proofs apply the conversions of \citet{pedramfar2024linear} to the first-order methods of Corollaries~\ref{thm:upper} and~\ref{cor:origin-regret}.

\subsection{Proof of Corollary~\ref{cor:bandit}: One value at the played point}\label{app:bandit}

\begin{proof}
By Lemma~\ref{cor:smoothing}, every $(F_t)_\delta$ belongs to $\Ujoint$. We apply Corollary~\ref{thm:upper} to the smoothed objectives $(F_t)_\delta$ at the base points $x_t$, with the estimates $\widehat g_t$ in \eqref{eq:bandit-estimator} in place of $g_t$, and check its two assumptions.

The norm bound holds with $B_1=d_VB_0/\delta$ by \eqref{eq:bandit-unbiased}. For the assumption on the conditional mean, let $y\in K$. The same equation gives $\E[\widehat g_t\mid\mathcal H_t]=\Pi_V\nabla(F_t)_\delta(x_t)$. Since $y-x_t\in V$, the projection does not change the inner product with $y-x_t$, and hence
\[
 \E[\ip{\widehat g_t}{y-x_t}\mid\mathcal H_t]
 =\ip{\Pi_V\nabla(F_t)_\delta(x_t)}{y-x_t}
 =\ip{\nabla(F_t)_\delta(x_t)}{y-x_t}.
\]

By \eqref{eq:smoothing-cost} with $\alpha=\ajoint$, the regret of STB over every interval and against every comparator sequence is at most the corresponding regret of the base algorithm on the smoothed objectives plus $C_K\delta MT$.

The choice $\delta=\min\{r_K/2,T^{-1/4}\}$ gives $\delta T\le T^{3/4}$ and $\delta^{-1}=\max\{2/r_K,T^{1/4}\}\le(1+2/r_K)T^{1/4}$.

For part (a), Corollary~\ref{thm:upper}(a) bounds the smoothed regret by $\bjoint\Delta_Kd_VB_0\sqrt T/\delta$ uniformly over intervals. Adding $C_K\delta MT$ and using the two bounds on $\delta$, the regret of STB over every interval is at most
\[
 \bigl[\bjoint\Delta_Kd_VB_0(1+2/r_K)+C_KM\bigr]T^{3/4},
\]
which proves \eqref{eq:bandit-adaptive}. This is \citet[Corollary~4]{pedramfar2024linear} with regret exponent $1/2$ for the base algorithm.

For part (b), Corollary~\ref{thm:upper}(b) bounds the smoothed dynamic regret by
\[
 O_K\bigl(\bjoint d_VB_0\delta^{-1}\sqrt{T(1+P_T(u))}\bigr).
\]
The bound on $\delta^{-1}$ turns this into $O_K\bigl(\bjoint d_VB_0T^{3/4}\sqrt{1+P_T(u)}\bigr)$, and the added term is at most $C_KMT^{3/4}$. Since $\sqrt{1+P_T(u)}\ge1$, the sum is \eqref{eq:bandit-dynamic}.
\end{proof}

\subsection{Proof of Corollary~\ref{cor:two-point}: Two exact values}\label{app:two-point}

\begin{proof}
By Lemma~\ref{cor:smoothing}, every $(F_t)_\delta$ belongs to $\Ujoint$. We check the two assumptions of Corollary~\ref{thm:upper} for the smoothed objectives and the estimator $\widehat g_t$ in \eqref{eq:two-point-estimator}.

By \citet[Theorem~6 and its proof]{pedramfar2024linear}, the estimator satisfies $\norm{\widehat g_t}\le d_VM$, and its mean, given the history and $x_t$, is $\Pi_V\nabla(F_t)_\delta(x_t)$. Let $y\in K$. Since $y-x_t\in V$, the inner product of this mean with $y-x_t$ is $\ip{\nabla(F_t)_\delta(x_t)}{y-x_t}$. Both assumptions therefore hold with $B_1=d_VM$.

By \eqref{eq:smoothing-cost} with $\alpha=\ajoint$, the regret against every comparator sequence is at most the corresponding regret of the base algorithm on the smoothed objectives plus $C_K\delta MT$. The choice of $\delta$ gives $C_K\delta MT\le M$.

For part (a), Corollary~\ref{thm:upper}(a) with $B_1=d_VM$ bounds the smoothed static regret by
\[
 \bjoint\Delta_Kd_VM\sqrt T.
\]
The smoothing term is at most $M$, and adding the two bounds proves (a).

For part (b), Corollary~\ref{thm:upper}(b) with $B_1=d_VM$ bounds the smoothed dynamic regret by
\[
 O_K\bigl(\bjoint d_VM\sqrt{T(1+P_T(u))}\bigr).
\]
The smoothing term is again at most $M$, which proves (b).
\end{proof}

\subsection{Proof of Corollary~\ref{cor:origin-feedback}: Feedback on sets containing the origin}\label{app:origin-feedback}

\begin{proof}
If $K=\{\zero\}$, playing $\zero$ gives nonpositive regret, so assume that $V=\operatorname{span}(K-K)$ has dimension $d_V\ge1$. Write $D=\Delta_K$ and $\rho=\rho_{\gamma,c}$, and let $\mathcal A_0$ be the algorithm of Corollary~\ref{cor:origin-regret}(a). It is OMBQ with projected online gradient ascent and a query algorithm that is unbiased for $G_{s_*}^F$ in every feasible direction. For observations of norm at most $B$, \eqref{eq:origin-regret} and $\beta_{s_*}\le1$ bound its regret over every interval by
\[
 \beta_{s_*}DB\sqrt T\le DB\sqrt T.
\]

Use the supplied relative-ball data in the smoothing construction \eqref{eq:smoothed-function}, fix $0<\delta<r_K$, and put $\theta_\delta=1-\delta/r_K$. Thus $\mathcal S_\delta(x)=\theta_\delta x+(1-\theta_\delta)x_\circ$. Lemma~\ref{cor:smoothing} shows that every $(F_t)_\delta$ belongs to $\Ujoint$. Theorem~\ref{thm:origin-linearization} therefore applies to the smoothed objectives.

We check that the smoothed queries are feasible. For $q\in K$ and a unit vector $v\in V$, the point $\mathcal S_\delta(q)\pm\delta v=\theta_\delta q+(1-\theta_\delta)(x_\circ\pm r_Kv)$ is a convex combination of two points of $K$ and belongs to $K$. The radial point $q=zx$ with $z\in[0,1]$ and $x\in K$ belongs to $K$ by \eqref{eq:origin-radial-feasible}. Hence
\begin{equation}\label{eq:origin-smoothed-feasible}
 q_\pm(z,x,v)=\mathcal S_\delta(zx)\pm\delta v\in K
 \qquad(z\in[0,1],\ x\in K,\ v\in V,\ \norm v=1),
\end{equation}
and each $q_\pm$ is a feasible query that can also be played.

Both conversions play $x_t$. Given the history and $Z_t$, they draw $v_t$ uniformly from the unit sphere of $V$ with fresh randomness. FOTZO queries $q_+(Z_t,x_t,v_t)$, while FOTZO-2P uses both signs. The simulated gradients are \eqref{eq:bandit-estimator} and \eqref{eq:two-point-estimator}, respectively, with the base point $Z_tx_t$ in place of $x_t$, and they are unbiased for $\Pi_V\nabla(F_t)_\delta(Z_tx_t)$. 

Averaging over $Z_t$ and multiplying by $\beta_{s_*}$ gives the projection onto $V$ of $G_{s_*}^{(F_t)_\delta}(x_t)$, by \eqref{eq:origin-estimator}. Since $y-x_t\in V$ for every $y\in K$, this projection does not change the inner product in \eqref{eq:origin-linearization}.

The one-point estimator has norm at most $d_VB_0/\delta$, and the two-point estimator has norm at most $d_VM_1$ \citep[Theorems~5 and~6]{pedramfar2024linear}.

We compare the regret with the regret on the smoothed objectives. Denote the regrets of the algorithms with one-point and two-point feedback by $\Reg_{\rho}^{\mathrm{1P}}$ and $\Reg_{\rho}^{\mathrm{2P}}$, respectively. By \eqref{eq:smoothing-cost} with $\alpha=\rho$ and $M=M_1$, each of the two regrets is at most the regret of $\mathcal A_0$ on the smoothed objectives plus $C_KM_1\delta T$, with $C_K$ as defined there.

The smoothed objectives belong to $\Ujoint$, so the bound $DB\sqrt T$ of the first paragraph applies to them. The observation bound is $B=d_VM_1$ for two exact values and $B=d_VB_0/\delta$ for one stochastic value. Hence
\begin{align}
 \Reg_{\rho}^{\mathrm{2P}}(T)
 &\le Dd_VM_1\sqrt T+C_KM_1\delta T,
 \label{eq:origin-two-point-rate}\\
 \Reg_{\rho}^{\mathrm{1P}}(T)
 &\le \frac{Dd_VB_0}{\delta}\sqrt T+C_KM_1\delta T.
 \label{eq:origin-one-point-rate}
\end{align}

For (a), take $\delta=\min\{r_K/2,1/(C_KT)\}$. Then $C_KM_1\delta T\le M_1$, and \eqref{eq:origin-two-point-rate} gives
\[
 \Reg_{\rho}^{\mathrm{2P}}(T)\le Dd_VM_1\sqrt T+M_1.
\]

For (b), take $\delta=\min\{r_K/2,T^{-1/4}\}$. Then $\delta T\le T^{3/4}$ and $\delta^{-1}=\max\{2/r_K,T^{1/4}\}\le(1+2/r_K)T^{1/4}$, so \eqref{eq:origin-one-point-rate} gives
\[
 \Reg_{\rho}^{\mathrm{1P}}(T)\le\bigl[Dd_V(1+2/r_K)B_0+C_KM_1\bigr]T^{3/4}.
\]

For the dynamic versions, let $\mathcal A_0$ use Improved Ader. With observations of norm at most $B$, Corollary~\ref{cor:origin-regret}(b) bounds its dynamic regret against $u$ by $O_K(B\sqrt{T(1+P_T(u))})$. The comparison \eqref{eq:smoothing-cost} holds against every comparator sequence, so the additive term is again $C_KM_1\delta T$.

With two exact values, $B=d_VM_1$ and the additive term is at most $M_1$, so the dynamic regret is
\[
 O_K\bigl(M_1\sqrt{T(1+P_T(u))}\bigr).
\]
With one stochastic value, $B=d_VB_0/\delta$ with $\delta^{-1}\le(1+2/r_K)T^{1/4}$, and $\delta T\le T^{3/4}$. Since $\sqrt{1+P_T(u)}\ge1$, the dynamic regret is
\[
 O_K\bigl((B_0+M_1)T^{3/4}\sqrt{1+P_T(u)}\bigr).
\]

For the conversion to played-point observations, we check the conditions of \citet[Theorem~7]{pedramfar2024linear}. The first condition is that the class of objectives is closed under convex combinations. The gradient of an average of functions is the average of their gradients. Nonnegativity, monotonicity, \eqref{eq:upconcave-def}, and \eqref{eq:curv-def} are linear inequalities in the function and its gradient, so they remain valid after averaging. The bounds on the gradient norm and on the values are preserved as well.

The second condition is that the base algorithm chooses its query before it receives the observation of the round. The algorithm $\mathcal A_0$ makes one query, whose location depends only on $x_t$ and $Z_t$. The query of the one-point algorithm of (b) depends only on $x_t$, $Z_t$, and $v_t$.

The SFTT conversion of \citet[Theorem~7]{pedramfar2024linear} runs a base algorithm $\mathcal A$ on blocks of $L$ consecutive rounds. Let $N=\lfloor T/L\rfloor$ be the number of complete blocks. In block $j$, SFTT plays the base action $x^{(j)}$ of $\mathcal A$ on every round except one round $t_j$ drawn uniformly from the block. On round $t_j$ it plays the query point $q_j$ of $\mathcal A$ and passes the observation at $q_j$ to $\mathcal A$.

We check that this observation is unbiased for a block average. Let $\bar F_j$ be the average of $F_t$ over block $j$. It belongs to $\Ujoint$, because the class is closed under convex combinations. Condition on the history at the beginning of block $j$ and on the base action and the query randomization of $\mathcal A$ in that block. This fixes $q_j$, while the round $t_j$ remains uniform on the block.

For a value observation, the conditional mean given $t_j$ is $F_{t_j}(q_j)$, and averaging over $t_j$ gives $\bar F_j(q_j)$. For a gradient observation, let $x,y\in K$. The inner product of the conditional mean with $y-x$ is $\ip{\nabla F_{t_j}(q_j)}{y-x}$ given $t_j$, and averaging gives $\ip{\nabla\bar F_j(q_j)}{y-x}$. An oracle whose mean is correct only in feasible directions is permitted here, because \citet[Remark~2]{pedramfar2024linear} extends their Theorem~7 to every class of oracles that is preserved by averaging over blocks.

Thus $\mathcal A$ receives observations with the required means for the objectives $\bar F_1,\ldots,\bar F_N$. It updates only at the end of each block, so the observation in a block affects only later blocks.

The regret bound is \citet[Corollary~6]{pedramfar2024linear}. Suppose that $\mathcal A$ makes one query per round and that, for every horizon $S$, its static $\rho$-regret over every interval is $O(BS^\kappa)$ with $0\le\kappa<1$. Then SFTT with block length $L$ of order $T^{(1-\kappa)/(2-\kappa)}$ satisfies
\begin{equation}\label{eq:sftt-bound}
 \Reg_\rho(T)=O\bigl((B+M_1D)T^{1/(2-\kappa)}\bigr).
\end{equation}
The bound includes the case in which $L$ does not divide $T$. By \citet[Remark~2]{pedramfar2024linear}, SFTT then plays a fixed point of $K$ on the rounds after the last complete block. The bound also counts every action that SFTT plays, including the query points.

For (c), consider $\mathcal A_0$. Its regret over every interval is at most $DB_1\sqrt T$, as shown above, which gives $\kappa=1/2$ and $B=B_1$, so the regret is $O\bigl((B_1+M_1D)T^{2/3}\bigr)$. It remains to replace $M_1$ by $B_1$. The bound \eqref{eq:sftt-bound} uses $M_1$ only as a Lipschitz constant of $F_t$ on $K$, so it is enough to show that $F_t$ is $B_1$-Lipschitz on $K$.

We first bound the projected gradient. The assumption on the oracle in Corollary~\ref{cor:origin-regret} covers every point of $K$. Let $q\in K$, and let $Y$ be the response of the gradient oracle at $q$ in round $t$. The conditional mean of $\Pi_VY$ is $\Pi_V\nabla F_t(q)$, whether the oracle is unbiased for the gradient or for its projection. Since $\norm{\Pi_VY}\le\norm Y\le B_1$, Jensen's inequality for the norm gives
\[
 \norm{\Pi_V\nabla F_t(q)}\le B_1\qquad(q\in K).
\]

Let $x,y\in K$. The segment from $x$ to $y$ lies in $K$, and $y-x\in V$, so
\[
 \abs{F_t(y)-F_t(x)}=\Bigl\lvert\int_0^1\ip{\Pi_V\nabla F_t(x+s(y-x))}{y-x}\,ds\Bigr\rvert\le B_1\norm{y-x}.
\]
Thus $F_t$ is $B_1$-Lipschitz on $K$, and $M_1$ may be replaced by $B_1$ in \eqref{eq:sftt-bound}. This proves (c).

For (d), consider the one-point algorithm. Part (b), applied with the horizon of the base algorithm, gives $\kappa=3/4$ and $B=B_0+M_1$. The same bound holds over every interval, because \eqref{eq:origin-regret} and \eqref{eq:smoothing-cost} do. Since $1/(2-3/4)=4/5$, this proves (d). These are the rates of \citet[Corollary~7(b)]{pedramfar2024linear}, with $1-e^{-\gamma}$ replaced by $\rho_{\gamma,c}$.

It remains to check that every action played by SFTT lies in $K$. The base actions do. On an exploration round, SFTT plays the query point of the base algorithm. For $\mathcal A_0$, this is a radial point $zx$ with $x\in K$ and $z\in[0,1]$, which lies in $K$ by \eqref{eq:origin-radial-feasible}. For the one-point algorithm of (b), it is a point $q_+(z,x,v)$, which lies in $K$ by \eqref{eq:origin-smoothed-feasible}.
\end{proof}

\section{Proof of Lemma~\ref{lem:origin-instance}: Lifting to \texorpdfstring{$d$}{d} Coordinates in Section~\ref{sec:origin-converse}}\label{app:origin-instance}

\begin{proof}
For (a), let $x\in K^0_{k,\ell}$. Then $u_R(x),v_R(x)\ge0$ and $u_R(x)+v_R(x)=s(x)\le1$, so the aggregates of $x$ lie in the triangle of Lemma~\ref{lem:origin-base}(c). Hence $F_R(x)\le m/m=1$. The vector $\one_R$ has $\ell$ ones, all on $R$. It belongs to $K^0_{k,\ell}$ and has aggregates $(1,0)$, so $F_R(\one_R)=f(1,0)/m=1$ by the same lemma. Also $F_R(\zero)=f(0,0)/m=0$.

Lemma~\ref{lem:aggregation}(a), applied with $\Phi=f$ and $V=m$, transfers the properties in Lemma~\ref{lem:origin-base}(a) to $F_R$. Hence $F_R$ is $C^\infty$ and belongs to $\Fjoint$.

Let $C_f$ be the supremum of the operator norm of $\nabla^2f$ on $[0,1]\times[0,k-1]$. It is finite because $f$ is $C^\infty$ on a neighborhood of this compact set, and $\nabla f$ is $C_f$-Lipschitz there. Lemma~\ref{lem:aggregation}(c), with $B=1$ and $\Lambda'=C_f$, gives
\[
 \norm{\nabla F_R(x)}\le\frac1m\sqrt{\frac k\ell},\qquad
 \norm{\nabla F_R(x)-\nabla F_R(y)}\le\frac{C_f(k-1)}{m\ell}\norm{x-y}.
\]
The integer $k$ and the function $\zeta_\delta$ in \eqref{eq:origin-mollification} are fixed before $\ell$ is chosen, so $m$ and $C_f$ do not depend on $\ell$. Since $m\ge1/2$ by Lemma~\ref{lem:origin-base}(c), both constants are at most one whenever $\ell\ge\max\{4k,2C_f(k-1)\}$.

For (b), let $x\in K^0_{k,\ell}$. Then $0\le s(x)\le1$. Since $\bar q$ is nonnegative and nondecreasing, Lemma~\ref{lem:origin-base}(c) gives $0\le\bar G(x)\le\bar q(1)/m\le\rho_{\gamma,c}+\epsilon/4$.

For (c), recall that $g=\epsilon/64$. Hence $k\ge512S_\tau/\epsilon=8S_\tau/g$ and $\eta_\epsilon=\epsilon/512=g/8$. Fix $x\in[0,1]^d$. Every $x'\in\mathcal N_{\eta_\epsilon}(x)$ satisfies $\abs{\one^\top x'-\one^\top x}\le d\eta_\epsilon$, and hence $\abs{s(x')-s(x)}\le k\eta_\epsilon$. We distinguish two cases according to the total mass of $x$.

Suppose first that $s(x)\ge S_\tau+k\eta_\epsilon$. Then $u_R(x')+v_R(x')=s(x')\ge S_\tau$ for every $x'\in\mathcal N_{\eta_\epsilon}(x)$ and every $R$. Lemma~\ref{lem:origin-base}(b) gives $f(u_R(x'),v_R(x'))=\bar q(s(x'))$, that is, $F_R(x')=\bar G(x')$. In this case the two functions agree on $\mathcal N_{\eta_\epsilon}(x)$ with probability one.

Suppose next that $s(x)<S_\tau+k\eta_\epsilon$. Each coordinate belongs to $R$ with probability $1/k$, and hence
\[
 \E_R u_R(x)=\frac{s(x)}k\le\frac{S_\tau}k+\eta_\epsilon\le\frac g8+\frac g8=\frac g4.
\]
The aggregate is $u_R(x)=\ell^{-1}\sum_{j=1}^\ell X_j$, where $X_j\in[0,1]$ is the coordinate of $x$ chosen in block $j$. The variables $X_1,\ldots,X_\ell$ are independent, and $\sum_j\E X_j=\ell\,\E_Ru_R(x)\le g\ell/4$. For $z\in[0,1]$, convexity of the exponential function gives $e^z\le1+(e-1)z$. Independence and $1+y\le e^y$ then give
\[
 \E\exp\Bigl(\sum_{j=1}^\ell X_j\Bigr)
 =\prod_{j=1}^\ell\E e^{X_j}
 \le\prod_{j=1}^\ell\bigl(1+(e-1)\E X_j\bigr)
 \le\exp\Bigl(\frac{(e-1)g\ell}4\Bigr).
\]
Markov's inequality applied to $\exp(\sum_jX_j)$ yields
\begin{equation}\label{eq:origin-concentration}
 \Prob_R\Bigl\{u_R(x)\ge\frac{3g}4\Bigr\}
 =\Prob\Bigl\{\sum_{j=1}^\ell X_j\ge\frac{3g\ell}4\Bigr\}
 \le\exp\Bigl(-\frac{(4-e)g\ell}4\Bigr)
 \le e^{-g\ell/4},
\end{equation}
where the last step uses $4-e\ge1$.

It remains to use this bound. Suppose that $u_R(x)<3g/4$, and let $x'\in\mathcal N_{\eta_\epsilon}(x)$. The aggregate $u_R$ is $1/\ell$ times a sum of $\ell$ coordinates, so $\abs{u_R(x')-u_R(x)}\le\eta_\epsilon=g/8$. Hence $u_R(x')<7g/8=g-\delta$. Lemma~\ref{lem:origin-base}(b) gives $f(u_R(x'),v_R(x'))=\bar q(s(x'))$, that is, $F_R(x')=\bar G(x')$. By \eqref{eq:origin-concentration}, this holds for all $x'\in\mathcal N_{\eta_\epsilon}(x)$ with probability at least $1-e^{-g\ell/4}$.
\end{proof}

\section{Proof of Proposition~\ref{prop:modular-bases}: Exact Optimization over Bases at Zero Curvature}\label{app:modular-bases}

\begin{proof}
Write $\one_S$ for incidence vectors and let $P=\operatorname{conv}\{\one_S:S\in\mathcal B\}$ be the base polytope. The greedy algorithm solves linear optimization over $P$ with the independence oracle and without value queries. The proof has two parts. We first select bases $S_0,\ldots,S_q$ whose incidence vectors form an affine basis of the affine hull of $P$, and we then recover $f$ on all bases from its values on these.

For the selection, start with any base $S_0$. Suppose that $S_0,\ldots,S_p$ have been selected and that their incidence vectors are affinely independent. Let $u_1,\ldots,u_m$ be a basis of the space of vectors that are orthogonal to $\one_{S_t}-\one_{S_0}$ for every $1\le t\le p$. Then each function $\ip{u_h}{\cdot}$ is constant on the affine hull of the selected vectors, and a point belongs to this affine hull if and only if all these functions take the same values at the point as at $\one_{S_0}$.

For each $h$, maximize and minimize $\ip{u_h}{\cdot}$ over $P$. If some maximum differs from the corresponding minimum, one of the two optimal bases has an incidence vector outside that affine hull, and we add it as $S_{p+1}$. Otherwise every point of $P$ has the same inner products with all $u_h$ as $\one_{S_0}$, so $P$ lies in the affine hull of the selected vectors and the selection stops. Each step increases $p$, and $p\le n-1$ because $P$ lies in the hyperplane $\one^\top x=U$. Hence $q+1\le n$.

We now recover $f$ on the bases. As noted before Proposition~\ref{prop:modular-bases}, $f(S)=f(\varnothing)+\sum_{i\in S}w_i$, so the affine function $\phi(x)=f(\varnothing)+\ip wx$ satisfies $\phi(\one_S)=f(S)$ for every base $S$. Query $f(S_0),\ldots,f(S_q)$. These are the values of $\phi$ at an affine basis of the affine hull of $P$, and an affine function on this hull is determined by its values at an affine basis. We can therefore compute a vector $\widehat w$ and a scalar $\widehat b$ with
\[
 \phi(x)=\widehat b+\ip{\widehat w}x\qquad\text{for every }x\text{ in the affine hull of }P.
\]

The greedy algorithm finds a base $S$ that maximizes $\ip{\widehat w}{\one_S}$. This base maximizes $\phi(\one_S)=f(S)$ over $\mathcal B$. Only the bases $S_0,\ldots,S_q$ are queried.
\end{proof}

\end{document}